\documentclass[aps,prl,10pt,twocolumn,nofootinbib,longbibliography]{revtex4-2}
\usepackage[T1]{fontenc}
\usepackage[utf8]{inputenc}
\usepackage{amsmath}
\usepackage{amssymb}
\usepackage{graphicx}
\usepackage{float}
\usepackage{placeins}
\usepackage{etoolbox}
\begin{document}

\title{Emergent low-energy interface states across Mott-band insulator heterostructures}

\author{Yunlong Wang}
\affiliation{School of Physics and Key Laboratory of Quantum State Construction and Manipulation (Ministry of Education), Renmin University of China, Beijing, 100872, China}

\author{Rong Yu}
\email{rong.yu@ruc.edu.cn}
\affiliation{School of Physics and Key Laboratory of Quantum State Construction and Manipulation (Ministry of Education), Renmin University of China, Beijing, 100872, China}

\author{Wenxin Ding}
\email{wxding@ahu.edu.cn}
\affiliation{School of Physics, Anhui University, Hefei, Anhui Province, 230601, China}

\date{\today}

\begin{abstract}
Heterostructures of strongly correlated electronic systems offer a rich
platform for emergent quantum phases. We investigate the electronic
properties of a one-dimensional interface in a lateral heterostructure comprising
a Mott insulator and a band insulator on a honeycomb lattice.
The heterostructure is described by
applying a Hubbard-$U$ term with a step-like spatial profile to the topological band models.
Using a spatially resolved U(1) slave-spin approach, we find a sharp dichotomy in the
interfacial low-energy dynamics, governed primarily by whether the large-$U$ bulk is in the Mott phase and, secondarily, by the topology of the band-insulating region.
In topologically trivial junctions,
 which lack band-topology-protected metallic interface states, low-energy interfacial states emerge near the Mott transition of the large-$U$ bulk. In topologically nontrivial junctions with metallic interfacial states before the large-$U$ bulk Mott transitions, the local density of states on the correlated side
of the interface is also enhanced near the Fermi level when the large-$U$ bulk undergoes a Mott transition.
We establish a theoretical framework for calculating topological boundary modes for strongly correlated heterostructures and find robust interface states at the Mott-band-insulator junctions, even without nontrivial band topology, suggesting that the Mott insulating state may host an intrinsic topology even in the absence of nontrivial band topology. Our results also elucidate how strong correlations modify topological-band interfacial states.
\end{abstract}

\maketitle

\section{Introduction}

Understanding the topology of band insulators has been one of the most important advances in modern condensed-matter physics \cite{Hasan2010,Qi2011}, with edge and surface states providing direct and compelling evidence of a nontrivial bulk topology. In heterostructures, interface states offer an analogous diagnostic, capable of revealing distinct bulk topological characteristics across an interface \cite{Essin2011}.
In contrast, the topology of Mott insulators and its consequences remain far less understood. Previous studies of topological Mott insulators~\cite{Raghu2008TopologicalMott,Pesin2010,
Herbut2014TopologicalMott,Rachel2010,
Kudo2019HigherOrderMott,Mai2023QuarterMott}
introduced topology via typical band topology elements, such as spin-orbit coupling or time-reversal-symmetry-breaking either by hopping or by magnetism.
However, within dynamical mean-field theory (DMFT),
the Mott transition in the single-band Hubbard model
has been proposed to be a topological transition~\cite{Sen2020Mott},
suggesting that simple Mott insulators could exhibit
nontrivial topology even in the absence of conventional
mechanisms for band topology.
Yet no topological surface states have been identified in such ``simple'' Mott materials experimentally.

In such simple Mott-insulating phases, theory has not established the existence of gapless charged surface states analogous to topological band-edge states. Other forms of boundary modes have, however, been identified, including gapped charged edge modes, boundary band-of-zeros and spinon edge states that may remain gapless~\cite{PhysRevLett.133.126504,Wagner2023BoundaryZeros,Ghosh2025BuriedCurrents,Pangburn2025RingStates,Yoshida2014TopologicalMott}.
But impurity states of Mott insulators~\cite{Ding2024Impurity,Pangburn2025RingStates}
were associated with zeros of Green's functions \cite{Mitra2026ImpurityZeros,Wagner2023BoundaryZeros,Dzyaloshinskii2003Luttinger,Sakai2009PolesZeros,Blason2023PolesZeros,Setty2024SymmetryZeros,Setty2024Zeros}
due to Mott localization.
Such zeros also play an important role
in characterizing topology through Green's functions
\cite{Gurarie2011,Blason2023PolesZeros,Bollmann2024Zeros,
Setty2024Zeros,Borgnia2020NonHermitian}.
Determining whether and in what sense a Mott insulator can possess nontrivial topology, how the interaction-driven topology intertwines with band topology, and what physical consequences follow therefore remains a major challenge in the field. Heterostructures between Mott insulators and other non-interacting or weakly interacting band insulators, topological or not, provide a potential diagnostic tool to these questions.

Experimentally, heterostructures combining Mott insulators (MIs) and band insulators (BIs) provide a setting for emergent interfacial phenomena \cite{ohtomo2004high,okamoto2004electronic,Hwang2012,Zheng2024}: electronic reconstruction can produce metallic interface states even when both bulk constituents are insulating \cite{PhysRevLett.101.066802,PhysRevB.70.075101,PhysRevB.85.235112,PhysRevLett.108.246401}. Oxide heterostructures have demonstrated interfacial metallicity and superconductivity, with phases tunable by interface engineering and electrostatic gating \cite{Ohtomo2002Titanate,ohtomo2004high,Biscaras2010LTOSTO,Tsymbal_book_2012,Choi2026Correlation,Caviglia2008FieldEffect}. Although specific mechanisms of correlation-driven interfacial reconstruction have been studied, how band topology generically modifies the resulting states remains less understood \cite{PhysRevB.87.161108,PhysRevB.90.205134,PhysRevLett.133.126504}. Moiré materials offer a promising route to address this question: their narrow bands can support strong correlations and nontrivial topology \cite{Cao2018a,Cao2018b,Wu2018,Chen2026Hysteresis,Sharpe2019,Serlin2020,Tang2020,Balents2020,Andrei2020}, while gates, strain, and domain structures can create lateral variations in electronic properties \cite{Ju2015,Yankowitz2019}. Local gates have already been used to define distinct phases in a continuous moiré material \cite{deVries2021Gate}. In twisted MoTe$_2$ and related homobilayers, a perpendicular displacement field tunes the half-filled honeycomb-lattice Kane–Mele–Hubbard system between quantum spin Hall and Mott-insulating phases \cite{Wu2019TMDTI,Qiu2023PRX,Kang2024FQSH,Hohenadler2012,KangKMH}. While a lateral junction between these phases has yet to be demonstrated, patterned displacement fields offer a plausible route to its realization, motivating theoretical studies of heterostructures with spatially varying correlations and tunable band topology.

In this work, by using the $U(1)$ slave-spin approach \cite{Yu2012,Yu2013,Lin2024,Yu2017}, we study lateral heterostructures that can realize interfacial states between an MI and a BI on a
honeycomb lattice by applying a Hubbard-U term with a step-like spatial profile to tight-binding models.
We tune the honeycomb band structures to realize different BIs via i) a staggered sublattice potential for a trivial band insulator or ii) intrinsic spin-orbit coupling for quantum spin Hall insulators~\cite{Kane2005a,Kane2005b,Rachel2010,Hohenadler2011}. The central question is whether low-energy interface
states generally arise from correlation-driven
reconstruction and whether their emergence could
reflect an intrinsic topology of the Mott insulator.
If this mechanism is generic, how does it interact
with nontrivial band topology? Therefore, we compare a trivial BI junction with junctions between spin-orbit-coupled regions which have either equal or opposite spin-resolved topological orientations.
In the noninteracting limit, the first two junctions
have gapped interfacial spectra, whereas the
opposite-chirality junction hosts gapless helical modes.

In all cases, we find that
low-energy interfacial spectral weight
is enhanced when Hubbard-$U$ of the correlated
region exceeds the critical value $U_c$ of the bulk
Mott transition despite certain microscopic differences.
In the first two cases, where the interfacial spectrum
is gapped below $U_c$,
nearly gapless interfacial spectra emerge.
In the last case, where a gapless topological interface
state already exists below $U_c$, the interface state
dispersion is strongly renormalized with reduced bandwidth and enhanced local density
of states on the correlated side of the interface
near the Fermi energy.

Specifically, for a topologically trivial junction, both noninteracting
bulk constituents are band insulators. Stronger correlations compete
with the staggered-potential-induced sublattice charge imbalance and
strongly reduce the quasiparticle band gap. Although the left bulk
eventually becomes Mott localized, coherent low-energy electronic
states remain near the interface.
For a topological BI, by contrast, the low-energy response
originates from interfacial modes already present in the weak-coupling
quantum spin Hall spectrum, and correlations primarily renormalize these
pre-existing modes: the hybridization gap between same-chirality boundary
modes is strongly suppressed as the correlated side is driven into the
Mott-localized regime, whereas opposite-chirality gap-crossing modes
persist with renormalized velocities, residues, and dispersion.
Auxiliary analytical calculations relate the persistence of interfacial coherence to BI-mediated hopping and the chirality-dependent topological response to symmetry constraints on boundary-mode hybridization. These results distinguish the interfacial reconstruction of initially band-insulating constituents from the correlation-induced renormalization of pre-existing topological boundary modes.

\section{Model and Method}

\subsection{Topological Hubbard model and heterostructure geometry}

\begin{figure}
	\includegraphics[scale=0.6]{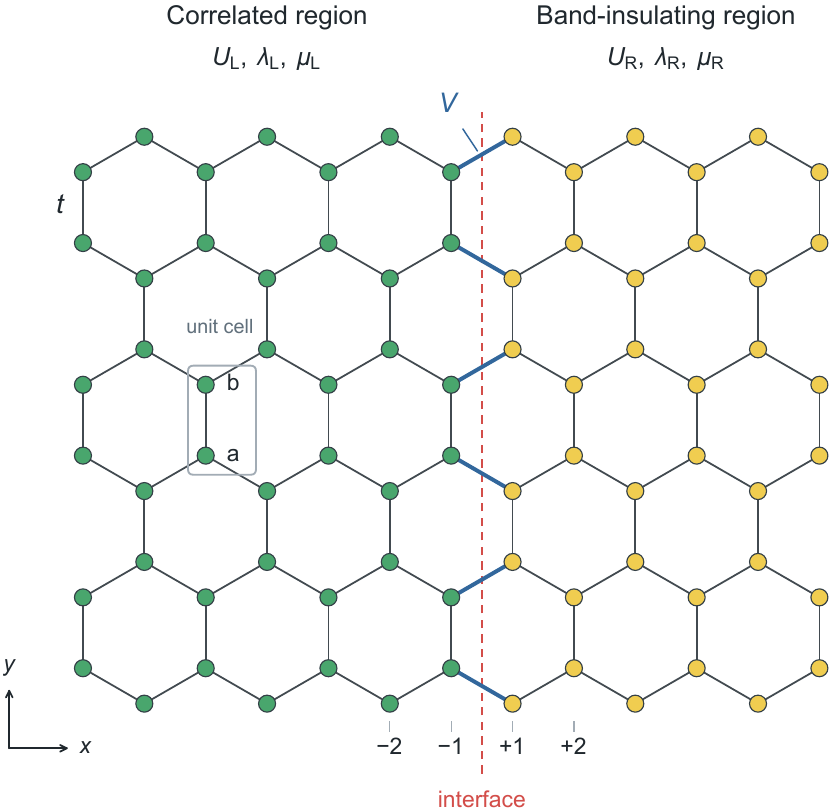}

	\caption{
	Schematic of a lateral heterostructure on a honeycomb-lattice ribbon.
Green and yellow sites denote the left correlated region and the right
weakly correlated band-insulating region, respectively.
Here $\lambda_L$ and $\lambda_R$ denote the spin-orbit coupling strengths
in the left and right regions, respectively, and $\mu_L$ and
$\mu_R$ are the corresponding staggered sublattice potentials.
The interaction strength $U_L$ can be tuned across the paramagnetic
Mott-localization transition.
The red dashed line marks the interface.
Gray and blue bonds denote intraregion hopping $t$ and interfacial
hopping $V$, respectively.
The highlighted unit cell contains the two sublattice sites $\alpha=a,b$.
The ribbon is finite along $x$, which labels unit cells perpendicular to
the interface, and periodic along $y$.
	}
	\label{fig:honeycomb geometry}
\end{figure}

We consider a lateral interface in a two-dimensional honeycomb lattice. The
heterostructure consists of a strongly correlated left region driven close
to or into a paramagnetic Mott-localized state and a weakly correlated
right region in a band-insulating state. Depending on its band parameters,
the right region can realize either a topologically trivial band insulator
or a quantum spin Hall insulator.

As illustrated in Fig.~\ref{fig:honeycomb geometry}, the $x$ direction is
chosen perpendicular to the interface. The system is translationally
invariant along the interface, so that the momentum $k_y$ parallel to it is conserved
and the problem decomposes into independent one-dimensional chains labeled by $k_y$.
In this ribbon representation, a lattice site is
denoted by $i=(x,\alpha)$, where $x$ labels the unit cells perpendicular to
the interface and $\alpha=a,b$ distinguishes the two inequivalent sites
within each unit cell.

To describe the two regions on equal footing, we employ the topological
Hubbard model
\cite{Kane2005a,Kane2005b,Rachel2010,Hohenadler2011},
\begin{align}
	H
	&=
	H_0+H_{\mathrm{hyb}}
	\nonumber\\
	&=
	H_{\mathrm{hub}}+H_{\mathrm{so}}+H_{\mathrm{hyb}},
	\label{eq:THM}
\end{align}
where $H_0=H_{\mathrm{hub}}+H_{\mathrm{so}}$ collects all intraregion
terms, including the interactions.
The spin-independent nearest-neighbor hopping, staggered sublattice
potential, and local Coulomb interaction are collected in
\begin{align}
	H_{\mathrm{hub}}
	={}&
	\sum_{i,\sigma}
	\mu_x\xi_\alpha
	d_{i\sigma}^{\dagger}d_{i\sigma}
	-
	t
	\sum_{\langle ij\rangle,\sigma}
	\left(
	d_{i\sigma}^{\dagger}d_{j\sigma}
	+\mathrm{h.c.}
	\right)
	\nonumber\\
	&+
	\sum_i
	\frac{U_x}{2}
	\left[
	\sum_{\sigma}
	\left(
	n_{i\sigma}-\frac{1}{2}
	\right)
	\right]^2 .
	\label{eq:HM}
\end{align}
Here $d_{i\sigma}^{\dagger}$ ($d_{i\sigma}$) creates (annihilates) an
electron with spin $\sigma=\uparrow,\downarrow$ at site $i=(x,\alpha)$,
$n_{i\sigma}=d_{i\sigma}^{\dagger}d_{i\sigma}$, and $t$ denotes the
nearest-neighbor hopping amplitude. The interaction strength is
defined piecewise in the two regions as
\[
U_x=
\begin{cases}
	U_L, & x\in L,\\
	U_R, & x\in R,
\end{cases}
\]
where $L$ and $R$ denote the left correlated and right band-insulating
regions, respectively.

The staggered sublattice potential $\mu_x\xi_\alpha$ acts in both regions, with
\[
\xi_\alpha=
\begin{cases}
	+1, & \alpha=a,\\
	-1, & \alpha=b,\\
\end{cases}\\
\]
It is defined piecewise as
\[
\mu_x=
\begin{cases}
	\mu_L, & x\in L,\\
	\mu_R, & x\in R.
\end{cases}
\]
For the trivial-BI heterostructure, we set
$\mu_L=\mu_R=0.5t$. The staggered potential produces an onsite-energy
difference between the two sublattices in each region, so that both
bulk constituents are band insulators in the noninteracting limit.
For the topological heterostructures, we instead set $\mu_L=\mu_R=0$.

Intrinsic spin-orbit coupling is introduced through a complex
next-nearest-neighbor hopping term,
\begin{equation}
	H_{\mathrm{so}}
	=
	\sum_{r=L,R}
	\lambda_{r}
	\sum_{\left\langle\left\langle ij\right\rangle\right\rangle
		\in r,\sigma}
	\left(
	e^{i\frac{\pi}{2}\nu_{ij}\sigma}
	d_{i\sigma}^{\dagger}d_{j\sigma}
	+\mathrm{h.c.}
	\right),
	\label{eq:SOCterm}
\end{equation}
where $\lambda_{r}$ denotes the spin-orbit coupling strength in region
$r=L,R$. In the spin-dependent phase factor, $\sigma=+1$ and $-1$
represent spin up and spin down, respectively, while $\nu_{ij}=\pm1$
specifies the orientation of the next-nearest-neighbor hopping path
following the Haldane convention. Since the Hamiltonian contains no
spin-flip term, $S_z$ is conserved and the spin-up and spin-down sectors
remain decoupled.

The values of $\lambda_L$ and $\lambda_R$ depend on the heterostructure under
consideration. For the trivial-BI heterostructure, we set
$\lambda_L=\lambda_R=0$.
The finite staggered potentials on both sides produce
topologically trivial band-insulating noninteracting constituents.
The left region is subsequently driven toward Mott localization by
increasing $U_L$, while the right region remains weakly correlated.

For the topological-BI heterostructure, finite spin-orbit couplings are
introduced in both regions, and the right region is chosen to realize a
quantum spin Hall insulating state. Within the present $S_z$-conserving
Kane-Mele model, the sign of $\lambda_r$ fixes the chirality of the spin-resolved
topological sectors: reversing it flips the circulation direction of the
corresponding boundary modes. We therefore refer to the equal and opposite
signs of $\lambda_L$ and $\lambda_R$ as the
same-chirality and opposite-chirality configurations, respectively.

The coupling across the interface is modeled by the nearest-neighbor
hybridization term
\begin{equation}
	H_{\mathrm{hyb}}
	=
	V
	\sum_{\langle ij\rangle\in I,\sigma}
	\left(
	d_{i\sigma}^{\dagger}d_{j\sigma}
	+\mathrm{h.c.}
	\right),
	\label{eq:Hybterm}
\end{equation}
where the sum is restricted to
bonds crossing the interface.
This term provides a kinetic channel between the two regions and plays a
central role in determining the interfacial low-energy electronic structure.
We set $t=1$ as the unit of energy, and take $V=t$, {\it i.e.}, the bare hopping
has the same magnitude across the interface and within either region.
An interfacial hopping of this order is physically
plausible for well-bonded interfaces with compatible lattice
structures and orbitals. It is also motivated by gate-defined
lateral junctions within continuous moir\'{e} materials, where
adjacent electronic phases can be created without introducing
a separate material boundary \cite{deVries2021Gate}.
We therefore take $V=t$ to be representative for a strongly coupled interface.

The topology of the weakly correlated right region is controlled by the
competition between $\lambda_R$ and $\mu_R$: intrinsic spin-orbit coupling
favors the quantum spin Hall phase, whereas the staggered sublattice
potential favors a topologically trivial band insulator. For each choice of $(\lambda_L,\mu_L)$, we determine
a reference interaction scale $U_c$
for bulk Mott localization within the
same $U(1)$ slave-spin approximation (see Secs.~B and D of the Supplemental Material~\cite{SupplementalMaterial}).
In the heterostructure calculations, $U_L$
is varied from weak coupling to
values above this reference scale, while $U_R$
remains well below the localization threshold of
the right region.

\subsection{$U(1)$ slave-spin method and observables}

To treat electronic correlations beyond the weak-coupling regime, we employ
the spatially resolved $U(1)$ slave-spin formulation
\cite{ding2024dynamical,Yu2012,Yu2013,Lin2024,Yu2017}. The physical-electron
operators are represented as
\begin{align}
	d_{i\sigma}^{\dagger}
	&=
	\frac{1}{\sqrt{2}}
	\left(
	S_{i1}^{+}+S_{i2}^{+}
	\right)
	f_{i\sigma}^{\dagger},
	\nonumber\\
	d_{i\sigma}
	&=
	\frac{1}{\sqrt{2}}
	\left(
	S_{i1}^{-}+S_{i2}^{-}
	\right)
	f_{i\sigma},
	\label{eq:slave-spin-representation}
\end{align}
where $f_{i\sigma}^{\dagger}$ ($f_{i\sigma}$) creates (annihilates) a
fermionic spinon carrying the physical spin degree of freedom, while
$S_{is}^{\pm}$, with $s=1,2$, are ladder operators of two auxiliary
$S=1/2$ slave spins describing the local charge sector. The auxiliary index
$s$ is independent of the physical spin index $\sigma$.

The enlarged Hilbert space is restricted to the physical subspace by the
local constraint
\begin{equation}
	\sum_{s=1}^{2}S_{is}^{z}
	=
	\sum_{\sigma=\uparrow,\downarrow}
	\left(
	f_{i\sigma}^{\dagger}f_{i\sigma}
	-\frac{1}{2}
	\right),
	\label{eq:slave-spin-constraint}
\end{equation}
which we impose on average through a site-dependent Lagrange multiplier
$h_i$. The complete slave-spin--spinon Hamiltonian and its saddle-point
derivation are given in Sec. A of the Supplemental Material.

At the saddle-point, the hopping terms coupling the slave-spin and
spinon sectors are factorized into products of slave-spin and spinon
expectation values. Equivalently, this decoupling can be formulated by
introducing auxiliary bond fields and evaluating them at a static saddle
point
\cite{PhysRevB.100.235113}. The resulting slave-spin and spinon Hamiltonians
are solved self-consistently together with the local constraint.

To obtain a spatially resolved solution, we further apply a local Weiss
mean-field approximation to the slave-spin sector and restrict the saddle
point to an auxiliary-spin-symmetric solution,
\begin{equation}
	\left\langle S_{i1}^{x}\right\rangle
	=
	\left\langle S_{i2}^{x}\right\rangle
	\equiv M_{x,i},
	\label{eq:Weiss mean-field}
\end{equation}
with $M_{x,i}$ chosen to be real. The resulting slave-spin polarization
renormalizes the nearest-neighbor hopping, spin-orbit coupling, and
interfacial hybridization entering the spinon Hamiltonian. Their explicit
forms are given in Sec. A of the Supplemental Material.

Using Eq.~(\ref{eq:Weiss mean-field}), the coherent amplitude associated with the
slave-spin factor $(S_{i1}^{-}+S_{i2}^{-})/\sqrt{2}$ is
$\sqrt{2}M_{x,i}$, with squared magnitude $2M_{x,i}^{2}$, which reaches 1/2 in
the fully coherent limit $M_{x,i}=1/2$. Normalizing by this reference value,
we define the local quasiparticle weight as
\begin{equation}
    Z_i=4M_{x,i}^{2}.
    \label{eq:Z_define}
\end{equation}
The unnormalized squared slave-spin amplitude is therefore
$2M_{x,i}^{2}=Z_i/2$; $Z_i$ denotes the corresponding reference-normalized
coherence measure.
Thus, $Z_i=1$ in the fully coherent limit, whereas $Z_i=0$
characterizes the Mott-localized saddle point. A finite $Z_i$ measures
local quasiparticle coherence but does not, by itself, imply metallic
behavior. Throughout this work, interfacial metallicity is identified
by finite physical-electron spectral weight at the Fermi level together
with the corresponding low-energy structure in the momentum-resolved
spectrum.

The local physical-electron spectrum is reconstructed
using a normalized approximation to the convolution of the slave-spin
and spinon Green's functions~\cite{PhysRevB.84.235115}.
The detailed saddle-point equations,
spectral reconstruction, and numerical implementation
are given in the Supplemental Material (Secs.~A and B).

The present treatment is based on a spatially resolved static $U(1)$
slave-spin saddle point supplemented by a local Weiss mean-field
approximation for the slave-spin sector, and is restricted to the paramagnetic
state. Temporal and intersite fluctuations of the bond and Weiss fields
beyond this saddle point are not included. Accordingly, the Mott localization
and quasiparticle coherence discussed below should be understood within this mean-field framework.

\section{Trivial-BI Heterostructure}

We first consider the topologically trivial heterostructure with
$\lambda_L=\lambda_R=0$, $\mu_L=\mu_R=0.5t$, and $U_R=t$.
Both bulk constituents are band insulators in the noninteracting
limit, and their coupled junction is also gapped at $U_L=U_R=0$.
This setting allows us to examine the development of low-energy
interfacial electronic states from band-insulating constituents.

Increasing $U_L$ suppresses the coherent quasiparticle weight in
the left region and drives its bulk toward Mott localization at
$U_c\simeq6.5t$ within the present slave-spin treatment.
The weakly correlated right bulk remains band insulating.
We focus on the evolution of the interfacial spectrum and the
coherence that survives near the interface after the left bulk
becomes Mott localized.

In the calculations of this section, the left and right regions each contain 40 unit cells
along the $x$ direction, labeled $x=-40,\ldots,-1$ and $x=+1,\ldots,40$, respectively,
with the interface located between $x=-1$ and $x=+1$. All results in this work are obtained
at zero temperature and half filling, corresponding to one electron per site on average.

\subsection{Interface-localized low-energy spectrum}

\begin{figure}
\centering
\includegraphics[width=\columnwidth]{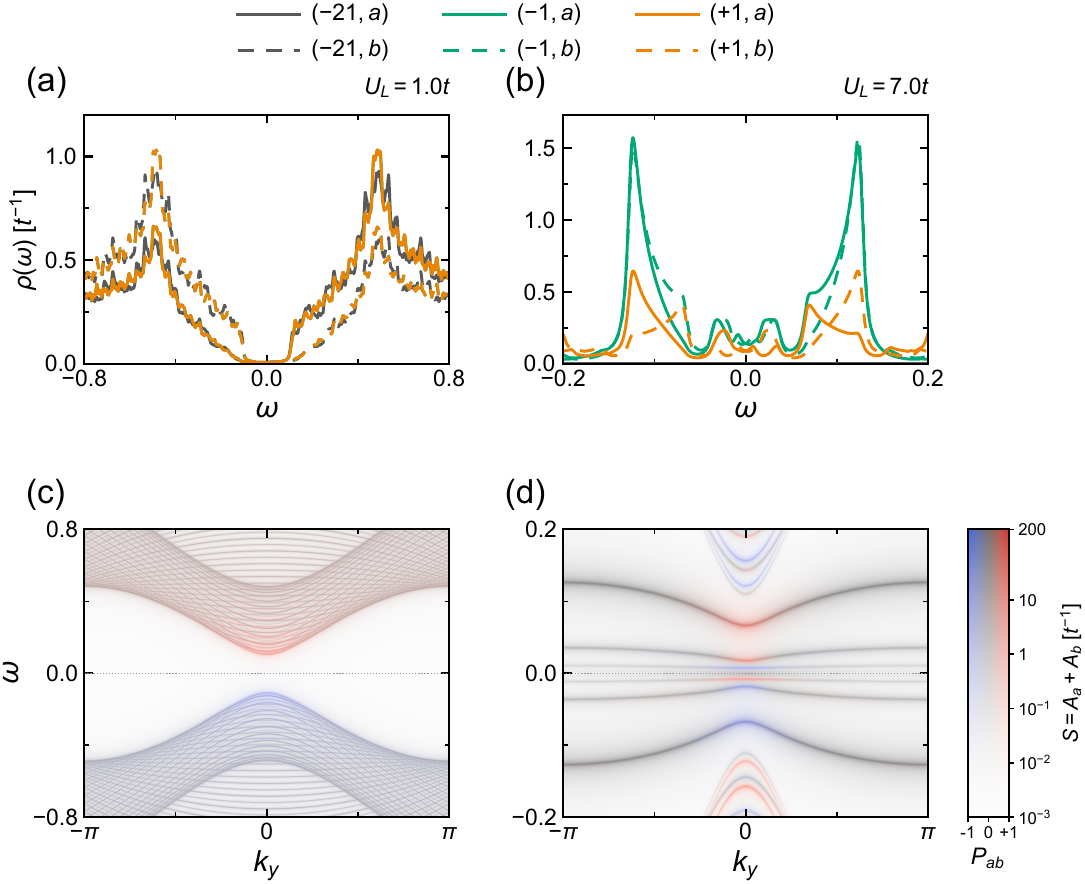}
\caption{
\textbf{(a),(b)} Physical-electron local density of states in the
trivial-BI heterostructure with $\lambda_L=\lambda_R=0$
and $\mu_L=\mu_R=0.5t$ for
\textbf{(a)} $U_L=1.0<U_c$ and
\textbf{(b)} $U_L=7.0>U_c$, where $U_c\simeq6.5$.
Gray curves correspond to a bulk-like unit cell in the left region,
$x=-21$. Green and orange curves correspond to the unit cells
immediately adjacent to the interface on the left ($x=-1$) and
right ($x=+1$), respectively.
The green and orange curves nearly
coincide in panel (a).
Solid and dashed curves resolve the sublattice sites $\alpha=a$
and $\alpha=b$, respectively.
\textbf{(c),(d)} Momentum-resolved physical-electron spectra at the
interfacial unit cell $x=-1$ for
\textbf{(c)} $U_L=1.0$ and
\textbf{(d)} $U_L=7.0$.
The shared two-dimensional color key encodes the interfacial spectral
intensity $S=A_a+A_b$ and the sublattice polarization
$P_{ab}=(A_a-A_b)/(A_a+A_b)$.
Here $A_\alpha$ denotes the coherent physical-electron
spectral function on sublattice $\alpha$ for one spin sector;
the two spin sectors are degenerate.
Darker shades indicate larger total spectral intensity.
Red and blue indicate $A_a>A_b$ and $A_b>A_a$, respectively,
while gray indicates equal sublattice weights.
Note that, unlike in
Figs.~\ref{fig:Edge-states for noninteract},
\ref{fig:cancel-edge-state for interaction}, and
\ref{fig:robust-edge-state for interaction}, red and blue here resolve
the two sublattices rather than the two spin sectors.
}
\label{fig:LDOS and spectra for trivial}
\end{figure}

Fig.~\ref{fig:LDOS and spectra for trivial}
shows the correlation-driven evolution of the low-energy spectrum.
The physical-electron local density of states (LDOS) is shown at a
representative bulk-like unit cell in the left region, $x=-21$, and
at the two unit cells immediately adjacent to the interface,
$x=-1$ and $x=+1$; solid and dashed curves correspond to the
sublattice sites $\alpha=a$ and $\alpha=b$, respectively.

For $U_L=1.0t$, the LDOS at both the bulk-like and interfacial
unit cells is strongly suppressed around the Fermi level,
as shown in Fig.~\ref{fig:LDOS and spectra for trivial}(a).
The momentum-resolved spectrum at $x=-1$ in
Fig.~\ref{fig:LDOS and spectra for trivial}(c) shows a finite
gap separating the conduction and valence bands.
Thus, the left region and the interface remain band insulating
in this weakly correlated regime.

At $U_L=7.0t>U_c$ ($U_c\simeq 6.5t$, see Sec.~\ref{sec:finite-left-potential}), the bulk-like left LDOS is strongly suppressed
throughout the displayed low-energy window, whereas substantial
spectral weight remains at $x=-1$ and $x=+1$,
as shown in Fig.~\ref{fig:LDOS and spectra for trivial}(b).
In contrast to the gapped weak-coupling spectrum,
Fig.~\ref{fig:LDOS and spectra for trivial}(d) shows dispersive
branches with appreciable interfacial weight much closer
to the Fermi level.
This contrast demonstrates the development of low-energy
interfacial electronic states from a band-insulating junction,
with interfacial coherence retained after the left bulk
becomes Mott localized.

The red and blue spectral weights in
Figs.~\ref{fig:LDOS and spectra for trivial}(c) and
\ref{fig:LDOS and spectra for trivial}(d) resolve the two inequivalent
sites within the selected interfacial unit cell.
Their different intensities reveal the sublattice character of the projected electronic states.
The low-energy interfacial spectrum at strong coupling
motivates the analysis of spatially resolved quasiparticle
coherence and band-edge spectral weight below.

\subsection{Quasiparticle coherence and band-edge spectral weight}
\label{sec:finite-left-potential}

\begin{figure}[t]
\centering
\includegraphics[width=\columnwidth]{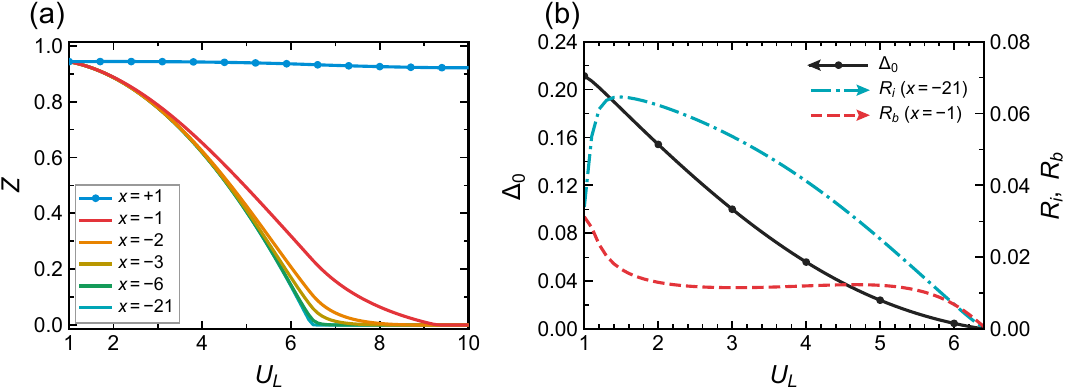}
\caption{
Interaction dependence of quasiparticle coherence and the
quasiparticle band gap for $\mu_L=\mu_R=+0.5t$.
(a) Quasiparticle weight $Z_i$ at the indicated unit cells.
The two sublattices within each unit cell have equal
quasiparticle weights.
(b) Quasiparticle band gap $\Delta_0$ at $k_y=0$
(black solid curve, left axis), together with $R_i$ at $x=-21$
(cyan dash-dotted curve) and $R_b$ at $x=-1$ (red dashed curve)
on the right axis, shown on linear scales.
The weights sum the conduction- and valence-band-edge contributions,
including $Z_i$, as defined in Eq.~(\ref{eq:band-edge-local-weight}).
Parameters are $U_R=t$, $V=t$, $\lambda_L=\lambda_R=0$,
and 40 two-sublattice unit cells per side.
}
\label{fig:finite-mu-Z-gap}
\end{figure}

Fig.~\ref{fig:finite-mu-Z-gap}(a) shows the interaction dependence
of the local quasiparticle weight $Z_i$. Increasing $U_L$ suppresses
coherence more strongly in the left bulk than near the interface.
The bulk approaches Mott localization at $U_c\simeq6.5t$, whereas
the interfacial quasiparticle weight remains approximately $0.16$
at $U_L=7t$. This spatial contrast accounts for the persistence
of interfacial spectral weight in
Fig.~\ref{fig:LDOS and spectra for trivial}.

The local repulsion competes with the staggered potential:
it disfavors double occupation of the lower-energy sublattice
and reduces the sublattice charge imbalance favored by the band
insulator. The resulting low-energy spectrum reflects this
competition together with the correlation-induced narrowing
of the coherent bandwidth.
Fig.~\ref{fig:finite-mu-Z-gap}(b) shows a pronounced decrease
of the quasiparticle band gap at $k_y=0$,
$\Delta_0=E_c(0)-E_v(0)$, as $U_L$ increases toward the
left-bulk Mott transition.

To identify the physical-electron contributions of the states
defining this gap, we also plot their combined local coherent weights,
\begin{equation}
R(x)=Z_x\sum_{n=c,v}\sum_{\alpha=a,b}
\left|\psi_n(x,\alpha;k_y=0)\right|^2 .
\label{eq:band-edge-local-weight}
\end{equation}
Here $\psi_n$ is a normalized eigenstate of the coherent Hamiltonian
for one spin sector, and $Z_x$ is the common quasiparticle weight
of the two sublattices in unit cell $x$.
The plotted quantities are $R_i=R(-21)$ in the bulk-like left cell
and $R_b=R(-1)$ at the interface.
The sum includes both band-edge states and both sublattices,
without averaging.

The band-edge states have an appreciable bulk contribution before
Mott localization. As the gap narrows near the bulk transition,
their coherent physical-electron weights at both selected positions
are strongly suppressed. These weights refer only to the two states
defining $\Delta_0$, rather than to all interfacial branches.
Their reduction therefore coexists with the finite interfacial
$Z_i$ in panel (a) and the dispersive low-energy interfacial
spectrum in Fig.~\ref{fig:LDOS and spectra for trivial}.

\subsection{BI-mediated interfacial hopping}

The microscopic origin of the enhanced interfacial coherence
can be understood by integrating out the entire
right region in an auxiliary quadratic-BI description. At fixed $k_y$ and spin, Gaussian elimination gives
the induced single-particle kernel
\begin{align}
 \Delta_R(k_y,z)
 &=T(k_y)[zI-h_R(k_y)]^{-1}T^\dagger(k_y),
 \label{eq:main-F-BI-kernel}
\end{align}
Here $h_R$ contains all right-side unit cells, $T$ is the interfacial
hopping matrix, and $z$ is the complex frequency; the left Hubbard
interaction is retained. The diagonal and off-diagonal elements of the
static kernel generate onsite shifts and hopping corrections,
respectively. For the uniform nearest-neighbor ribbon with the present
crossed interface bonds, $t_L,t_R,\mu_R>0$, and an even number
$N_R\geq2$ of right-side unit cells, the original boundary bond becomes
\begin{equation}
 t_{ab}^{\mathrm{stat}}
 =t_L+\frac{V^2}{t_R}\mathcal A_{N_R}
 \!\left(\frac{\mu_R}{t_R}\right)>t_L
 \qquad(V\ne0),
 \label{eq:main-F-enhanced-hopping}
\end{equation}
where $\mathcal A_{N_R}>0$ is the dimensionless boundary-propagation
coefficient evaluated in Sec.~F of the Supplemental Material. For
$N_R=40$ and $\mu_R/t_R=0.5$, $\mathcal A_{40}=0.147707$.
The enhancement originates from the bipartite structure
of the honeycomb lattice and the staggered potential
of the BI. An electron can virtually propagate between
the two ends of the boundary bond along the other five
edges of the adjacent hexagon. In each effective
one-dimensional channel, eliminating the remaining BI
sites at zero energy preserves the alternating signs
of the four intermediate onsite energies.
The four energy denominators therefore have a positive
product, while the product of the hopping matrix
elements is negative. Consequently, the BI-mediated
hopping reinforces the direct hopping $-t_L$.
This enhancement persists for all $\mu_R>0$.

\section{Topological-BI Heterostructure}

We next turn to heterostructures in which both regions are quantum spin
Hall insulating states in the weak-coupling limit. Unlike the trivial-BI
heterostructure, the low-energy interfacial electronic structure is
then already present in the underlying spin-orbit-coupled band spectrum.
Electronic correlations therefore primarily renormalize the coherence,
spectral weight, dispersion, and hybridization of pre-existing interfacial
modes as the left region is driven toward the Mott-localized regime.

We set $t=V=1$, $\mu_L=\mu_R=0$, and
$\lambda_L=0.2$.
For the interacting calculations,
we fix $U_R=t$. For the same-chirality configuration, we
take $\lambda_R=0.1$, whereas for the opposite-chirality configuration, we
take $\lambda_R=-0.2$. Each region contains 24 unit cells along the
$x$ direction. The right region remains weakly correlated and in the quantum
spin Hall regime, while the interaction strength $U_L$ on the left is varied
across the corresponding paramagnetic Mott-localization transition.

The terms ``same chirality'' and ``opposite chirality'' refer to the equal
and opposite signs of the spin-orbit couplings on the two sides. Within the
$S_z$-conserving Kane-Mele description, these signs determine the
orientation of the spin-resolved topological sectors, in other words,
the signs of the spin-resolved Chern numbers. The two bulk systems
nevertheless belong to the same nontrivial $\mathbb{Z}_2$ class. The
distinction considered here therefore concerns the relative spin-resolved
topological structure and the resulting interfacial spectrum, rather than
different values of the conventional $\mathbb{Z}_2$ invariant.

\begin{figure}
	\includegraphics[width=\columnwidth]{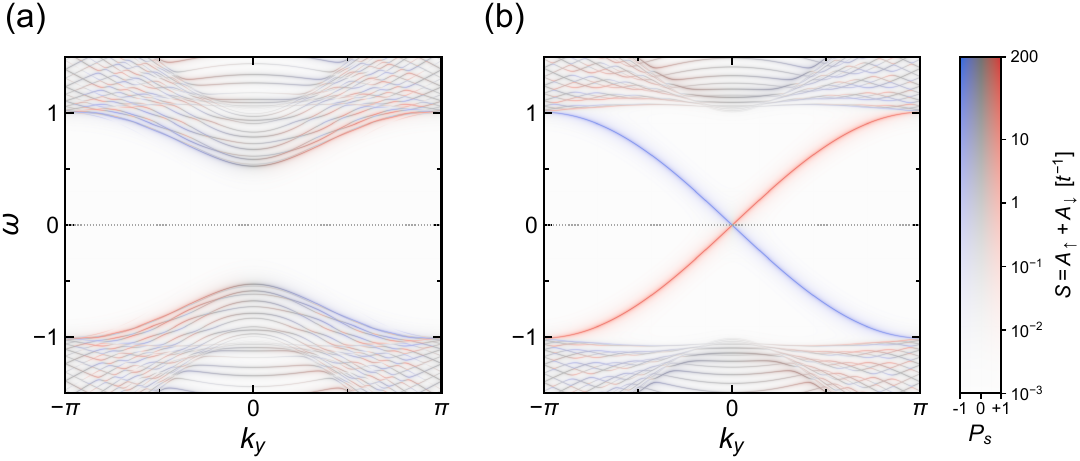}

	\caption{
	Momentum-resolved interfacial spectra of the Kane--Mele heterostructure projected onto the interfacial site $(x,\alpha)=(-1,b)$
in the noninteracting limit ($U_L=U_R=0$).
\textbf{(a)} Same-chirality configuration with
$\lambda_L=0.2$ and $\lambda_R=0.1$, in which the interfacial modes
hybridize and acquire a finite gap.
\textbf{(b)} Opposite-chirality configuration with
$\lambda_L=0.2$ and $\lambda_R=-0.2$, in which the sign reversal of the
spin-orbit coupling produces gap-crossing interfacial modes in the
$S_z$-conserving spectrum.
Darker shades indicate larger total spectral intensity.
Red and blue indicate spin-up and spin-down dominance,
respectively, while gray indicates equal spin contributions.}
	\label{fig:Edge-states for noninteract}
\end{figure}

The corresponding weak-coupling reference spectra are shown in
Fig.~\ref{fig:Edge-states for noninteract}. For the same-chirality
configuration, the two regions have the same spin-resolved topological
orientation, and the boundary modes facing each other across the interface
can hybridize and open a gap at the Fermi level. In the opposite-chirality configuration,
the sign reversal of the spin-orbit coupling forms a domain wall between
opposite spin-resolved orientations, and gap-crossing interfacial modes
remain in the $S_z$-conserving spectrum.

The boundary-mode analysis clarifies whether a crossing that is poorly
resolved in the spectral-intensity plots is gapped or gapless.
Integrating out the gapped bulk states gives the following low-energy
matrices for the two facing boundary modes at fixed spin:
\begin{align}
 h_{\mathrm s}(q)
 &=\begin{pmatrix}
 u_Lq&m_0+m_1q\\
 (m_0+m_1q)^*&u_Rq
 \end{pmatrix}+O(q^2),
 \label{eq:main-G-same-matrix}\\
 h_{\mathrm o}(q)
 &=q\begin{pmatrix}
 u_L&g_1\\g_1^*&u_R
 \end{pmatrix}+O(q^2),
 \label{eq:main-G-opposite-matrix}
\end{align}
for same chirality ($\lambda_L\lambda_R>0$) and opposite chirality
($\lambda_L\lambda_R<0$), respectively. Here $q=k_y$ is measured
from the crossing at $k_y=0$, $u_L,u_R$ describe the diagonal slopes,
and the off-diagonal entries describe intermode hybridization; the
coefficients differ between the two configurations. For the
sublattice-symmetric states with vanishing onsite fields considered
here, symmetry permits a constant hybridization $m_0$ for same
chirality but forces the entire constant matrix to vanish for opposite
chirality, including $m_0=0$. The derivation and symmetry constraints
are given in Sec.~G of the Supplemental Material.

Because the Hamiltonian contains no spin-flip terms, the spinon Hamiltonian
is block diagonal in the spin-up and spin-down sectors. The red and blue
spectral contributions in Fig.~\ref{fig:Edge-states for noninteract}
therefore correspond to the two physical spin sectors rather than to the two
spatial regions. In the opposite-chirality configuration, their
counterpropagating gap-crossing branches constitute the helical interfacial
modes of the present spin-conserving model.

\subsection{Correlation-induced suppression of interfacial coherence}

\begin{figure}
	\includegraphics[width=\columnwidth]{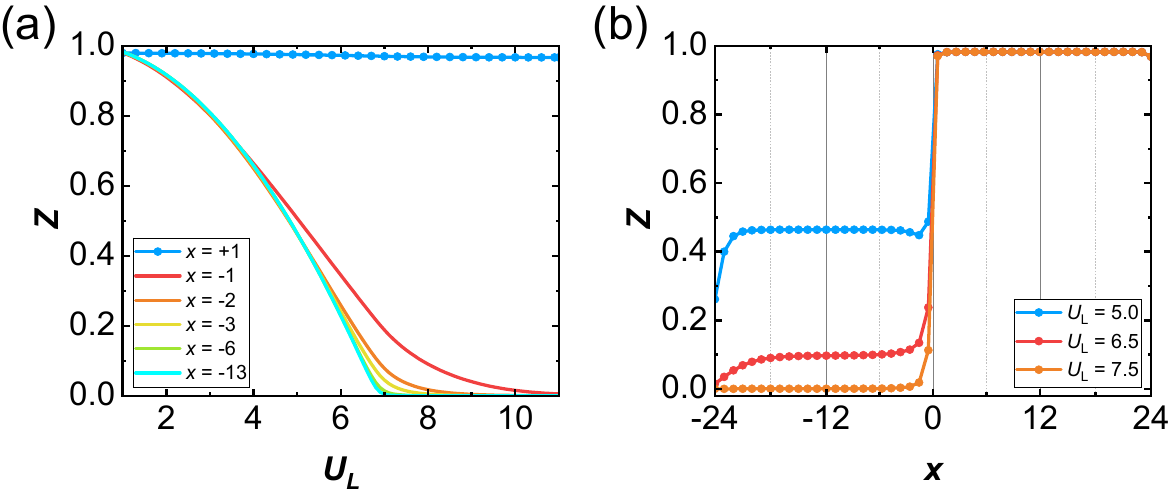}

	\caption{
\textbf{(a)} Quasiparticle weight $Z_i$ as a function of $U_L$ at
representative positions $x$ in the same-chirality topological-BI
heterostructure with $\lambda_L=0.2$ and $\lambda_R=0.1$.
\textbf{(b)} Spatial profiles of $Z_i$ for $U_L=5.0$, $6.5$, and $7.5$.
Negative and positive $x$ label unit cells in the left and right regions,
respectively, with the interface located between $x=-1$ and $x=+1$.
The suppression of $Z_i$ in the left region with increasing $U_L$ reflects
its evolution toward paramagnetic Mott localization.
    }
	\label{fig:Quasiparticle-weight for nontrivial}
\end{figure}

We first examine the correlation effects common to both chirality
configurations. As $U_L$ increases, the quasiparticle coherence of the
left region is progressively suppressed. The spatially resolved quasiparticle
weight shown in Fig.~\ref{fig:Quasiparticle-weight for nontrivial} decreases
strongly as the left region approaches the Mott-localization transition and
eventually vanishes deep in the correlated bulk for $U_L>U_c$. Starting from
the interface and moving into the Mott region, $Z_i$ decays rapidly and becomes
negligible within a few unit cells, whereas the weakly correlated right region
retains a finite quasiparticle weight.

Near the interface, a reduced but finite quasiparticle
weight survives over a limited range of interaction strengths, and the
low-energy physical-electron spectral weight of the interfacial modes is
correspondingly concentrated within a narrow interfacial region. As in
the trivial-BI heterostructure (Sec.~III.B), a finite $Z_i$ measures local
coherence rather than metallicity; whether the corresponding states are
gapped or gapless is established from the physical-electron spectra presented below.

Increasing $U_L$ renormalizes the residues, spatial
distributions, and dispersions of the interfacial modes as coherent hopping
processes involving the correlated region are reduced. The suppression of left-side
coherence therefore need not translate into a uniform reduction of the momentum-integrated
interfacial DOS, which depends on both mode weights and group velocities
(Sec.~G of the Supplemental Material).

\subsection{Chirality-dependent evolution of the interfacial spectrum}

Although correlations suppress the coherence of the interfacial states in
both configurations, their detailed spectral evolution depends strongly on
the relative signs of $\lambda_L$ and $\lambda_R$.

\begin{figure}
	\includegraphics[width=\columnwidth]{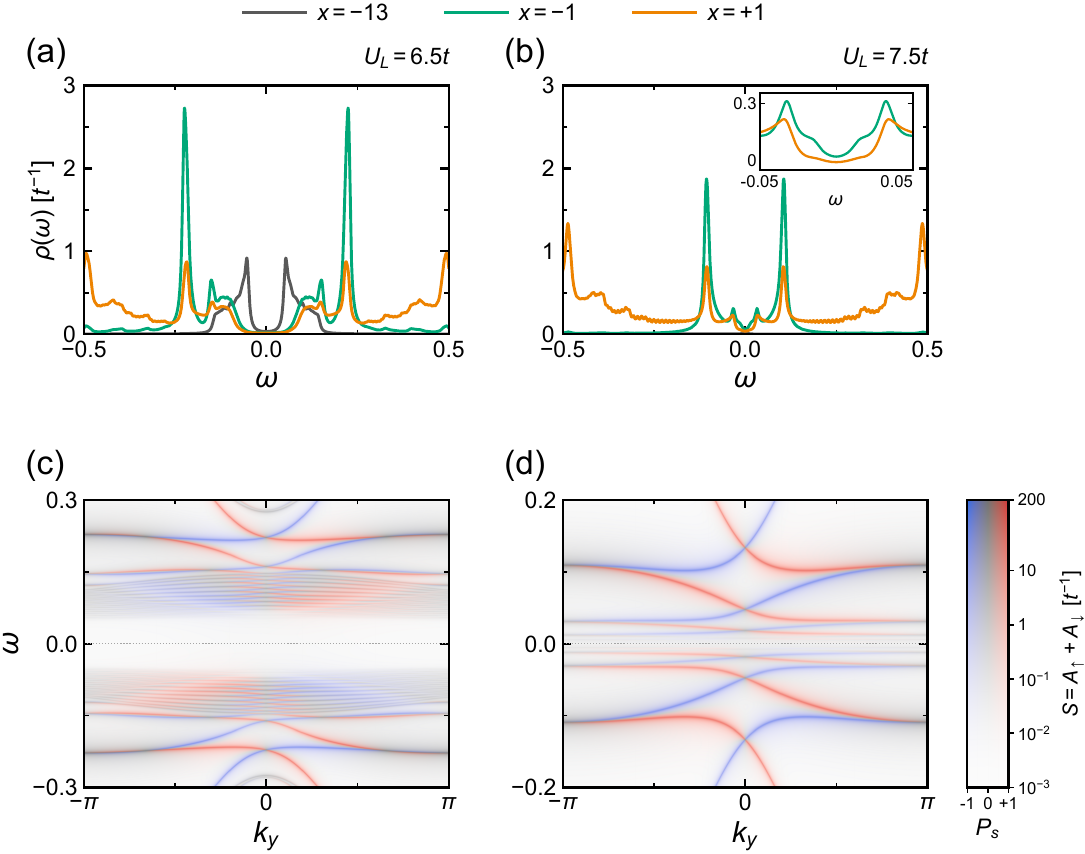}

	\caption{
    \textbf{(a),(b)} Physical-electron local density of states in the same-chirality topological-BI heterostructure ($\lambda_L\lambda_R>0$) for \textbf{(a)} $U_L=6.5<U_c$ and \textbf{(b)} $U_L=7.5>U_c$, with $U_c\simeq6.7$. The left bulk is in the correlated quantum spin Hall and Mott-localized regimes, respectively.
    Gray curves correspond to the bulk-like left site $(x,\alpha)=(-13,a)$, while green and orange curves correspond to the interfacial sites $(-1,a)$ and $(+1,a)$, respectively.
    The inset in panel (b) enlarges the low-energy interfacial LDOS at $x=-1$ and $x=+1$, showing a pronounced minimum around the Fermi level.
    \textbf{(c),(d)} Corresponding momentum-resolved interfacial spectra projected onto the site $(x,\alpha)=(-1,b)$ for \textbf{(c)} $U_L=6.5$ and \textbf{(d)} $U_L=7.5$.
    The shared two-dimensional color key encodes the interfacial spectral intensity $S=A_\uparrow+A_\downarrow$ and the spin polarization $P_s=(A_\uparrow-A_\downarrow)/S$, where $A_\sigma$ denotes the coherent physical-electron spectral function for spin $\sigma$.
    Darker colors indicate larger $S$, with a logarithmic intensity scale; red and blue indicate spin-up and spin-down dominance, respectively, while gray indicates equal spin contributions.
    The interfacial hybridization gap is strongly reduced as the coherent quasiparticle weight on the left side is suppressed.
    }
	\label{fig:cancel-edge-state for interaction}
\end{figure}

For the same-chirality configuration, the weak-coupling interfacial modes
hybridize and form a finite gap. The corresponding correlation-induced
evolution is shown in
Fig.~\ref{fig:cancel-edge-state for interaction}. For
$U_L=6.5<U_c$, the LDOS and momentum-resolved spectrum retain the
hybridization gap already present in the weak-coupling reference state. The
spin-resolved interfacial modes remain coherent on both sides of the
interface and hybridize across it.

For same chirality, a nonzero $m_0$ produces a hybridization-induced
avoided crossing at $q=0$.
When $U_L$ increases from $6.5$ to $7.5$, the left bulk becomes Mott
localized and the coherent boundary-mode coupling is strongly reduced,
although the bare interface hopping remains fixed at $V=t$.
The calculated $|m_0|$ decreases from $0.1142543t$ to $0.0044539t$,
by a factor of about $26$.
The strongly reduced hybridization brings the interfacial
branches close to the Fermi level. The spectrum consequently
appears nearly gapless on the energy scale shown in
Fig.~\ref{fig:cancel-edge-state for interaction}(d).
The inset of Fig.~\ref{fig:cancel-edge-state for interaction}(b)
shows a pronounced semimetal-like suppression
of the interfacial LDOS at $\omega=0$, with spectral
weight on both sides.
Thus, low-energy interfacial states persist after the
left bulk becomes Mott localized.

For opposite chirality, the constant matrix vanishes, so both branches
cross zero energy at $q=0$. The momentum-dependent hybridization
$g_1q$ changes their velocities but cannot open a gap at this crossing.
For both $U_L=6.5$ and $7.5$, the calculated branches have nonzero
velocities and finite physical-electron residues, with the spin-up
and spin-down channels propagating in opposite directions. Thus,
gapless helical interfacial channels persist despite the reduced
spectral intensity. This contrasts with the finite constant
hybridization and avoided crossing in the same-chirality configuration
(Sec.~G of the Supplemental Material).

\begin{figure}
	\includegraphics[width=\columnwidth]{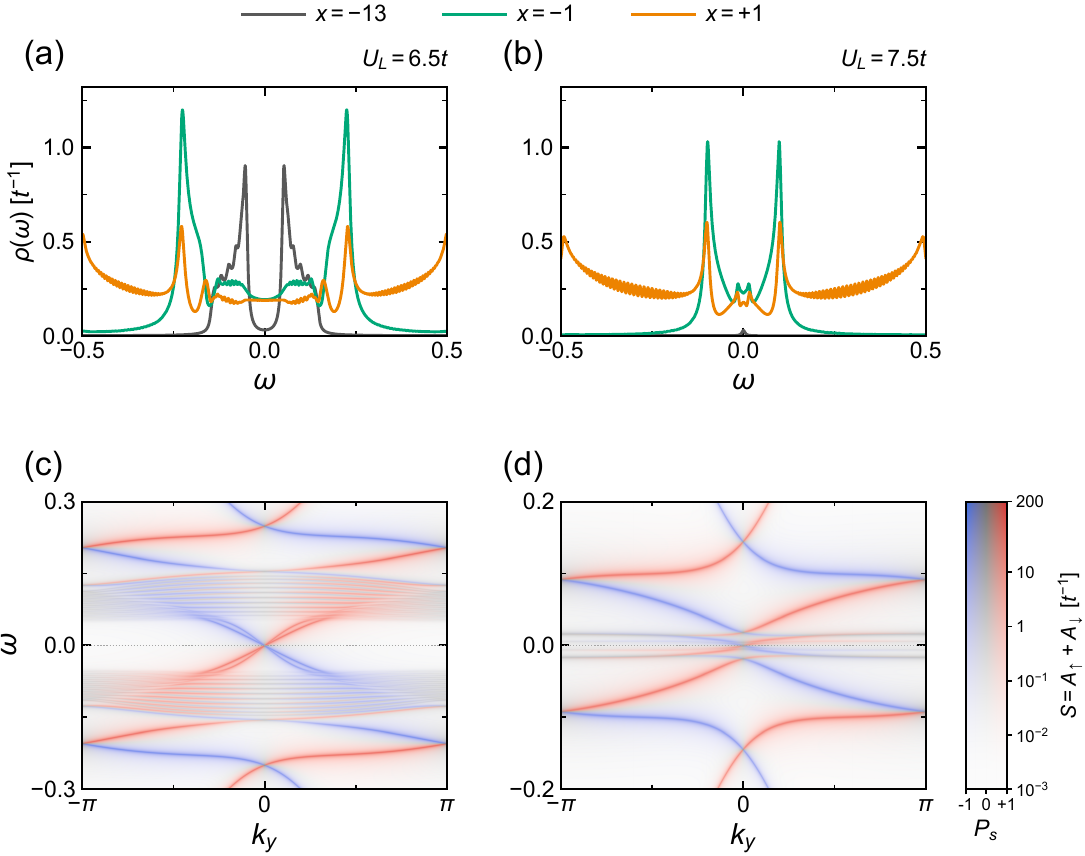}

	\caption{
    \textbf{(a),(b)} Physical-electron local density of states in the opposite-chirality topological-BI heterostructure ($\lambda_L\lambda_R<0$) for \textbf{(a)} $U_L=6.5<U_c$ and \textbf{(b)} $U_L=7.5>U_c$, with $U_c\simeq6.7$.
    The left bulk is in the correlated quantum spin Hall and Mott-localized regimes, respectively.
    Gray curves correspond to the bulk-like left site $(x,\alpha)=(-13,a)$, while green and orange curves correspond to the interfacial sites $(-1,a)$ and $(+1,a)$, respectively.
    \textbf{(c),(d)} Corresponding momentum-resolved interfacial spectra projected onto the site $(x,\alpha)=(-1,b)$ for \textbf{(c)} $U_L=6.5$ and \textbf{(d)} $U_L=7.5$.
    The horizontal axis is the momentum $k_y$ parallel to the interface.
    The shared two-dimensional color key encodes the interfacial spectral intensity $S=A_\uparrow+A_\downarrow$ and the spin polarization $P_s=(A_\uparrow-A_\downarrow)/S$, where $A_\sigma$ denotes the coherent physical-electron spectral function for spin $\sigma$.
    Darker colors indicate larger $S$, with a logarithmic intensity scale; red and blue indicate spin-up and spin-down dominance, respectively, while gray indicates equal spin contributions.
    The gap-crossing branches persist across the left-bulk Mott-localization transition, while their spectral weight and dispersion are strongly renormalized.
    }
	\label{fig:robust-edge-state for interaction}
\end{figure}

As $U_L$ increases through the Mott-localization transition
(as shown in Fig.~\ref{fig:robust-edge-state for interaction}(c) and (d)), the
gap-crossing structure remains visible, although correlations strongly
renormalize its observable properties: the coherent contribution from the
correlated side is reduced, the interfacial dispersion narrows, and the
characteristic velocities of the gap-crossing branches decrease.

At $U_L=7.5>U_c$, dispersive interfacial branches with
finite physical-electron residues persist despite the reduced left-side
coherence. The unbroadened full-ribbon calculation further supports this gapless
behavior. The coherent physical-electron contact DOS, summed over the
four contact orbitals and both spins, remains finite and nearly
unchanged: at $\omega=10^{-5}t$, it is $1.48842/t$ for $U_L=6.5$
and $1.48564/t$ for $U_L=7.5$. The spectral weight integrated over a
small symmetric energy window also grows linearly with the window
width. These results corroborate the gapless interfacial channels
identified by the effective boundary-mode matrix, despite the reduced
left-side coherence (Sec.~G of the Supplemental Material).
In addition to these low-energy features, the spectra at
$U_L=7.5t$ display steep branches near $k_y=0$ and
$\omega\simeq0.2t$ [Figs.~6(d) and 7(d)].
These branches are predominantly derived from the right-side
TI boundary states and become visible in the left-side local
spectrum through interfacial hybridization (see Figs.~S10 and S11 of the Supplemental Material).

For the topological-BI configurations examined here, no intra-unit-cell
sublattice charge redistribution occurs near the interface. At $\mu_L=\mu_R=0$
and half filling, particle-hole symmetry pins the local occupation to
$n_i=1$ on every site, so the
compensated sublattice polarization found in the trivial-BI
heterostructure is symmetry-forbidden. The low-energy response is
therefore not accompanied by any charge-reconstruction pattern.

The topological interfacial spectral weight nevertheless remains spatially
localized near the interface and decreases rapidly with distance from it.
This localization is primarily inherited from the bulk band gaps and the
spatial structure of the interfacial modes, whereas correlations mainly
renormalize their coherence, spectral weight, dispersion, velocity, and
hybridization.
By contrast, in the trivial junction, both constituents
are band insulators in the noninteracting limit.
As the interaction increases, the quasiparticle gap
narrows and dispersive interfacial states approach
the Fermi level. These states persist even after the
correlated bulk becomes Mott localized.

The comparison between the representative trivial-BI and topological-BI
heterostructures should be understood qualitatively. The two sets of
calculations differ in the spin-orbit couplings $\lambda_{L,R}$,
the staggered potential $\mu_{L,R}$, the width of the ribbon, and the corresponding reference
interaction scale $U_c$. The results therefore reveal two contrasting
interfacial mechanisms within the parameter regimes examined here, rather
than constituting a controlled one-parameter interpolation between trivial
and topological band structures.

\section{Discussions and Conclusions}

We have investigated the low-energy electronic states of lateral
Mott--band-insulator heterostructures using a spatially resolved
$U(1)$ slave-spin approach. Our results identify two distinct interfacial
mechanisms in representative trivial and topological junctions.

For the trivial junction, both noninteracting bulk constituents
are band insulators. Increasing the local repulsion competes with
the staggered-potential-induced sublattice charge imbalance and
strongly reduces the quasiparticle band gap.
As the left bulk becomes Mott localized, its coherent spectral
weight is suppressed, while dispersive low-energy electronic
states persist near the interface. The spatially resolved
quasiparticle weights and the BI-mediated hopping corrections
provide complementary evidence for the enhanced resilience
of interfacial coherence.

For the topological junctions studied, correlations reshape the low-energy
interfacial spectrum by renormalizing pre-existing boundary modes. In the
same-chirality configuration, Mott localization on the left strongly
suppresses coherent hybridization between the facing boundary modes even
though the bare interface hopping remains fixed at $V=t$, substantially
reducing the hybridization gap. In contrast, the opposite-chirality
configuration retains gapless interfacial channels with a finite low-energy
physical-electron contact DOS despite the reduced left-side quasiparticle
coherence and mode velocities, while particle-hole symmetry precludes any
accompanying charge redistribution.

Taken together, these results show that correlations and band topology play
distinct but complementary roles at Mott--band-insulator interfaces. Interplay of interfacial hybridization and correlations
can sustain low-energy coherent interfacial states in a junction
with band-insulating noninteracting constituents, whereas in a topological heterostructure correlations primarily
renormalize the coherence, dispersion, and hybridization of pre-existing
interfacial modes. In the first two cases, Mott localization produces
a nearly gapless interfacial spectrum, reminiscent
of that associated with a change in bulk topology. In the opposite-chirality junction, the enhanced
low-energy LDOS on the correlated side reflects
the renormalization of pre-existing interfacial modes. While these results imply that Mott localization indeed could host intrinsic topology even without any band topology ingredients, as suggested by the calculation of Ref. \cite{Sen2020Mott}, how to characterize the topology of such a Mott insulator remains an open question.

These findings bear directly on moir\'e quantum matter based on
transition-metal dichalcogenides. Twisted TMD homobilayers such as
twisted MoTe$_2$ realize the honeycomb-lattice Kane--Mele--Hubbard model
studied here, with an Ising spin-orbit coupling that conserves
$S_z$~\cite{Wu2019TMDTI,Qiu2023PRX}, and a perpendicular displacement
field acts as a layer-pseudospin potential analogous to the staggered
sublattice potential $\mu$. Electric fields can tune the half-filled
system between quantum spin Hall and Mott-localized
regimes~\cite{Kang2024FQSH}, which is relevant to the correlation-driven evolution
of the left region of our heterostructures. Lateral junctions of the
type modeled here could therefore be approached in gate-defined
geometries, with adjacent moir\'e regions held at different displacement
fields or effective interaction strengths, or at naturally occurring
domain boundaries. Our results predict concrete spectroscopic signatures
for such junctions: a strong reduction of the
quasiparticle band gap accompanied by persistent low-energy
interfacial spectral weight in trivial junctions; a strong
suppression of the hybridization gap at same-chirality
topological junctions; and persistent gap-crossing
channels at opposite-chirality junctions
whose weights and velocities are renormalized by correlations,
while their low-energy contact DOS remains nearly unchanged
between the two interaction strengths examined.
 The strong suppression of coherent boundary-mode
hybridization near Mott localization suggests that gating one side
across its Mott transition can substantially tune the interfacial
low-energy response.

Our results also provide a novel platform to manipulate exotic spin correlations in Mott insulators.
Many exotic quantum magnetic materials, such as the Kitaev material candidate $\alpha$-RuCl$_3$ \cite{Kitaev2006,Winter2017}, are also Mott insulators. These are promising platforms for applications in quantum computation. However, direct magnetic manipulation is difficult, while electric manipulation is also difficult due to the large Mott-charge gap. Previous works used metal-insulator interfaces \cite{Oka2005,Milano2022,Mashhadi2018RuCl3,Biswas2019Graphene,Zhou2019RuCl3,Rizzo2020Plasmons,Rizzo2022PN,Rossi2023ChargeTransfer,Klaproth2022MnPc} to engineer more controllable devices.
Related theoretical studies have explored probes of fractionalized
excitations and the effects of impurities and proximity coupling
on quantum spin liquids and related materials
\cite{Aasen2020Electrical,Klocke2021Anyon,Dhochak2010Impurities,
Vojta2016Kondo,Wang2021Kondo,Shi2023GrapheneKitaev}.
Our results suggest that BI/TI-MI heterostructures could provide additional degrees of freedom for
controlling and engineering interfacial electronic states. Depending on the junction, the interfacial spectrum
can be either gapped or gapless. Its strong sensitivity
to electronic correlations suggests a possible route
to electrical control of the interfacial states.

Several caveats are in order. We have focused on the charge dynamics of a
paramagnetic Mott insulator, whereas Mott states in real materials
typically develop magnetic order at low temperature; how the interfacial
reconstruction competes or cooperates with magnetic ordering is an
interesting open question. Longer-range Coulomb interactions, lattice
relaxation, and disorder, all relevant in moir\'e structures, may modify
the quantitative spatial profiles found here.
The symmetry-based constraints remain robust against
perturbations that preserve the relevant symmetries.
This distinction provides a route
for controlling low-energy electronic states through the combined tuning
of interaction strength, interfacial coupling, and band topology.

\begin{acknowledgments}
We thank W. Yu for useful discussions. The work at Anhui University is supported by the National Key R\&D Program of the MOST of China (Grant No. 2022YFA1602603). The work at Renmin University is supported by the National Key R\&D Program of China (Grant No. 2023YFA1406500), and the National Natural Science Foundation of China (Grant No. 12334008).
\end{acknowledgments}

\onecolumngrid
\clearpage
\raggedbottom
\begingroup
\centering
{\large\bfseries Supplemental Material for ``Emergent low-energy interface states across Mott-band insulator heterostructures''\par}
\vspace{11.5pt}
Yunlong Wang,$^{1}$ Rong Yu,$^{1,\,*}$ and Wenxin Ding$^{2,\,\dagger}$\par
\vspace{3.5pt}
{\small\itshape
$^{1}$School of Physics and Key Laboratory of Quantum State Construction and Manipulation (Ministry of Education), Renmin University of China, Beijing, 100872, China\par
$^{2}$School of Physics, Anhui University, Hefei, Anhui Province, 230601, China\par}
\vspace{3pt}
{\small (Dated: \today)\par}
\endgroup
\vspace{18pt}

\setcounter{equation}{0}
\renewcommand{\theequation}{S\arabic{equation}}

\setcounter{figure}{0}
\renewcommand{\thefigure}{S\arabic{figure}}

\setcounter{table}{0}
\renewcommand{\thetable}{S\Roman{table}}

\section*{A. Details of the $U(1)$ slave-spin formulation}

\subsection*{1. Slave-spin representation and local constraint}

To treat effects of strong electronic correlations in the system,
we employ the $U(1)$ slave-spin approach,
which provides a unified description of
coherent quasiparticles and Mott localization while preserving the fermionic
statistics of the physical electrons
\cite{sm-ding2024dynamical,sm-Yu2012,sm-Yu2013,sm-Lin2024,sm-Yu2017}.

Within this framework, the physical electron operators are represented as
\begin{align}
	d_{i\sigma}^{\dagger}
	&=
	\frac{1}{\sqrt{2}}
	\left(
	S_{i1}^{+}+S_{i2}^{+}
	\right)
	f_{i\sigma}^{\dagger},
	\nonumber\\
	d_{i\sigma}
	&=
	\frac{1}{\sqrt{2}}
	\left(
	S_{i1}^{-}+S_{i2}^{-}
	\right)
	f_{i\sigma},
	\label{eq:supp-slavespin}
\end{align}
where $f_{i\sigma}^{\dagger}$ ($f_{i\sigma}$) creates (annihilates) a
fermionic spinon carrying the physical spin flavor $\sigma$ at site $i$, and
$S_{is}^{\pm}$, with $s=1,2$, are ladder operators of two auxiliary
$S=1/2$ slave spins associated with the charge degree of freedom. Here we
choose
the auxiliary index $s$ to be
independent of the physical spin index $\sigma$. This representation
separates the spin-carrying fermionic spinon sector from the charge-carrying slave-spin sector.

To remain within the physical subspace of the enlarged Hilbert space, we impose the local constraint:
\begin{equation}
	\sum_{s=1}^{2}S_{is}^{z}
	=
	\sum_{\sigma=\uparrow,\downarrow}
	\left(
	f_{i\sigma}^{\dagger}f_{i\sigma}
	-\frac{1}{2}
	\right),
	\label{eq:supp-constraint}
\end{equation}
which is enforced on average through a site-dependent Lagrange multiplier $h_i$.

In this representation, the Hamiltonian of the heterostructure can be rewritten as
\begin{equation}
	H=H_S+H_f+H_t-\sum_i h_i,
	\label{eq:supp-hamiltonian}
\end{equation}
where
\begin{equation}
	H_S
	=
	\sum_i
	\frac{U_i}{2}
	\left(
	\sum_{s=1}^{2}S_{is}^{z}
	\right)^2
	-
	\sum_{i,s}h_iS_{is}^{z},
	\label{eq:supp-HS}
\end{equation}
and
\begin{equation}
	H_f
	=
	\sum_{i,\sigma}
	\left(
	h_i+\mu_x\xi_\alpha
	\right)
	n^f_{i\sigma}.
	\label{eq:supp-Hf}
\end{equation}
Here $H_S$ contains the local slave-spin dynamics generated by the site-dependent Hubbard
interaction and the constraint field across the heterostructure, while $H_f$ covers the onsite terms of fermionic
spinons associated with the constraint and the staggered sublattice
potential. The constant term $-\sum_i h_i$ does not enter the Hamiltonian matrices diagonalized at fixed $h_i$,
but must be retained in the saddle-point free energy.

$H_t$ describes kinetic processes that couple the slave-spin
and spinon sectors:
\begin{align}
	H_t
	={}&
	-\frac{t}{2}
	\sum_{\langle ij\rangle,\sigma}
	\left[
	\left(
	\sum_{s=1}^{2}S_{is}^{+}
	\right)
	\left(
	\sum_{s=1}^{2}S_{js}^{-}
	\right)
	f_{i\sigma}^{\dagger}f_{j\sigma}
	+\mathrm{h.c.}
	\right]
	\nonumber\\
	&+
	\frac{1}{2}
	\sum_{\langle\langle ij\rangle\rangle,\sigma}
	\left[
	\lambda_{ij}
	e^{i\frac{\pi}{2}\nu_{ij}\sigma}
	\left(
	\sum_{s=1}^{2}S_{is}^{+}
	\right)
	\left(
	\sum_{s=1}^{2}S_{js}^{-}
	\right)
	f_{i\sigma}^{\dagger}f_{j\sigma}
	+\mathrm{h.c.}
	\right]
	\nonumber\\
	&+
	\frac{V}{2}
	\sum_{\langle ij\rangle\in I,\sigma}
	\left[
	\left(
	\sum_{s=1}^{2}S_{is}^{+}
	\right)
	\left(
	\sum_{s=1}^{2}S_{js}^{-}
	\right)
	f_{i\sigma}^{\dagger}f_{j\sigma}
	+\mathrm{h.c.}
	\right].
	\label{eq:supp-Ht}
\end{align}
Here $\lambda_{ij}$ denotes the spin-orbit coupling on the corresponding
next-nearest-neighbor bond, taking the values $\lambda_L$ and $\lambda_R$ in
the left (strongly correlated) and right (band insulating) regimes of the heterostructure, respectively, and
the spin-dependent phase factor $\sigma=+1$ ($-1$) for spin up (down).
The last term describes hopping between nearest-neighbor sites across the interface.

\subsection*{2. Saddle-point approximation
}

To obtain a saddle-point solution, we perform a Hubbard-Stratonovich decomposition between slave spins and spinons.
First, define bond operators of slave spins and spinons
\begin{equation}
	\mathcal O_{ij}^{S}
	=
	\left(
	\sum_{s=1}^{2}S_{is}^{+}
	\right)
	\left(
	\sum_{s'=1}^{2}S_{js'}^{-}
	\right),
	\qquad
	\mathcal O_{ij}^{f,\gamma}
	=
	\sum_{\sigma}
	\Gamma_{ij,\sigma}^{\gamma}
	f_{i\sigma}^{\dagger}f_{j\sigma},
	\label{eq:supp-bond-operators}
\end{equation}
where the bond-type index
$\gamma=\mathrm{NN},\mathrm{SO},\mathrm{I}$ labels the nearest-neighbor,
the spin-orbit next-nearest-neighbor, and the interfacial hybridization bond,
respectively. The corresponding phase factors are
\begin{equation}
	\Gamma_{ij,\sigma}^{\gamma}
	=
	\begin{cases}
		1,
		& \gamma=\mathrm{NN},\\[1mm]
		e^{i\frac{\pi}{2}\nu_{ij}\sigma},
		& \gamma=\mathrm{SO},\\[1mm]
		1,
		& \gamma=\mathrm{I}.
	\end{cases}
	\label{eq:supp-bond-phases}
\end{equation}
Here $\nu_{ij}=\pm1$ specifies the orientation of the
next-nearest-neighbor hopping path.

Then, we define the Hubbard-Stratonovich fields
\begin{equation}
	Q_{ij}^{S}
	=
	\left\langle
	\mathcal O_{ij}^{S}
	\right\rangle,
	\qquad
	Q_{ij}^{f,\gamma}
	=
	\left\langle
	\mathcal O_{ij}^{f,\gamma}
	\right\rangle.
	\label{eq:supp-bond-fields}
\end{equation}
With these fields, the product of the slave-spin and spinon bond
operators in $H_t$ is factorized as
\begin{equation}
	\mathcal O_{ij}^{S}\mathcal O_{ij}^{f,\gamma}
	\rightarrow
	Q_{ij}^{S}\mathcal O_{ij}^{f,\gamma}
	+
	Q_{ij}^{f,\gamma}\mathcal O_{ij}^{S}
	-
	Q_{ij}^{S}Q_{ij}^{f,\gamma}.
	\label{eq:supp-saddle-factorization}
\end{equation}
The first term generates a renormalized spinon hopping, the second term
generates effective bond coupling between slave spins, and the last term removes the double counting of the corresponding expectation values. This decoupling retains
the particle-number-conserving channels
\cite{sm-PhysRevB.100.235113}.

For complex bond fields, Eq.~\eqref{eq:supp-saddle-factorization}
is understood together with its Hermitian-conjugate contribution. The fields
on oppositely oriented bonds satisfy
\begin{equation}
	Q_{ji}^{S}
	=
	\left(
	Q_{ij}^{S}
	\right)^{*},
	\qquad
	Q_{ji}^{f,\gamma}
	=
	\left(
	Q_{ij}^{f,\gamma}
	\right)^{*},
	\label{eq:supp-bond-conjugation}
\end{equation}
ensuring that the complete saddle-point Hamiltonian remains Hermitian.

The bond fields and Lagrange multipliers are determined by the corresponding
self-consistency conditions,
\begin{align}
	Q_{ij}^{S}
	&=
	\left\langle
	\left(
	\sum_{s=1}^{2}S_{is}^{+}
	\right)
	\left(
	\sum_{s'=1}^{2}S_{js'}^{-}
	\right)
	\right\rangle,
	\nonumber\\
	Q_{ij}^{f,\gamma}
	&=
	\sum_{\sigma}
	\Gamma_{ij,\sigma}^{\gamma}
	\left\langle
	f_{i\sigma}^{\dagger}f_{j\sigma}
	\right\rangle,
	\label{eq:supp-self-consistency-bonds}
\end{align}
together with the averaged local constraint
\begin{equation}
	\sum_{s=1}^{2}
	\left\langle
	S_{is}^{z}
	\right\rangle
	=
	\sum_{\sigma}
	\left(
	\left\langle
	f_{i\sigma}^{\dagger}f_{i\sigma}
	\right\rangle
	-\frac{1}{2}
	\right).
	\label{eq:supp-self-consistency-constraint}
\end{equation}

Here we consider a spatially resolved but static saddle point, namely, neglecting imaginary-time-dependent
fluctuations of the bond fields. To obtain a tractable
solution, the slave-spin bond couplings are further treated
within a local Weiss mean-field approximation.

We restrict the saddle point to an auxiliary-spin-symmetric solution,
\begin{equation}
	\left\langle
	S_{i1}^{x}
	\right\rangle
	=
	\left\langle
	S_{i2}^{x}
	\right\rangle
	\equiv M_{x,i},
	\label{eq:supp-weiss}
\end{equation}
and choose $M_{x,i}$ to be real.

Within this approximation, the slave-spin Hamiltonian reduces to a sum of
local two-slave-spin problems,
\begin{align}
	H_{S}^{\mathrm{MF}}
	={}&
	\sum_{i,s}
	\left[
	-\Phi_i S_{is}^{+}
	-\Phi_i^{*}S_{is}^{-}
	-h_iS_{is}^{z}
	\right]
    +
	\sum_i
	\frac{U_i}{2}
	\left(
	\sum_{s=1}^{2}S_{is}^{z}
	\right)^2.
	\label{eq:supp-HSweiss}
\end{align}
Here the self-consistent Weiss field reads
\[
\begin{aligned}
\Phi_i={}&
t\sum_{j\in\mathcal N_{\mathrm{NN}}(i)}
M_{x,j}Q_{ij}^{f,\mathrm{NN}}
-
\sum_{j\in\mathcal N_{\mathrm{SO}}(i)}
\lambda_{ij}M_{x,j}Q_{ij}^{f,\mathrm{SO}}
-
V\sum_{j\in\mathcal N_{\mathrm{I}}(i)}
M_{x,j}Q_{ij}^{f,\mathrm{I}},
\end{aligned}
\]
where
$Q_{ij}^{f,\gamma}
=\sum_\sigma\Gamma_{ij,\sigma}^{\gamma}
\langle f_{i\sigma}^{\dagger}f_{j\sigma}\rangle$
are the spinon bond fields defined above.
The sets $\mathcal N_{\mathrm{NN}}(i)$,
$\mathcal N_{\mathrm{SO}}(i)$, and
$\mathcal N_{\mathrm{I}}(i)$ contain sites neighboring to site $i$, including nearest neighbors within each (L or R) region,
next-nearest neighbors associated with spin-orbit coupling, and interfacial bonds, respectively.

The corresponding spinon Hamiltonian is
\begin{align}
	H_{f}^{\mathrm{MF}}
	={}&
	-\sum_{k_y,\sigma}
	\sum_{\langle ij\rangle}
	\left[
	T_{ij}^{\mathrm{eff}}
	e^{ik_y\delta_{ij}}
	f_{k_y,i\sigma}^{\dagger}
	f_{k_y,j\sigma}
	+\mathrm{h.c.}
	\right]
	\nonumber\\
	&+
	\sum_{k_y,\sigma}
	\sum_{\langle\langle ij\rangle\rangle}
	\left[
	\Lambda_{ij}^{\mathrm{eff}}
	e^{i\frac{\pi}{2}\nu_{ij}\sigma}
	e^{ik_y\delta_{ij}}
	f_{k_y,i\sigma}^{\dagger}
	f_{k_y,j\sigma}
	+\mathrm{h.c.}
	\right]
	\nonumber\\
	&+
	\sum_{k_y,\sigma}
	\sum_{\langle ij\rangle\in I}
	\left[
	V_{ij}^{\mathrm{eff}}
	e^{ik_y\delta_{ij}}
	f_{k_y,i\sigma}^{\dagger}
	f_{k_y,j\sigma}
	+\mathrm{h.c.}
	\right]
	\nonumber\\
	&+
	\sum_{k_y,i,\sigma}
	\left(
	h_i+\mu_x\xi_\alpha
	\right)
	f_{k_y,i\sigma}^{\dagger}
	f_{k_y,i\sigma}.
	\label{eq:supp-Hfweiss}
\end{align}
Here $\delta_{ij}$ denotes the displacement of the corresponding bond along
the translationally invariant direction. For the real saddle point we considered,
 the effective hopping amplitudes are
\begin{equation}
	\begin{cases}
		T_{ij}^{\mathrm{eff}}
		=
		2tM_{x,i}M_{x,j},\\[2mm]
		\Lambda_{ij}^{\mathrm{eff}}
		=
		2\lambda_{ij}M_{x,i}M_{x,j},\\[2mm]
		V_{ij}^{\mathrm{eff}}
		=
		2VM_{x,i}M_{x,j}.
	\end{cases}
	\label{eq:supp-effective-hopping}
\end{equation}
The bond-dependent parameter $\lambda_{ij}$ denotes the intrinsic spin-orbit
coupling on the corresponding next-nearest-neighbor bond.

The slave-spin and spinon Hamiltonians are solved self-consistently together
with the local constraint. The normalized local quasiparticle weight at each site is
defined as
\begin{equation}
	Z_i=4M_{x,i}^{2},
	\label{eq:supp-Z}
\end{equation}
Here $Z_i$ is normalized to its fully coherent reference value.
The squared mean-field amplitude of
$(S_{i1}^{-}+S_{i2}^{-})/\sqrt{2}$ is
$2M_{x,i}^{2}=Z_i/2$, whereas $Z_i=1$ at $M_{x,i}=1/2$.
This reference normalization does not rescale the effective hoppings:
Eq.~(\ref{eq:supp-effective-hopping}) still gives
$T_{ij}^{\mathrm{eff}}=t/2$ in that limit.
A paramagnetic
Mott-localized state at half filling is characterized by $M_{x,i}=0$ and
hence $Z_i=0$, corresponding to the absence of coherent quasiparticles. For $Z_i>0$, the nature of the state is decided by the quasiparticle spectrum:
a spectrum crossing the Fermi level indicates a metal, whereas a gapped
spectrum indicates an insulating (band or quantum spin Hall) state.

\subsection*{3. Physical-electron Green's function and spectral function}

We work at zero temperature and suppress the spin index. For a site
$i=(x,\alpha)$ and momentum $k=k_y$ along the interface, we define
\begin{equation}
 A_i(k,\omega)=-\frac{1}{\pi}
 \operatorname{Im}G^{R,\mathrm{el}}_{ii}(k,\omega),
 \qquad
 L_\eta(\omega)=\frac{\eta}{\pi(\omega^2+\eta^2)} .
 \label{eq:sm-A3-def}
\end{equation}
The momentum-resolved maps show the coherent part,
\begin{equation}
 A_i^{\mathrm{coh}}(k,\omega)=
 Z_i\sum_\ell |U_k^{i\ell}|^2
 L_{\eta_k}(\omega-\epsilon_{\ell k}),
 \label{eq:sm-A3-coherent}
\end{equation}
where $\epsilon_{\ell k}$ and $U_k^{i\ell}$ are the spinon eigenenergy
relative to the Fermi level and the corresponding eigenvector component.
The coherent weight is fixed by $Z_i$ in Eq.~(S18).

For the local density of states (LDOS), we also include inelastic
processes in which adding or removing a spinon excites the local
slave spins~\cite{sm-PhysRevB.84.235115}. We use a normalized approximation
to the spinon--slave-spin convolution. Let $|m_i\rangle$ be an eigenstate
of the local Weiss Hamiltonian with energy $E_{im}$, and let $m=0$
denote its ground state. For $m>0$, the excitation energies and
relative weights are
\begin{equation}
 \Omega_{im}=E_{im}-E_{i0},\qquad
 b_{im}=\sum_{s=1}^{2}|\langle m_i|S^x_{is}|0_i\rangle|^2,\qquad
 p_{im}=\frac{b_{im}}{\sum_{r>0} b_{ir}} .
 \label{eq:sm-A3-relative}
\end{equation}
Adding the two transition probabilities omits their interference.
This diagonal approximation can retain antisymmetric auxiliary
excitations that would cancel in the correlator of
$(S^x_{i1}+S^x_{i2})/\sqrt{2}$. The $p_{im}$ specify only the relative
weights within the incoherent spectrum.

With $w_{i\ell k}=|U_k^{i\ell}|^2/N_k$ and
$f_{\ell k}=\Theta(-\epsilon_{\ell k})$ ($\Theta(0)=1/2$), the two
local line shapes are
\begin{align}
 F_i(\omega)&=\sum_{\ell k}w_{i\ell k}
 L_{\eta_f}(\omega-\epsilon_{\ell k}),
 \label{eq:sm-A3-local}\\
 I_i(\omega)&=\sum_{\ell k}\sum_{m>0}w_{i\ell k}p_{im}
 \bigl[(1-f_{\ell k})
 L_{\eta_f+\eta_S}(\omega-\epsilon_{\ell k}-\Omega_{im})
 \nonumber\\
 &\hspace{35mm}
 +f_{\ell k}
 L_{\eta_f+\eta_S}(\omega-\epsilon_{\ell k}+\Omega_{im})\bigr].
 \label{eq:sm-A3-inelastic}
\end{align}
The inelastic contribution sums over all spinon momenta because
the slave-spin fluctuations are treated locally. Its two terms
describe electron addition and removal, respectively.

We normalize each line shape over the full numerical frequency window
$\mathcal W$, before restricting the plot to low energies. With
$\mathcal N[X]=\int_{\mathcal W}X(\omega)\,d\omega$,
the LDOS per spin is
\begin{equation}
 \rho_i(\omega)=
 \rho_i^{\mathrm{coh}}(\omega)+\rho_i^{\mathrm{inc}}(\omega)
 =Z_i\frac{F_i(\omega)}{\mathcal N[F_i]}
 +(1-Z_i)\frac{I_i(\omega)}{\mathcal N[I_i]} .
 \label{eq:supp-spectral-function}
\end{equation}
Thus the integrated weights satisfy
\begin{equation}
 \int_{\mathcal W}\rho_i^{\mathrm{coh}}(\omega)\,d\omega=Z_i,\qquad
 \int_{\mathcal W}\rho_i^{\mathrm{inc}}(\omega)\,d\omega=1-Z_i,\qquad
 \int_{\mathcal W}\rho_i(\omega)\,d\omega=1 .
 \label{eq:sm-A3-integrals}
\end{equation}
For the topological junctions, the plotted LDOS is the average of
the two spin sectors. In the momentum-resolved maps, red and blue
distinguish spin up and spin down for the topological junctions and
sublattices $a$ and $b$ for the trivial junction, respectively.
\par

\section*{B. Numerical implementation and model parameters}

\subsection*{1. Numerical details}

The slave-spin and spinon Hamiltonians are solved self-consistently. All
calculations reported in the main text are performed at zero temperature.
For the trivial-BI heterostructure, the left correlated region
and the right band-insulating region each contain 40 unit cells along the
$x$ direction, with translational invariance preserved along the $y$
direction. For topological-BI
heterostructures, each region contains 24 unit cells along the $x$ direction.

The reference interaction strength $U_c$ depends on
both $\lambda_L$ and $\mu_L$. Sec.~D gives the uniform-model
Mott-localization boundary at $\mu_L=0$. For the finite-potential
trivial junctions, the left bulk loses quasiparticle coherence near
$U_L\simeq6.5t$, as shown in Sec.~E and in the main text.

The LDOS is calculated using $N_k=100$ equally spaced momentum
points and Lorentzian broadenings $\eta_f=\eta_S=0.005t$.
Both spectral components are normalized over the frequency
window $\mathcal W=[-20t,20t]$.
For the momentum-resolved coherent spectra in the main text,
we use $\eta_k=0.001t$.

The coupled saddle-point equations are iterated until
the slave-spin fields, the spinon mean fields, and the site-dependent
Lagrange multipliers enforcing the local constraint are all converged
to within $10^{-4}$.

\subsection*{2. Model parameters}

Table~\ref{tab:model-parameters} summarizes the parameters used for the
representative calculations. Same- and opposite-chirality configurations
correspond to equal and opposite signs of $\lambda_L$ and $\lambda_R$,
respectively. Note also that the trivial- and topological-BI parameter
sets differ in $\lambda_{L,R}$ and $\mu_{L,R}$ (as well as in ribbon width
and the reference scale $U_c$), not in a single parameter; the comparison
drawn in the main text is therefore restricted to the representative
parameter sets listed in Table~\ref{tab:model-parameters}.

\begin{table}[H]
	\caption{
		Model parameters used for the representative heterostructure calculations.
		The quantities $N_x^L$ and $N_x^R$ denote the numbers of unit cells in the
		left and right regions, respectively. All energies are in units of $t=1$.
	}
	\label{tab:model-parameters}
	\begin{ruledtabular}

\begin{tabular}{lcccccccc}
Configuration & $\lambda_L$ & $\lambda_R$ & $U_R$
& $\mu_L$ & $\mu_R$ & $U_c$ & $V$ & $N_x^L/N_x^R$\\
\hline
Trivial-BI, band-insulating parent
& $0$ & $0$
& $1.0$ & $+0.5$
& $0.5$ & $\approx6.5$
& $1.0$ & $40/40$\\
Trivial-BI, reversed left potential
& $0$ & $0$
& $1.0$ & $-0.5$
& $0.5$ & $\approx6.5$
& $1.0$ & $40/40$\\
Trivial-BI, semimetallic parent
& $0$ & $0$ & $1.0$ & $0$
& $0.5$ & $\approx6.3$ & $1.0$ & $40/40$\\
Topological-BI, same chirality
& $0.2$ & $0.1$ & $1.0$ & $0$
& $0$ & $\approx6.7$ & $1.0$ & $24/24$\\
Topological-BI, opposite chirality
& $0.2$ & $-0.2$ & $1.0$ & $0$
& $0$ & $\approx6.7$ & $1.0$ & $24/24$\\
\end{tabular}
	\end{ruledtabular}
\end{table}

\subsection*{3. Scope and limitations of the approximation}

The calculations employ a spatially resolved $U(1)$ slave-spin theory
with a static saddle-point approximation, and the slave-spin sector is
further treated within a local Weiss mean-field approximation.
Imaginary-time fluctuations of the bond and Weiss fields, as well as
intersite fluctuations beyond the saddle point, are not included.
Consequently, the Mott-localization transition, quasiparticle weights,
and coherence scales reported here are mean-field quantities.

The contrast between the trivial-BI and topological-BI heterostructures
should be understood as a distinction between the mechanisms obtained for
the parameter sets examined, rather than as a general topological
prohibition of local charge reconstruction.

The same- and opposite-chirality terminology is based on the relative
signs of $\lambda_L$ and $\lambda_R$, the block-diagonal spin structure
of the $S_z$-conserving Kane--Mele Hamiltonian, and the corresponding
spin-resolved interfacial spectra. No exact interacting many-body
topological invariant is evaluated within the present slave-spin
calculation.

\section*{C. Parameter dependence of the trivial-BI interfacial state}

\begin{figure}
	\includegraphics[scale=0.57]{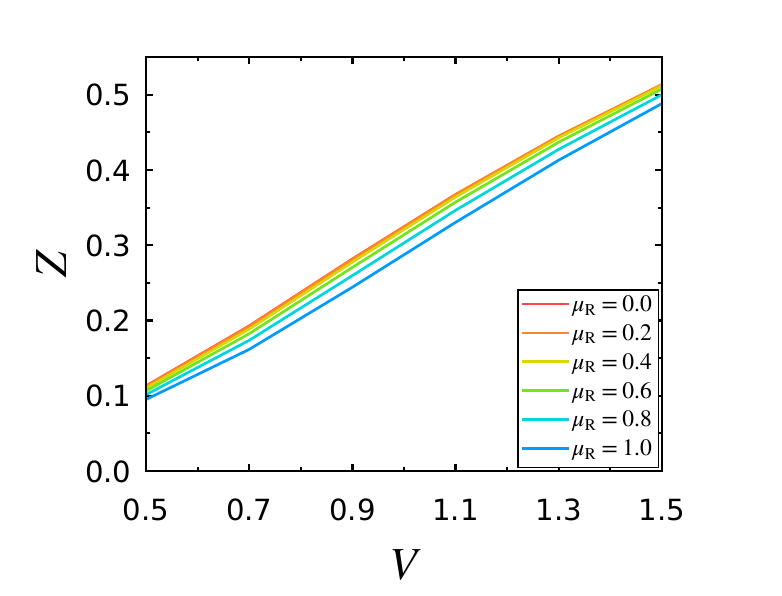}
	\caption{
    Quasiparticle weight $Z$ at the left interfacial
unit cell $x=-1$ as a function of the interfacial
hybridization strength $V$ for different values of
the right-side staggered sublattice potential $\mu_R$,
with $U_L=6.0t$, $U_R=t$, $\mu_L=0.5t$, and
$\lambda_L=\lambda_R=0$.
The $\mu_R=0$ curve serves as a reference with a
semimetallic right bulk.
    }
	\label{fig:supp-trivial-parameter-dependence}
\end{figure}

We examine the dependence of the interfacial quasiparticle coherence on the
interfacial hybridization $V$ and the staggered sublattice potential $\mu_R$
in the band-insulating region. Here $\mu_L=0.5t$, as in the main text. As shown in Fig.~\ref{fig:supp-trivial-parameter-dependence}
for the trivial-BI heterostructure, the interfacial quasiparticle weight grows
monotonically with $V$ and is progressively suppressed as $\mu_R$ increases.

These trends are consistent with the BI-mediated hopping
mechanism discussed in Sec.~F.
Increasing $V$ strengthens the kinetic coupling across the junction and
directly enhances the interfacial quasiparticle weight. A larger $\mu_R$ increases the right-side band gap and suppresses
virtual charge exchange across the interface, thereby reducing
interfacial quasiparticle coherence. The enhanced
coherence at larger $V$ is consistent with stronger local charge
fluctuations, although
Fig.~\ref{fig:supp-trivial-parameter-dependence} does not by itself
resolve the associated charge redistribution.

These results demonstrate a competition between the suppression of
interfacial coherence by the band-insulating gap and its enhancement by
the kinetic coupling across the junction. Since
Fig.~\ref{fig:supp-trivial-parameter-dependence} displays only $Z_i$,
it does not by itself establish metallic behavior; the
physical-electron spectral function provides the direct indicator
(Sec.~E below).

\section*{D. Uniform reference phase diagram}

\begin{figure}
	\includegraphics[scale=0.36]{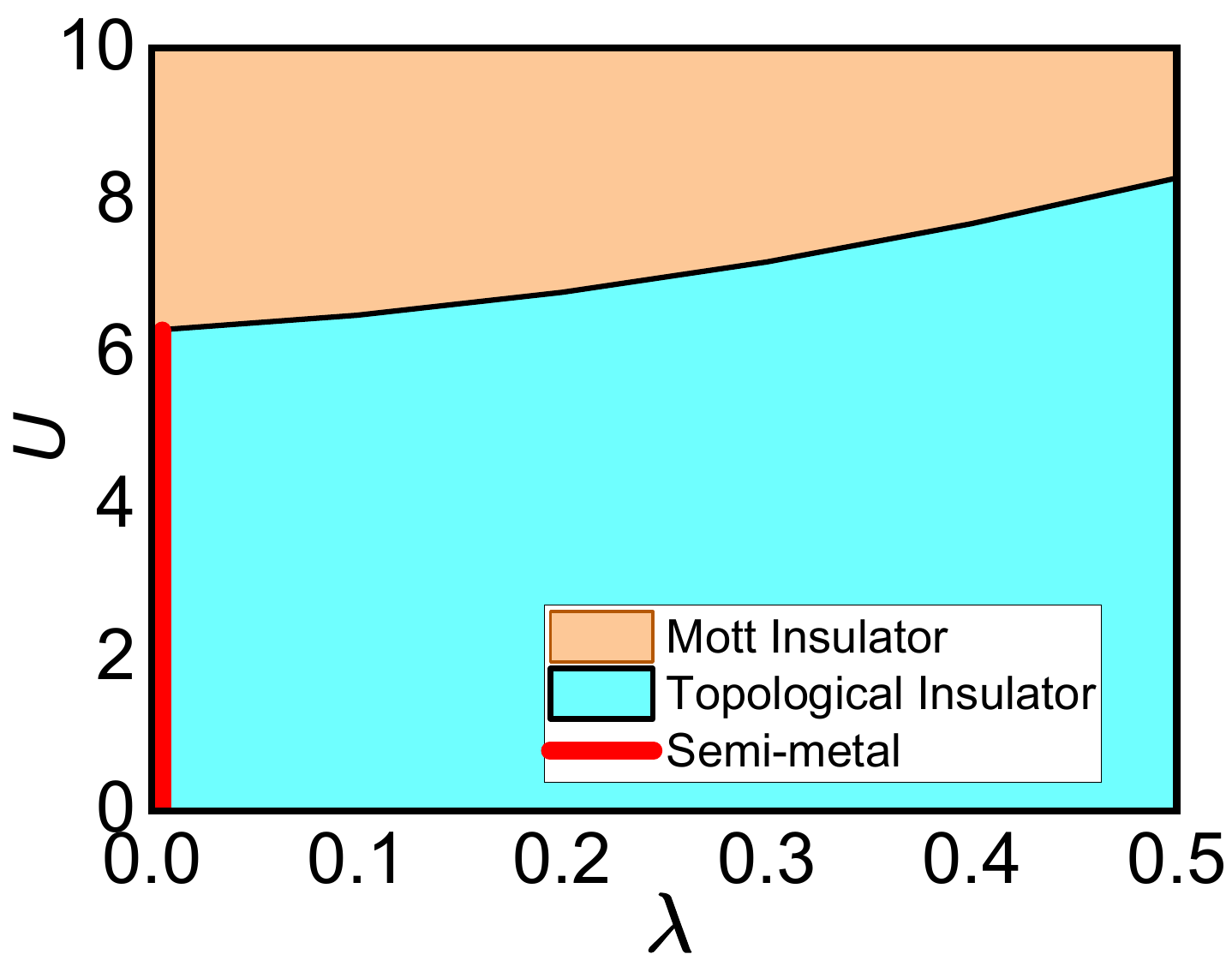}

	\caption{
		Reference paramagnetic phase diagram of the uniform
		Kane--Mele--Hubbard model at vanishing staggered sublattice
		potential, obtained within the $U(1)$ slave-spin approach.
		The black curve marks the Mott-localization boundary
		$U_c(\lambda)$ separating the quantum spin Hall insulator
		(cyan) from the Mott insulator (orange); the red line at
		$\lambda=0$ marks the Dirac semimetal.
	}
	\label{fig:supp-KMKphasediagram}
\end{figure}

Before turning to the heterostructure, we determine the ground-state
phase diagram of the corresponding uniform Kane--Mele--Hubbard model at
vanishing staggered sublattice potential within the same $U(1)$
slave-spin approach. At $U=0$, the ground state is a Dirac semimetal at
$\lambda=0$ and a quantum spin Hall insulator for any $\lambda\neq0$.
Increasing $U$ suppresses the quasiparticle weight and eventually drives
the system into a paramagnetic Mott insulator, as shown in
Fig.~\ref{fig:supp-KMKphasediagram}. The transition boundary
$U_c(\lambda)$ (black curve) increases monotonically with $\lambda$,
from $U_c\simeq6.3$ at $\lambda=0$ to $U_c\simeq6.7$ at $\lambda=0.2$;
these values serve as the reference interaction scales
for the $\mu_L=0$ trivial junction and the topological junctions.
The finite-$\mu_L$ trivial junctions are considered separately in
Sec.~E and in the main text. Because the saddle point
is restricted to paramagnetic states, $U_c(\lambda)$ marks Mott
localization within the paramagnetic sector rather than the full
ground-state phase boundary, which may be preempted by magnetic order.

\section*{E. Other left-side staggered potentials: $\mu_L=0$ and $-0.5t$}
\label{sec:supp-finite-left-potential}

The main text focuses on $\mu_L=\mu_R=+0.5t$, for which both
noninteracting bulk constituents are band insulators. Here we compare
this setting with a semimetallic left parent at $\mu_L=0$ and with
the reversed left potential $\mu_L=-0.5t$. For these junction
comparisons, $\mu_R=+0.5t$, $\lambda_L=\lambda_R=0$, and $V=t$, with 40
two-sublattice unit cells per side. Except for the bare-band reference,
the right interaction is $U_R=t$.

\subsection*{1. Semimetallic left parent: $\mu_L=0$}

\begin{figure}[H]
\centering
\includegraphics[width=0.84\textwidth]{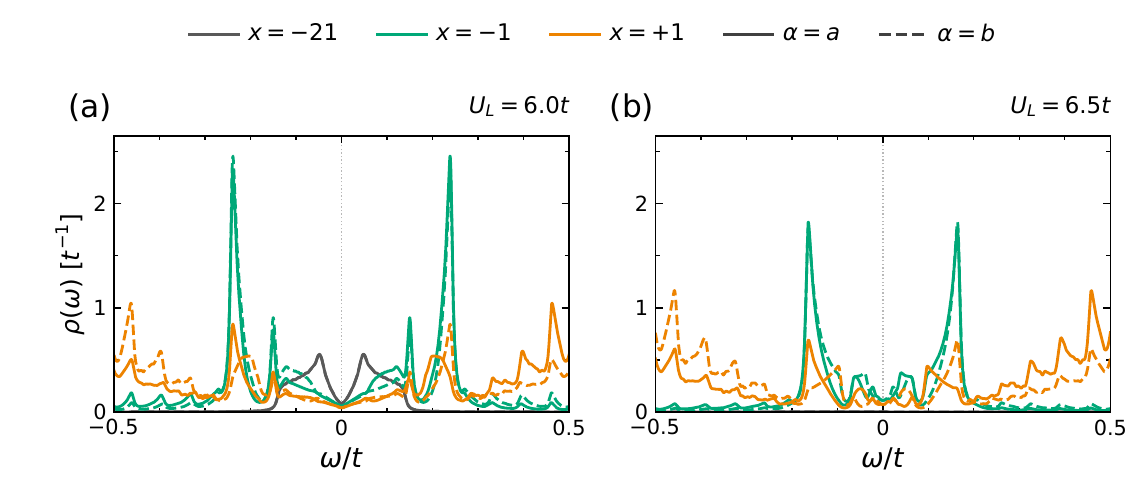}
\caption{Physical-electron local density of states
per spin
in the trivial-BI heterostructure with $\mu_L=0$ and $\mu_R=0.5t$
for (a) $U_L=6.0t<U_c$ and (b) $U_L=6.5t>U_c$,
where $U_c\simeq6.3t$.
Parameters are $\lambda_L=\lambda_R=0$, $U_R=t$, and $V=t$.}
\label{fig:sm-mu0-LDOS}
\end{figure}

For the $\mu_L=0$ junction, the left bulk is driven from a correlated
Dirac semimetal into the Mott-localized regime near $U_c\simeq6.3t$.
Fig.~\ref{fig:sm-mu0-LDOS}(a) shows the local density of states
at $U_L=6.0t<U_c$. The left bulk retains coherent spectral weight
within a narrow low-energy window, whereas pronounced,
sublattice-dependent peaks appear at the two interfacial unit cells.
For $U_L=6.5t>U_c$, the bulk-like low-energy LDOS is strongly
suppressed, but the interfacial peaks remain and move toward the
Fermi level, as shown in Fig.~\ref{fig:sm-mu0-LDOS}(b).
The momentum-resolved spectra in Fig.~\ref{fig:sm-trivial-layer-spectra}
show the corresponding dispersive interfacial subbands on both sides
of the bulk Mott transition.

\begin{figure}[H]
\centering
\includegraphics[width=0.72\textwidth]{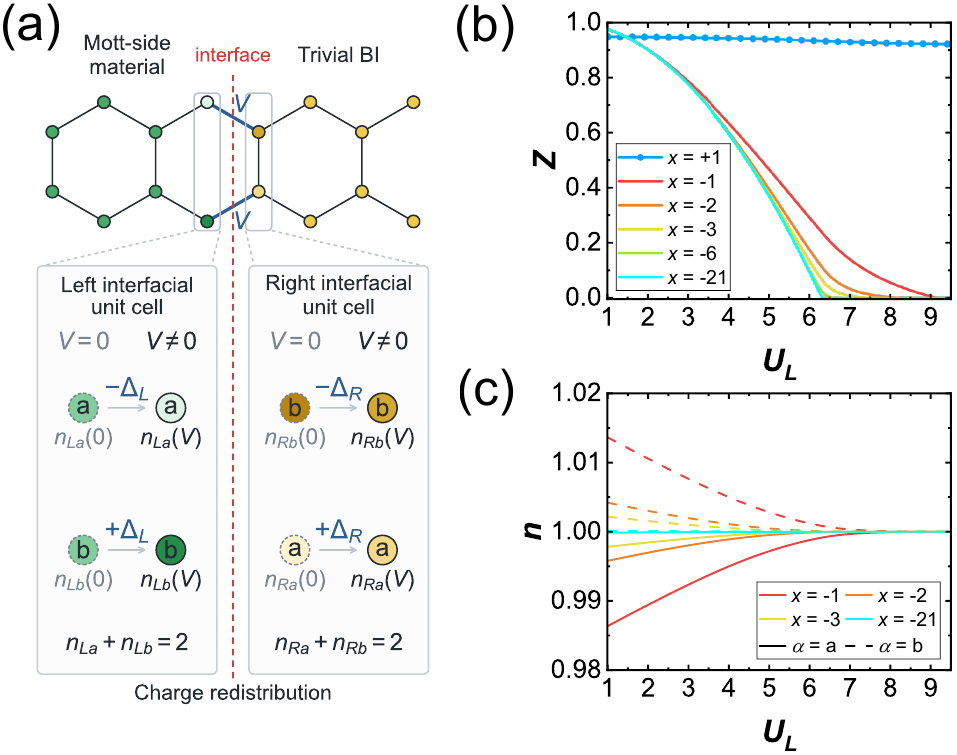}
\caption{
(a) Schematic of intra-unit-cell charge redistribution near the
interface in the trivial-BI heterostructure with
$\mu_L=0$ and $\mu_R=0.5t$.
The two sublattices are labeled $\alpha=a,b$.
The schematic compares the decoupled ($V=0$) and coupled ($V\ne0$)
configurations, with $\Delta_r=|n_{ra}(V)-n_{ra}(0)|$ ($r=L,R$)
denoting the magnitude of the occupation change.
Green and yellow distinguish the left and right materials,
respectively; darker site colors indicate larger occupations
within each material.
(b) Quasiparticle weight $Z$ as a function of $U_L$ at
representative positions $x$.
(c) Local electron occupation $n$ as a function of $U_L$ for
selected unit cells in the left region.
Solid and dashed curves correspond to $\alpha=a$ and $\alpha=b$,
respectively; half filling corresponds to $n=1$.
For the half-filled, symmetry-preserving states considered here,
$n_{xa}+n_{xb}=2$ within each unit cell.
Parameters are $\lambda_L=\lambda_R=0$, $U_R=t$, and $V=t$.
}
\label{fig:sm-mu0-charge-coherence}
\end{figure}

Fig.~\ref{fig:sm-mu0-charge-coherence}(b) shows that the quasiparticle
weight decreases more slowly near the interface than in the left
bulk. The enhanced coherent hopping near the interface, together with
hybridization with the BI, supports interfacial subbands after the
bulk coherent weight is suppressed. The local occupations in
Fig.~\ref{fig:sm-mu0-charge-coherence}(c) also exhibit a compensated
sublattice redistribution, with $n_{xa}+n_{xb}=2$.
The combined particle-hole and sublattice-exchanging symmetry
discussed in Sec.~E.2 enforces this compensation. The imbalance is
largest near the interface and decreases with increasing $U_L$.

Together with the band-insulating-parent results in the main text,
these results show that the persistence of interfacial coherence and
low-energy spectral weight beyond bulk Mott localization is not
restricted to a semimetallic noninteracting parent.

\subsection*{2. Origin of the interfacial charge redistribution}

\subsubsection*{(a) Perturbative expansion in terms of interfacial hopping}

We analyze the interfacial charge redistribution within a perturbative
approach. For definiteness, we consider the trivial heterostructure
($\lambda_L=\lambda_R=0$). The explicit four-site
example below takes $\mu_L=0$, for which the induced density
redistribution vanishes as $\mu_R\to0$
[Eq.~\eqref{eq:supp-charge-left-density}]. This limit is consistent with
the particle-hole symmetry of the $\mu_L=\mu_R=0$ topological
junctions discussed in the main text. We consider the Hamiltonian
\[
H(\boldsymbol\epsilon,V)=H_L+H_R+V\mathcal{T}+\sum_i\epsilon_i n_i .
\]
Here $H_L$ and $H_R$ are the Hamiltonians of the decoupled left and right
regions of the heterostructure,
$\mathcal{T}=\sum_{(l,r)\in\mathcal{I},\sigma}
\left(d_{l\sigma}^{\dagger}d_{r\sigma}+\mathrm{h.c.}\right)$ sums the
interfacial bonds, and $V\mathcal{T}$ describes the hybridization across
the interface $\mathcal I$. The $\boldsymbol\epsilon=\{\epsilon_i\}$ are
local probing potentials, so that
$n_i=\partial\langle H\rangle/\partial\epsilon_i$.

For nondegenerate decoupled ground states of the two regions, we treat $V$
perturbatively and expand the ground-state energy to second order:
\[
\Delta E^{(2)}(\boldsymbol\epsilon)
=-V^2\sum_{m\ne0}
\frac{|\langle m(\boldsymbol\epsilon)|\mathcal T
|0(\boldsymbol\epsilon)\rangle|^2}
{E_m(\boldsymbol\epsilon)-E_0(\boldsymbol\epsilon)}.
\]
Here $|0\rangle$ and $|m\rangle$ are the ground and excited states of the
decoupled $H_L+H_R$, retaining all bulk degrees of freedom.

The density response on either side follows from the same energy shift:
\[
\delta n_i\equiv n_i(V)-n_i(0)
=\left.\frac{\partial\Delta E^{(2)}(\boldsymbol\epsilon)}
{\partial\epsilon_i}\right|_{\boldsymbol\epsilon=0}+O(V^4).
\]
The density response includes changes in both excitation energies and many-body matrix elements. Its compensated structure follows from the symmetry discussed below.

A direct evaluation of $\delta n_i$ requires the full excitation spectra of both regions. We instead establish its generic properties from symmetry arguments.
First, the transformation $d_{i\in L(R),\sigma}\rightarrow-d_{i\in L(R),\sigma}$ sends
$V$ to $-V$ while preserving all densities. As a result,
$\delta n_i$ is even
in $V$. Moreover, at zero probing potentials, the half-filled
nearest-neighbor trivial junction with equal interfacial
hoppings is invariant under the combination of particle-hole
conjugation and sublattice exchange.
Particle-hole conjugation reverses the signs of
$\mu_{L,R}$, while sublattice exchange restores both
staggered potentials.
The combined transformation maps
$n_{sa}\rightarrow 2-n_{sb}$ and leaves the Hubbard
interactions invariant even for $U_L\ne U_R$.
If both the decoupled and coupled states preserve this symmetry together with translation invariance along the interface, the spin-summed occupations satisfy
\[
n_{sa}(V)+n_{sb}(V)=2,\qquad
\delta n_{sa}=-\delta n_{sb},\qquad s=L,R.
\]
This symmetry permits compensated intra-unit-cell charge redistribution without fixing its direction or magnitude.

\subsubsection*{(b) Analytical results for the four-site case}

To illustrate how interfacial hybridization can generate sublattice charge
redistribution without net doping, we consider a local four-site model with
two correlated sites $L_a,L_b$ and two band-insulating sites $R_a,R_b$.
We set $\lambda_L=\lambda_R=0$ and retain the interfacial bonds
$L_a$-$R_b$ and $L_b$-$R_a$. For an analytically tractable limit, the
left sites are taken to be atomic with $\mu_L=0$,
while the right sites form a
noninteracting dimer with finite hopping $t_R$ and staggered potentials
$+\mu_R$ on $a$ and $-\mu_R$ on $b$. This auxiliary model isolates local
virtual charge processes; it does not replace the full honeycomb-ribbon
calculation. In terms of physical-electron operators, its decoupled
Hamiltonian is
\begin{equation}
H_0=
\frac{U_L}{2}\sum_{\alpha=a,b}(n_{L\alpha}-1)^2
+\mu_R(n_{Ra}-n_{Rb})
-t_R\sum_\sigma
\left(d_{Ra\sigma}^{\dagger}d_{Rb\sigma}+\mathrm{h.c.}\right),
\label{eq:supp-charge-H0}
\end{equation}
where $n_{s\alpha}=\sum_\sigma d_{s\alpha\sigma}^{\dagger}d_{s\alpha\sigma}$ for $s=L$, $R$.
The perturbation is the bare interfacial hopping
\begin{equation}
H_V=V\sum_\sigma
\left(d_{La\sigma}^{\dagger}d_{Rb\sigma}
+d_{Lb\sigma}^{\dagger}d_{Ra\sigma}+\mathrm{h.c.}\right).
\label{eq:supp-charge-HV}
\end{equation}
At half filling and $V=0$, each left site is singly occupied. With the
interaction convention in Eq.~\eqref{eq:supp-charge-H0}, creating either
a doublon or a holon on one left site costs $\Delta_L=U_L/2$.
The right dimer has single-particle energies $\pm E_B=\pm\sqrt{t_R^2+\mu_R^2}$,
with the lower level doubly occupied and the upper level empty.

For $\mu_R>0$, the occupied level has a larger weight on $R_b$, whereas
the empty level has a larger weight on $R_a$. The weights on $R_b$ are
\begin{equation}
w_{b,-}=\frac{1}{2}\left(1+\frac{\mu_R}{E_B}\right),
\qquad
w_{b,+}=\frac{1}{2}\left(1-\frac{\mu_R}{E_B}\right),
\label{eq:supp-charge-band-weights}
\end{equation}
and the two weights are interchanged on $R_a$. An electron transferred
virtually from the occupied right level to $L_a$ creates a doublon on the left,
while an electron transferred from $L_a$ to the empty right level creates
a holon on the left. Both intermediate states cost $\Delta_L+E_B$, but their
matrix elements differ because of Eq.~\eqref{eq:supp-charge-band-weights}.
Writing the doublon and holon probabilities as
$D_i=\langle n_{i\uparrow}n_{i\downarrow}\rangle$ and
$H_i=\langle(1-n_{i\uparrow})(1-n_{i\downarrow})\rangle$, respectively,
second-order perturbation theory gives
\begin{equation}
\begin{aligned}
D_{La}
&=\frac{V^2}{2(\Delta_L+E_B)^2}
\left(1+\frac{\mu_R}{E_B}\right)+O(V^4),\\
H_{La}
&=\frac{V^2}{2(\Delta_L+E_B)^2}
\left(1-\frac{\mu_R}{E_B}\right)+O(V^4).
\end{aligned}
\label{eq:supp-charge-virtual-probabilities}
\end{equation}
Time-reversal symmetry makes these probabilities independent of the transferred spin.
For $L_b$, the doublon and holon probabilities are
interchanged.

With the definition of the density variation $\delta n_i=n_i(V)-n_i(0)$ and
the identity
$n_i=1+ D_i- H_i$, we obtain
\begin{equation}
\delta n_{La}=CV^2+O(V^4),\qquad
\delta n_{Lb}=-CV^2+O(V^4),\qquad
C=\frac{\mu_R}{E_B(\Delta_L+E_B)^2}.
\label{eq:supp-charge-left-density}
\end{equation}
Therefore, to second order in $V$ the total occupation of each region is unchanged, whereas the charge density is redistributed between the two sublattices, producing a local charge polarization with sublattice occupation difference $2CV^2$.
The compensation can be understood as follows: the two interfacial charge-transfer channels $R_b\rightarrow L_a$ and $L_b\rightarrow R_a$ cancel each other exactly in the total charge of each region.

The corresponding second-order ground-state energy shift is
\begin{equation}
E^{(2)}=-\frac{2V^2}{\Delta_L+E_B}.
\label{eq:supp-charge-energy-shift}
\end{equation}
Since $\partial E_{\mathrm{gs}}/\partial\mu_R=n_{Ra}-n_{Rb}$, and the
particle-hole transformation combined with sublattice exchange fixes the
total occupation on each side of this symmetric model to two, we also find
\begin{equation}
\delta n_{Ra}=CV^2+O(V^4),\qquad
\delta n_{Rb}=-CV^2+O(V^4).
\label{eq:supp-charge-right-density}
\end{equation}
These changes must be distinguished from deviations from one electron per
site: the decoupled right dimer already has
$n_{Ra}(0)=1-\mu_R/E_B$ and $n_{Rb}(0)=1+\mu_R/E_B$.
Consequently, the same sign pattern creates a sublattice polarization on
the left but reduces the pre-existing polarization on the right.

The role of spectral asymmetry can be expressed more generally while
retaining the atomic approximation on the left. If a left site $L\alpha$
couples to a single right orbital $R\beta$, let
$\rho_{R\beta}^{-}(\omega)$ and $\rho_{R\beta}^{+}(\omega)$ denote the
decoupled right subsystem's per-spin electron-removal and electron-addition
spectral densities at positive excitation energy $\omega$, respectively.
Then
\begin{equation}
\delta n_{L\alpha}
=V^2\int_0^\infty d\omega\,
\frac{\rho_{R\beta}^{-}(\omega)-\rho_{R\beta}^{+}(\omega)}
{(\Delta_L+\omega)^2}+O(V^4).
\label{eq:supp-charge-spectral-asymmetry}
\end{equation}
This form allows interactions in the right subsystem to enter through its
addition and removal spectra. Exact diagonalization of the four-site model
confirms the second-order density corrections as $V\rightarrow0$, both
for the noninteracting right dimer and upon adding
$(U_R/2)\sum_{\alpha=a,b}(n_{R\alpha}-1)^2$ with $U_R=1$.

\subsubsection*{(c) Connection to the full junction}

In the atomic-left, weak-hybridization limit, sublattice-selective virtual
hopping provides a microscopic mechanism for compensated charge
redistribution at the interface. The asymmetry between the right-side
electron-addition and electron-removal spectra produces unequal doublon
and holon probabilities on the correlated side. Under the symmetry
conditions specified above, the resulting density changes compensate
within each paired unit cell. This local picture establishes the mechanism,
the even-in-$V$ scaling, and the compensated structure of the redistribution;
in the full ribbon calculation
(Fig.~\ref{fig:sm-mu0-charge-coherence}), the direction
of the polarization is set by the detailed interface connectivity and
band structure.

The density polarization is governed by $ D_i- H_i$,
whereas local charge fluctuations depend on $ D_i+ H_i$.
Interfacial metallicity is assessed separately from the low-energy
physical-electron spectral function of the self-consistent ribbon calculation.

\subsection*{3. Reversed left staggered potential: $\mu_L=-0.5t$}

We next consider $\mu_L=-0.5t$ at fixed $\mu_R=+0.5t$.
The $\mu_L=+0.5t$ results from the main text are retained in the
figures as a reference for the effect of reversing the left
sublattice potential. The on-site potentials are $+\mu_r$
on sublattice $a$ and $-\mu_r$ on sublattice $b$ in region $r=L,R$.

\begin{figure}[htbp]
  \centering
  \includegraphics[width=0.85\linewidth]{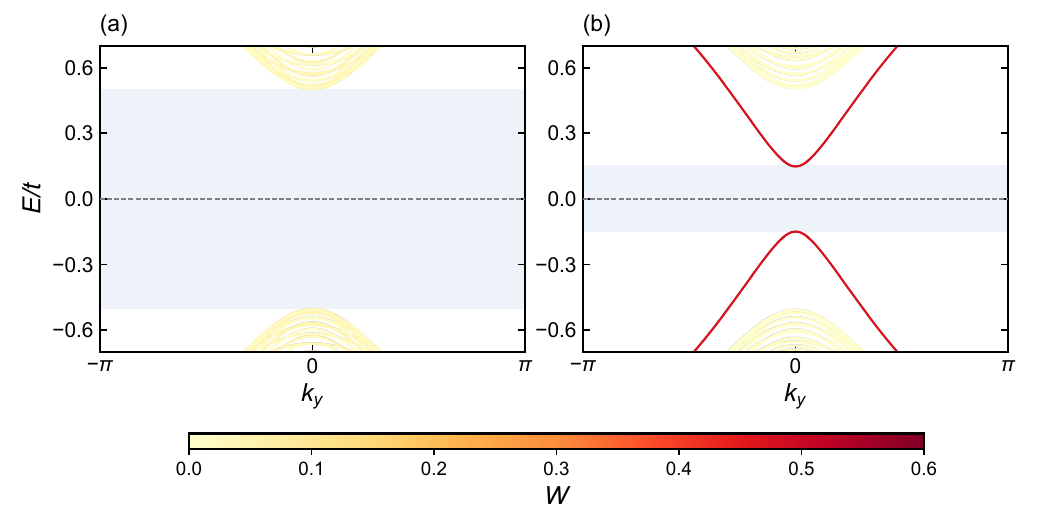}
  \caption{
  Full-strip band structures at $U_L=U_R=0$ for
  (a) $\mu_L=\mu_R=+0.5t$ and
  (b) $\mu_L=-0.5t$, $\mu_R=+0.5t$.
  Gray lines show the bare tight-binding bands, and color indicates
  the dimensionless interface weight $W$, the probability of each
  normalized eigenstate on the four
  contact orbitals $(x,\alpha)=(\pm1,a),(\pm1,b)$.
  The horizontal dashed line marks zero energy, and shading indicates
  the full-strip gap, $E_g=1.0000t$ and $0.2971t$, respectively.
  Parameters are $V=t$, $\lambda_L=\lambda_R=0$.
  }
  \label{fig:sm-finite-mu-bare}
\end{figure}

Fig.~\ref{fig:sm-finite-mu-bare} shows the bare-electron band structures
at $U_L=U_R=0$. The uniform bulk on either side has a gap
$2|\mu_r|=t$. After the two sides are coupled, the full-strip gap remains
$E_g=t$ for equal signs of the staggered potentials. Opposite signs
produce interface-weighted branches inside the bulk gap, but these
branches remain separated at zero energy, with $E_g=0.2971t$.
Thus neither noninteracting junction supports a zero-energy electronic
channel. The sign reversal changes the interfacial spectrum but does
not, by itself, make this junction metallic.

\begin{figure}[htbp]
  \centering
  \includegraphics[width=0.84\textwidth]{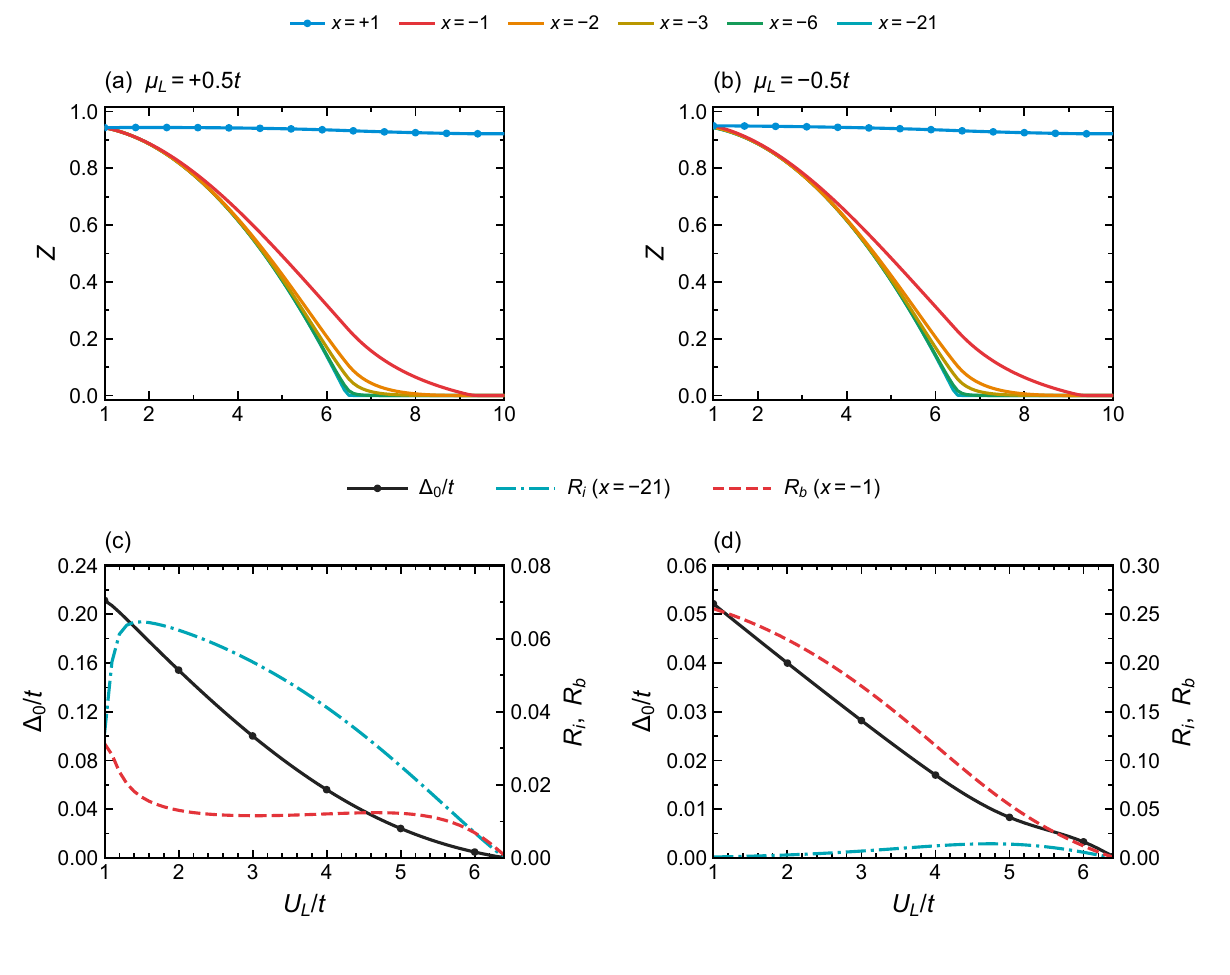}
  \caption{
  Interaction dependence of quasiparticle coherence,
  the quasiparticle band gap, and local band-edge spectral weights.
  Panels (a),(c) correspond to $\mu_L=+0.5t$, and panels (b),(d)
  to $\mu_L=-0.5t$, with $\mu_R=+0.5t$ fixed.
  (a),(b) Quasiparticle weights $Z$ at the indicated unit cells;
  the two sublattices within each cell have equal weights.
  (c),(d) Quasiparticle band gap $\Delta_0$ at $k_y=0$
  (black solid curves, left axes) and the local coherent
  physical-electron weights of the conduction- and valence-band-edge
  states (right axes), for $1\leq U_L/t\leq6.4$.
  Cyan dash-dotted and red dashed curves show $R_i=R(-21)$
  and $R_b=R(-1)$, respectively. Both axes are linear.
  Parameters are $U_R=t$, $V=t$, $\lambda_L=\lambda_R=0$,
  and 40 two-sublattice unit cells per side.
  }
  \label{fig:sm-finite-mu-Z-gap}
\end{figure}

For the interacting calculations, we fix $U_R=t$ and vary $U_L$.
Fig.~\ref{fig:sm-finite-mu-Z-gap}(a),(b) show the quasiparticle
weight $Z$ at representative positions $x$. The $a$ and $b$
sublattices within each unit cell have the same quasiparticle weight.
Increasing $U_L$ suppresses coherence throughout the left region, but
the suppression is weaker near the interface. The right contact cell
retains a large quasiparticle weight over the entire scan.
The two signs of $\mu_L$ give similar spatial profiles.

Fig.~\ref{fig:sm-finite-mu-Z-gap}(c),(d) show the quasiparticle
band gap $\Delta_0=E_c(0)-E_v(0)$ and the local coherent
physical-electron weights of the two band-edge states before
bulk Mott localization. Here $c$ and $v$ label the lowest
conduction and highest valence levels at $k_y=0$. The local
weights are
\[
R(x)=\sum_{n=c,v}\sum_{\alpha=a,b}
Z_{x\alpha}|u_{n,x\alpha}(0)|^2,\qquad
R_i=R(-21),\quad R_b=R(-1),
\]
where $u_n$ is a normalized eigenvector in one spin sector.
For both signs of $\mu_L$, the gap decreases strongly as $U_L$
approaches the bulk transition. At $U_L=6.0t$, $\Delta_0/t$
is $4.89\times10^{-3}$ and $3.31\times10^{-3}$ for
$\mu_L=+0.5t$ and $-0.5t$, respectively.

The sign of $\mu_L$ also affects the spatial distribution of the
band-edge spectral weight: the positive-sign case has a larger
bulk-like contribution over much of the scan, whereas the
negative-sign case is more strongly weighted at the interface.
Both selected local weights become small near the bulk transition.
They refer only to the two states defining $\Delta_0$, not to
the total spectral weight of all interfacial branches.
The decreasing band-edge weights therefore coexist with a finite
interfacial $Z$ and the dispersive subbands shown below.

\begin{figure}[htbp]
  \centering
  \includegraphics[width=0.80\textwidth]{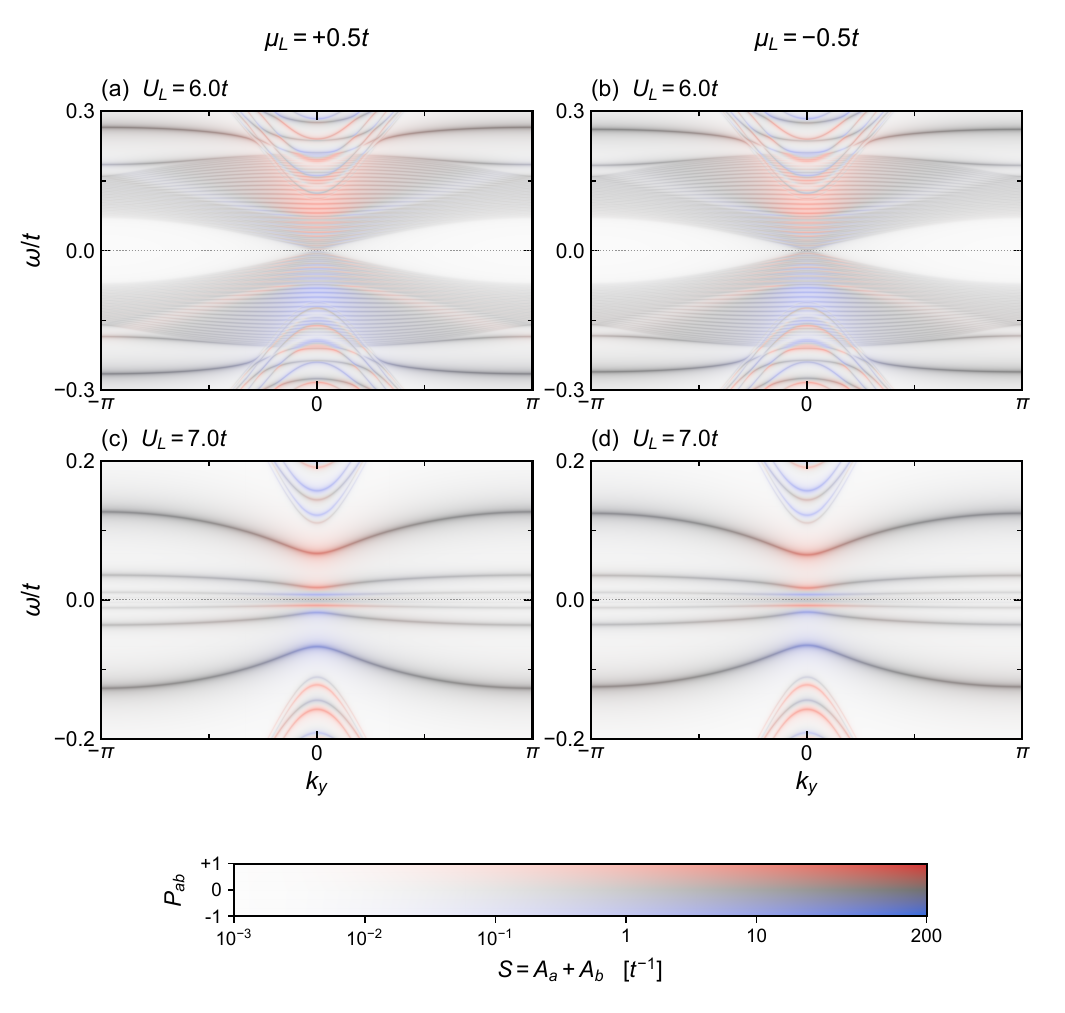}
  \caption{
  Coherent physical-electron spectra at the left interfacial cell
  $x=-1$. The left and right columns correspond to $\mu_L=+0.5t$
  and $-0.5t$, respectively, with $\mu_R=+0.5t$ fixed.
  Panels (a),(b) show $U_L=6.0t$ over $|\omega|\leq0.3t$;
  panels (c),(d) show $U_L=7.0t$ over $|\omega|\leq0.2t$.
  The shared color key encodes the per-spin intensity
  $S=A_{a\sigma}^{\mathrm{coh}}+A_{b\sigma}^{\mathrm{coh}}$ and contrast
  $P_{ab}=(A_{a\sigma}^{\mathrm{coh}}-A_{b\sigma}^{\mathrm{coh}})/S$.
  Red and blue indicate $a$- and $b$-dominant weight, respectively;
  gray indicates equal contributions.
  Parameters are $U_R=t$, $V=t$,
  $\lambda_L=\lambda_R=0$, and 40 two-sublattice unit cells per side.
  }
  \label{fig:sm-finite-mu-interface}
\end{figure}

Fig.~\ref{fig:sm-finite-mu-interface} compares the coherent
physical-electron spectra at $x=-1$ for $U_L=6.0t$ and $7.0t$.
At $U_L=6.0t$, the low-energy bands form a cone-like structure near
$k_y=0$, while several separated branches carry appreciable
sublattice-resolved weight at higher energies. The small central
separation is quantified in Fig.~\ref{fig:sm-finite-mu-Z-gap}.
Increasing $U_L$ to $7.0t$ contracts the coherent spectrum toward zero
energy, but dispersive branches remain visible at the interface for
both signs of $\mu_L$.

At $U_L=7.0t$, the left bulk is Mott localized in both configurations, whereas the interface at $x=-1$ retains finite quasiparticle weights $Z=0.157$ and $0.154$ for positive and negative $\mu_L$, respectively.
The left bulk has therefore lost essentially all coherent electron
weight while the interface retains a substantial coherent component.
These results show that interfacial coherence and low-energy spectral
weight can persist for constituents with gapped noninteracting band
structures. Reversing the left staggered potential modifies the
weak-coupling spectrum, but the pronounced contrast between bulk and
interface coherence at stronger correlations occurs for both signs.
The corresponding position-resolved spectra are shown in
Figs.~\ref{fig:sm-positive-muL-layer-spectra} and
\ref{fig:sm-negative-muL-layer-spectra} for
$U_L/t=1.0,6.0,7.0$.

\section*{F. BI-mediated interfacial hopping and its role in Mott localization}

To identify how virtual propagation through the BI modifies interfacial
hopping, we consider an auxiliary quadratic right region with
$U_{\mathrm R}=\lambda_{\mathrm R}=0$, uniform $t_{\mathrm R}>0$,
staggered potentials $+\mu_{\mathrm R}$ on $a$ and $-\mu_{\mathrm R}$
on $b$, and chemical potential zero. We take $\mu_{\mathrm R}>0$
and $t_{\mathrm L}>0$. This noninteracting representation of the weakly
correlated BI isolates the kinetic mechanism while retaining the full
right-side geometry.

\begin{figure}[htbp]
  \centering
  \includegraphics[width=0.92\textwidth]{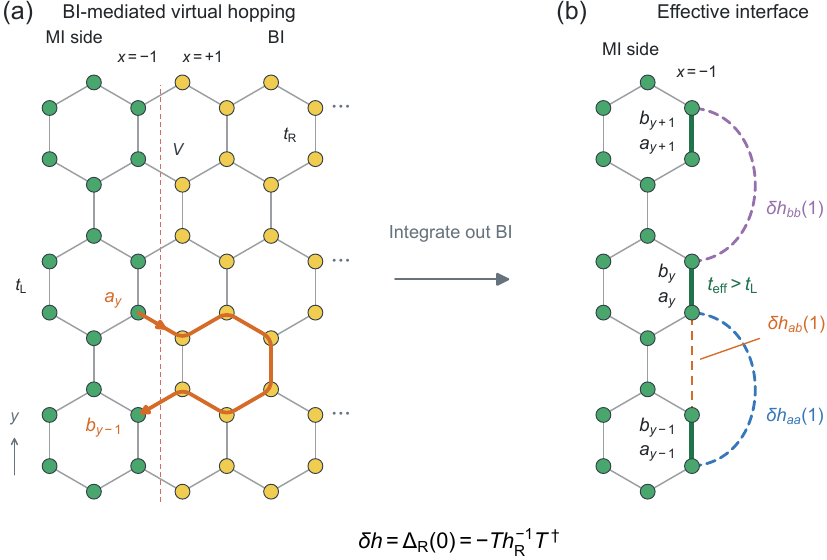}
  \caption{
  BI-mediated interfacial hopping in the auxiliary quadratic model.
  \textbf{(a)} Green and yellow sites belong to the left correlated
  region and the right BI, respectively. Gray lines denote bare
  nearest-neighbor hopping, with interface coupling $V$.
  The orange path illustrates virtual propagation through the BI
  between the left contact sites $a_y$ and $b_{y-1}$, where $y$
  labels unit cells along the interface.
  \textbf{(b)} Effective left-interface model after eliminating
  the entire right BI and taking the zero-frequency kernel
  $\delta h=\Delta_{\mathrm R}(0)
  =-T h_{\mathrm R}^{-1}T^\dagger$.
  Thick green bonds denote the enhanced original intra-cell hopping,
  $t_{\mathrm{eff}}=t_{\mathrm L}-\delta h_{ab}(0)>t_{\mathrm L}$.
  The orange dashed bond denotes the induced third-neighbor matrix
  element $\delta h_{ab}(1)$ between the same sites highlighted in (a);
  blue and purple dashed arcs denote the induced same-sublattice
  elements $\delta h_{aa}(1)$ and $\delta h_{bb}(1)$, respectively.
  The kernel also generates staggered on-site shifts (not shown),
  while the left Hubbard interaction is retained.
  Only representative induced bonds are shown.
  }
  \label{fig:sm-BI-mediated-hopping}
\end{figure}

The virtual propagation through the BI and the resulting
effective interfacial hoppings are illustrated in
Fig.~\ref{fig:sm-BI-mediated-hopping}.

\subsection*{1. Gaussian elimination of the right BI}

At fixed $k=k_y$ and spin, let $\boldsymbol\psi_r$ contain the Grassmann
fields of all $2N_r$ orbitals in region $r=\mathrm L,\mathrm R$, where $N_r$ is the number of unit cells in region $r$.
The coherent-state action is
\begin{equation}
S=S_{U,\mathrm L}+\sum_{k,n,\sigma}
\begin{pmatrix}\bar{\boldsymbol\psi}_{\mathrm L}&\bar{\boldsymbol\psi}_{\mathrm R}\end{pmatrix}
\begin{pmatrix}h_{\mathrm L}-zI&T\\T^\dagger&h_{\mathrm R}-zI\end{pmatrix}
\begin{pmatrix}\boldsymbol\psi_{\mathrm L}\\\boldsymbol\psi_{\mathrm R}\end{pmatrix},
\qquad z=i\omega_n.
\label{eq:BIkin-action}
\end{equation}
Here $T(k)$ contains the interface hopping, and $S_{U,\mathrm L}$
retains the left Hubbard interaction
$H_{U,\mathrm L}=(U_{\mathrm L}/2)\sum_{i\in\mathrm L}(n_i-1)^2$.
Performing the Gaussian integral over the Grassmann fields of the right region yields
\begin{equation}
\begin{aligned}
S_{\mathrm L,\mathrm{eff}}
&=S_{U,\mathrm L}
-\sum_{k,n,\sigma}\bar{\boldsymbol\psi}_{\mathrm L}
\bigl[zI-h_{\mathrm L}(k)-\Delta_{\mathrm R}(k,z)\bigr]
\boldsymbol\psi_{\mathrm L},\\
\Delta_{\mathrm R}(k,z)
&=T(k)\bigl[zI-h_{\mathrm R}(k)\bigr]^{-1}T^\dagger(k).
\end{aligned}
\label{eq:BIkin-dynamic}
\end{equation}
The determinant prefactor is independent of the left fields and drops
out of normalized left-side observables. This elimination is exact for
the quadratic right model and leaves the left interaction intact.
Since the right ribbon is gapped at zero energy, its static contribution is
\begin{equation}
\Delta_{\mathrm R}(k,0)=-T h_{\mathrm R}^{-1}T^\dagger,\qquad
H_{\mathrm L,\mathrm{eff}}^{\mathrm{stat}}
=H_{\mathrm L}
-\sum_{k,\sigma}\mathbf d_{\mathrm L}^\dagger
T h_{\mathrm R}^{-1}T^\dagger\mathbf d_{\mathrm L},
\label{eq:BIkin-static-full}
\end{equation}
where $H_{\mathrm L}$ is the complete isolated left Hamiltonian.
Its one-particle part includes
$\mu_{\mathrm L}\sum_{x\in L,\sigma}(n_{xa\sigma}-n_{xb\sigma})$.
The right-side kernel is therefore unchanged when the left
staggered potential is varied.
Replacing the dynamic kernel by its zero-frequency value is the
additional static approximation. It captures the renormalized
single-particle Hamiltonian of the left region; ground-state
density responses additionally involve the frequency dependence of
$\Delta_R(k,z)$ and are addressed separately in Sec.~E.2.

\subsection*{2. Boundary kernel and induced hoppings}

Set $N=N_{\mathrm R}$, with even $N\geq2$ as in the ribbon construction.
In the all-$a$, then all-$b$ ordering,
\begin{equation}
h_{\mathrm R}(k)=
\begin{pmatrix}\mu_{\mathrm R}I_N&K_{\mathrm R}(k)\\
K_{\mathrm R}^\dagger(k)&-\mu_{\mathrm R}I_N\end{pmatrix},
\qquad
D^\dagger K_{\mathrm R}(k)D
=-t_{\mathrm R}\bigl[I_N+e^{-ik/2}J_N\bigr].
\label{eq:BIkin-gauge}
\end{equation}
Here $D=\operatorname{diag}(1,e^{ik/2},1,e^{ik/2},\ldots)$ acts on
both sublattices, and
$(J_N)_{xx'}=\delta_{x,x'+1}+\delta_{x,x'-1}$ is the open-chain
adjacency matrix. The normalized standing waves
\begin{equation}
\phi_p(x)=\sqrt{\frac{2}{N+1}}\sin(q_px),\qquad
q_p=\frac{p\pi}{N+1},\qquad s_p=2\cos q_p,\qquad p=1,\ldots,N
\label{eq:BIkin-modes}
\end{equation}
diagonalize $J_N$. The right Hamiltonian consequently separates into
$N$ independent sublattice blocks,
\begin{equation}
h_p(k)=
\begin{pmatrix}
\mu_{\mathrm R}&-t_{\mathrm R}(1+s_pe^{-ik/2})\\
-t_{\mathrm R}(1+s_pe^{ik/2})&-\mu_{\mathrm R}
\end{pmatrix},
\qquad
h_p^{-1}=\frac{h_p}
{\mu_{\mathrm R}^2+t_{\mathrm R}^2|1+s_pe^{-ik/2}|^2}.
\label{eq:BIkin-mode-block}
\end{equation}
Projecting the inverse back onto the first right-side pair gives
\begin{equation}
P_{\mathrm R}h_{\mathrm R}^{-1}P_{\mathrm R}^\dagger
=\sum_p w_p h_p^{-1},\qquad
w_p=|\phi_p(1)|^2=\frac{2\sin^2q_p}{N+1}.
\label{eq:BIkin-boundary-weight}
\end{equation}
The weights are squared boundary amplitudes, not occupations.
All $N$ modes are retained: the full matrix is inverted before projection,
rather than replacing the right region by an isolated boundary cell.

For the crossed interface bonds, write
$T=P_{\mathrm L}^\dagger VC(k)P_{\mathrm R}$, where $P_{\mathrm L}$
selects the left boundary pair. The induced boundary block is
\begin{equation}
C(k)=\begin{pmatrix}0&1\\e^{ik}&0\end{pmatrix},\qquad
M(k)=-V^2 C(k)\left[\sum_p w_p h_p^{-1}(k)\right]C^\dagger(k).
\label{eq:BIkin-static}
\end{equation}
Let $\delta h_{\alpha\beta}(\ell)$ multiply
$d_{y,\alpha,\sigma}^\dagger d_{y-\ell,\beta,\sigma}$ on the left
interface, with $y$ the cell coordinate parallel to the interface.
In the continuous-momentum limit,
\begin{equation}
\delta h_{\alpha\beta}(\ell)
=\int_{-\pi}^{\pi}\frac{dk}{2\pi}\,e^{ik\ell}M_{\alpha\beta}(k),
\qquad
M_{ab}(k)=\frac{V^2}{t_{\mathrm R}}\sum_p w_p
\frac{e^{-ik}+s_pe^{-ik/2}}
{m^2+1+s_p^2+2s_p\cos(k/2)},
\label{eq:BIkin-fourier}
\end{equation}
where $m=\mu_{\mathrm R}/t_{\mathrm R}$. The original intra-cell
bond corresponds to $\ell=0$. Define
\begin{equation}
A_p=m^2+1+s_p^2,\qquad
D_p=\sqrt{A_p^2-4s_p^2},\qquad
r_p=-\frac{2s_p}{A_p+D_p}.
\label{eq:BIkin-ArD}
\end{equation}
Performing the momentum average by pairing modes with opposite $s_p$
and equal $w_p$ yields
\begin{equation}
\delta h_{ab}(0)=-\frac{V^2}{t_{\mathrm R}}\mathcal A_N(m),
\qquad
\mathcal A_N(m)=
\sum_p w_p\frac{2s_p^2(A_p+D_p-2)}
{D_p(A_p+D_p)^2}>0.
\label{eq:BIkin-positive-A}
\end{equation}
Indeed, $A_p+D_p-2=u_p+\sqrt{u_p^2+4m^2}>0$, where
$u_p=m^2+s_p^2-1$; at least one summand is strictly positive for
$N\geq2$. Since the bare bond has Hamiltonian coefficient $-t_{\mathrm L}$,
\begin{equation}
t_{ab}^{\mathrm{stat}}
=t_{\mathrm L}-\delta h_{ab}(0)
=t_{\mathrm L}+\frac{V^2}{t_{\mathrm R}}
\mathcal A_N\!\left(\frac{\mu_{\mathrm R}}{t_{\mathrm R}}\right)
>t_{\mathrm L}\quad(V\ne0).
\label{eq:BIkin-enhanced-t}
\end{equation}
The sign of the induced hopping can also be understood
from a real-space representation of the transverse modes.
Pairing modes $p$ and $\bar p=N+1-p$, with
$s_{\bar p}=-s_p$ and $w_{\bar p}=w_p$, and introducing
$\theta=k/2$, we can rewrite Eq.~\eqref{eq:BIkin-fourier}
as
\begin{equation}
\begin{aligned}
\delta h_{ab}(0)
&=2V^2\sum_{p=1}^{N/2}w_p G^{(p)}_{b_0a_2}(0),\\
G^{(p)}_{b_0a_2}(0)
&=\int_{-\pi}^{\pi}\frac{d\theta}{2\pi}
e^{-2i\theta}
\left[(-h_p(2\theta))^{-1}\right]_{ba}.
\end{aligned}
\end{equation}
Here $G^{(p)}(0)$ is the zero-energy Green's function
of an effective one-dimensional chain with alternating
onsite energies $\pm\mu_{\mathrm R}$ and alternating
hopping matrix elements $-t_{\mathrm R}$ and
$-\tau_p$, where $\tau_p=t_{\mathrm R}s_p>0$.
The crossed interface bonds select the four-site
segment
$b_0\xrightarrow{-\tau_p}a_1
\xrightarrow{-t_{\mathrm R}}b_1
\xrightarrow{-\tau_p}a_2$.

To evaluate the propagation through this segment,
we recursively eliminate the remaining sites from
both ends of the chain. At zero energy, eliminating
a site $j$ modifies the onsite energy of its
neighboring site $i$ according to
$\epsilon_i\rightarrow
\epsilon_i-|t_{ij}|^2/\epsilon_j$.
Since neighboring sites have opposite onsite energies,
this correction increases the magnitude of $\epsilon_i$
without changing its sign.
The alternating sign structure is therefore preserved
throughout the elimination.

Eliminating the four remaining sites successively
from $b_0$ to $a_2$ gives
\begin{equation}
G^{(p)}_{b_0a_2}(0)
=\frac{(-\tau_p)^2(-t_{\mathrm R})}
{(-\widetilde{\epsilon}_{b_0})
 (-\widetilde{\epsilon}_{a_1})
 (-\widetilde{\epsilon}_{b_1})
 (-\widetilde{\epsilon}_{a_2})}
<0,
\end{equation}
where $\widetilde{\epsilon}_i$ denotes the effective
onsite energy immediately before site $i$ is eliminated.
The four energy denominators have a positive product,
whereas the product of the hopping matrix elements
is negative. Each transverse channel thus reinforces
the direct hopping $-t_{\mathrm L}$.
This argument includes virtual hopping processes
to all orders and holds for arbitrary
$\mu_{\mathrm R}>0$.

Returning to Eq.~\eqref{eq:BIkin-fourier}, we obtain
the nonlocal terms
\begin{equation}
\begin{aligned}
\delta h_{ab}(\ell)
&=\frac{V^2}{t_{\mathrm R}}\sum_p\frac{w_p}{D_p}
\left[r_p^{|2\ell-2|}+s_pr_p^{|2\ell-1|}\right],\\
\delta h_{aa}(\ell)=-\delta h_{bb}(\ell)
&=\frac{V^2}{t_{\mathrm R}}m\sum_p\frac{w_p}{D_p}r_p^{2|\ell|}.
\end{aligned}
\label{eq:BIkin-long-range}
\end{equation}
The $ba$ elements follow from
$\delta h_{\beta\alpha}(-\ell)=\delta h_{\alpha\beta}(\ell)^*$.
Since $|r_p|<1$, these hoppings decay with distance but generally have
no finite-range cutoff. For the present contact geometry,
$\mathbf r_{a,y}=(x_I,3ya_0)$ and
$\mathbf r_{b,y}=(x_I,(3y+1)a_0)$, where $a_0$ is the nearest-neighbor
distance. The induced terms therefore include third-neighbor and
more distant bonds, but no directly contacted second-neighbor pair.

\begin{table}[h!]
\centering
\setlength{\tabcolsep}{7pt}
\renewcommand{\arraystretch}{1.12}
\caption{Static boundary corrections for $N_{\mathrm R}=40$ and
$\mu_{\mathrm R}/t_{\mathrm R}=0.5$. Entries are coefficients of
$d_i^\dagger d_j$; in the convention $-t_{ij}d_i^\dagger d_j$,
$\delta t_{ij}=-\delta h_{ij}$.}
\label{tab:BIkin-hoppings}
\begin{tabular}{lclr}
\hline\hline
Site pair & Distance & Type & $t_{\mathrm R}\delta h/V^2$\\
\hline
$a_y,b_y$ & $a_0$ & Existing nearest-neighbor bond & $-0.147707$\\
$a_y,b_{y-1}$ & $2a_0$ & Induced third-neighbor bond & $+0.473760$\\
$a_y,a_{y-1}$ & $3a_0$ & Induced same-sublattice hopping & $+0.089642$\\
$b_y,b_{y-1}$ & $3a_0$ & Induced same-sublattice hopping & $-0.089642$\\
$a_y,b_{y+1}$ & $4a_0$ & Induced longer-range hopping & $-0.047262$\\
\hline\hline
\end{tabular}
\end{table}

Table~\ref{tab:BIkin-hoppings} illustrates the induced amplitudes.
For these parameters, $\mathcal A_{40}(0.5)=0.147707$;
the on-site shifts are
$t_{\mathrm R}\delta h_{aa}(0)/V^2=+0.400375$ and
$\delta h_{bb}(0)=-\delta h_{aa}(0)$.
The analytic coefficients agree with direct inversion of the complete
right Hamiltonian followed by momentum integration. Note that the induced
third-neighbor bond and the staggered onsite shifts are numerically
larger than the correction to the existing nearest-neighbor bond; the
enhanced boundary hopping is thus one of several comparable induced
couplings.

\subsection*{3. Implication for interfacial Mott localization}

For fixed dimensionless single-particle parameters,
including the hopping ratios and $\mu_{L,R}/t$, at half filling and zero
temperature, $H=t[\widehat K+(U/t)\widehat D]$ implies
$U_c=t(U/t)_c$, so that an enhanced effective hopping scale raises the
interaction scale required for Mott localization. Virtual hopping through
the right BI enhances the original interfacial bond and opens additional
hopping channels. These kinetic processes favor coherent interfacial
motion and can increase the interfacial Mott-localization scale,
providing a microscopic interpretation of the interfacial coherence that
persists after the correlated bulk becomes Mott localized.

\section*{G. Boundary-mode reduction and interfacial spectral weight}
\begingroup
\makeatletter

\def\@currentlabel{G}
\label{app:topoIF}
\makeatother
\endgroup

We analyze the interfacial spectrum of the topological heterostructures
with same ($\lambda_{\mathrm L}\lambda_{\mathrm R}>0$) and opposite
($\lambda_{\mathrm L}\lambda_{\mathrm R}<0$) chirality, where the
chirality is defined within a conserved spin sector. Before coupling,
the two facing boundaries support counterpropagating and copropagating
modes, respectively.
We show that a symmetry-allowed constant hybridization
produces an avoided crossing at $q=0$ for same chirality.
For opposite chirality, this term is forbidden by symmetry,
and gapless dispersive interfacial branches persist
for the parameters studied.

\subsection*{1. Basis and bulk elimination}

At fixed physical spin, the orbital basis of $h_f(q)$ is
$\{|x,\alpha\rangle\}$, where $\alpha=a,b$ labels the two sublattices
and $x=-N_x,\ldots,-1,+1,\ldots,+N_x$ labels unit cells perpendicular
to the interface. The junction considered below has $N_x=24$; $x=0$
denotes the interface between $x=-1$ and $x=+1$, not an additional
unit cell.
In the separated-boundary limit,
$P=(|\psi_{\mathrm L}\rangle,|\psi_{\mathrm R}\rangle)$ contains the two
normalized isolated boundary zero modes at $q=0$; this basis is held
fixed as $q$ varies. Its orthonormal complement $Q$ contains the gapped
states. Thus $P^\dagger P=I_P$, $Q^\dagger Q=I_Q$, and
$PP^\dagger+QQ^\dagger=I$. The rectangular matrices $P,Q$ contain basis
vectors; the corresponding projectors are $PP^\dagger,QQ^\dagger$.
For a finite ribbon, remote outer-edge modes must also be retained in
$P$. The two-mode interface blocks below apply after these modes decouple.

In the ordered basis $(P,Q)$, define $h_P=P^\dagger h_fP$,
$h_Q=Q^\dagger h_fQ$, and $C=P^\dagger h_fQ$. Then
\begin{equation}
 h_f\big|_{(P,Q)}=\begin{pmatrix}h_P&C\\C^\dagger&h_Q\end{pmatrix},\qquad
 G_P^{-1}(z,q)=zI_P-h_P-C(zI_Q-h_Q)^{-1}C^\dagger,
 \label{eq:topoIF-low}
\end{equation}
where $z=i\omega_n$ or $\omega+i0^+$. This exact Schur complement
includes excursions into the eliminated states and back, beyond the
direct projection $h_P$. If $h_Q$ has a gap $\Delta_Q$ about zero,
the expansion for $|z|\ll\Delta_Q$ is
\begin{equation}
 \begin{gathered}
 G_P^{-1}=z\mathcal N-\mathcal A+O(z^2),\qquad
 \mathcal A=h_P-Ch_Q^{-1}C^\dagger,\qquad
 \mathcal N=I_P+Ch_Q^{-2}C^\dagger>0,\\
 h_{\mathrm{low}}=\mathcal N^{-1/2}\mathcal A\mathcal N^{-1/2},\qquad
 G_P\simeq\mathcal N^{-1/2}(zI_P-h_{\mathrm{low}})^{-1}\mathcal N^{-1/2}.
 \end{gathered}
 \label{eq:topoIF-normalization}
\end{equation}
$\mathcal A$ is the static effective matrix before normalization;
$\mathcal N$ accounts for amplitude in the eliminated sector and also
enters the spectral residues.

\subsection*{2. Symmetry constraints and boundary labels}

For the solutions considered here, onsite fields and staggered potentials
vanish, nearest-neighbor hoppings are real, and spin-conserving
next-nearest-neighbor hoppings are imaginary. Hence, in the orbital basis,
\begin{equation}
 \Gamma h_f(q)^*\Gamma=-h_f(-q),\qquad
 \Gamma=\bigoplus_x\tau_z,\qquad
 \tau_z=\operatorname{diag}(1,-1)_{(a,b)},
 \label{eq:topoIF-ph}
\end{equation}
where the asterisk denotes complex conjugation. Below we write the corresponding antiunitary operator as $\Gamma\mathsf K$, with $\mathsf K$ the complex-conjugation operator. The alternating sublattice signs supply the minus sign for the real nearest-neighbor hoppings, while complex conjugation reverses the imaginary spin-orbit hoppings within each sublattice.
In a retained basis invariant under $\Gamma\mathsf K$,
elimination preserves $h_{\mathrm{low}}(q)^*=-h_{\mathrm{low}}(-q)$.
Hermiticity then makes the diagonal entries odd:
\begin{equation}
 [h_{\mathrm{low}}(q)]_{rr}=u_rq+O(q^3),\qquad r=\mathrm L,\mathrm R.
 \label{eq:topoIF-odd-diagonal}
\end{equation}

An additional unitary chiral constraint holds at $q=0$.
Equal slave-spin fields on $a,b$ within each unit cell and
equal interface bonds make the sublattice blocks contain only
$\tau_x$ and $\tau_z$.
Both anticommute with $s_0=-\tau_y$, giving
\begin{equation}
 \mathcal S h_f(0)\mathcal S=-h_f(0),\qquad
 \mathcal S=\bigoplus_x s_0,\qquad
 s_0=-\tau_y=\begin{pmatrix}0&i\\-i&0\end{pmatrix}.
 \label{eq:topoIF-zero-symmetry}
\end{equation}
Each $s_0$ acts on $(|x,a\rangle,|x,b\rangle)$, not on the
left/right boundary labels. The zero-mode subspace is invariant under
$\mathcal S$, so the isolated boundary modes can be chosen as
\begin{equation}
 \psi_r(x)=\varphi_r(x)\chi_{s_r},\qquad
 \chi_s=\frac1{\sqrt2}\begin{pmatrix}1\\-is\end{pmatrix},\qquad
 s_0\chi_s=s\chi_s,\qquad
 s_{\mathrm L}=-\operatorname{sgn}\lambda_{\mathrm L},\quad
 s_{\mathrm R}=+\operatorname{sgn}\lambda_{\mathrm R}\quad(\sigma=\uparrow).
 \label{eq:topoIF-edge-labels}
\end{equation}
The amplitude $\varphi_r(x)$ decays into the corresponding bulk, while
$\chi_{s_r}$ fixes the relative sublattice amplitudes; the opposite
orientations of the facing boundaries give the $\mathcal S$ eigenvalues
$s_{\mathrm L},s_{\mathrm R}$ in Eq.~\eqref{eq:topoIF-edge-labels}.
In $h_f(0)=Dh_0(0)D$, the diagonal matrix
$D=\operatorname{diag}_{x,\alpha}(d_{x\alpha})$ contains the positive
local slave-spin hopping factors, with $d_{xa}=d_{xb}$; these factors
preserve the labels because $[D,\mathcal S]=0$ and a zero mode maps
to $D^{-1}\psi_0$.

In the $(P,Q)$ basis the symmetry is
$\operatorname{diag}(\mathcal S_P,\mathcal S_Q)$, because both subspaces
are invariant. The block relations are
$\mathcal S_Ph_P\mathcal S_P=-h_P$,
$\mathcal S_PC\mathcal S_Q=-C$, and
$\mathcal S_Qh_Q^{-1}\mathcal S_Q=-h_Q^{-1}$, whereas $h_Q^{-2}$ is even.
The Schur correction in $\mathcal A$ is therefore odd and the correction
in $\mathcal N$ even. Thus
\begin{equation}
 \begin{gathered}
 \mathcal S_P=P^\dagger\mathcal SP=\operatorname{diag}(s_{\mathrm L},s_{\mathrm R}),\quad
 \mathcal S_P\mathcal A(0)\mathcal S_P=-\mathcal A(0),\quad
 [\mathcal S_P,\mathcal N(0)]=0,\\
 \mathcal S_Ph_{\mathrm{low}}(0)\mathcal S_P=-h_{\mathrm{low}}(0),\qquad
 (1+s_rs_{r'})\mathcal A_{rr'}(0)=0.
 \end{gathered}
 \label{eq:topoIF-no-constant-mixing}
\end{equation}
Same chirality gives $s_{\mathrm L}s_{\mathrm R}=-1$, allowing
constant mixing; opposite chirality gives equal chiral labels
and forces the entire constant interface block to vanish. The actual
coupling in the allowed case is calculated next.

\subsection*{3. Static coupling from the Schur complement}

The two contact bases are
$\mathcal B_{c,\mathrm L}=(|-1,a\rangle,|-1,b\rangle)$ and
$\mathcal B_{c,\mathrm R}=(|+1,a\rangle,|+1,b\rangle)$.
The contact hopping $T=J\tau_x$ has rows in
$\mathcal B_{c,\mathrm L}$ and columns in $\mathcal B_{c,\mathrm R}$;
its two nonzero entries are the equal crossed interface bonds.
$J$ includes the slave-spin factors multiplying the bare hopping $V$.
For each isolated side set
\begin{equation}
 \begin{gathered}
 K_r=Q_r^\dagger h_r(0)Q_r,\qquad Q_{c,r}=B_rQ_r,\qquad
 \eta_r=B_r\psi_r=\varphi_r\chi_{s_r},\\
 \mathcal F_r=Q_{c,r}K_r^{-1}Q_{c,r}^\dagger=f_r\tau_x,
 \qquad f_r\in\mathbb R.
 \end{gathered}
 \label{eq:topoIF-regular-contact-inverse}
\end{equation}
Here $\varphi_{\mathrm L}\equiv\varphi_{\mathrm L}(-1)$ and
$\varphi_{\mathrm R}\equiv\varphi_{\mathrm R}(+1)$ are the contact
amplitudes; $Q_{c,r}$ is a projected basis matrix, not an interaction strength.
$B_r$ selects the two contact orbitals and $Q_r$ excludes the boundary
zero modes. Thus $\mathcal F_r$ acts within $\mathcal B_{c,r}$, not in
the left/right mode basis. The inherited constraint
$\tau_z\mathcal F_r^*\tau_z=-\mathcal F_r$, together with Hermiticity,
sets its diagonal entries to zero and its off-diagonal entry to a real
number $f_r$. It is an inverse-energy response,
$[f_r]=({\rm energy})^{-1}$, whereas $J,V$ are energies. The regular
contact Green function at zero energy is $-\mathcal F_r$; the retained
zero-mode pole has been removed.

In the ordered bases $P=(\psi_{\mathrm L},\psi_{\mathrm R})$ and
$Q=(Q_{\mathrm L},Q_{\mathrm R})$, define
$t_0=\eta_{\mathrm L}^\dagger T\eta_{\mathrm R}$ and
$W=Q_{c,\mathrm L}^\dagger TQ_{c,\mathrm R}$. The matrices entering
$\mathcal A=h_P-Ch_Q^{-1}C^\dagger$ are
\begin{equation}
 h_P=\begin{pmatrix}0&t_0\\t_0^*&0\end{pmatrix},\quad
 C=\begin{pmatrix}0&\eta_{\mathrm L}^\dagger TQ_{c,\mathrm R}\\
 \eta_{\mathrm R}^\dagger TQ_{c,\mathrm L}&0\end{pmatrix},\quad
 h_Q=\begin{pmatrix}K_{\mathrm L}&W\\W^\dagger&K_{\mathrm R}\end{pmatrix}.
 \label{eq:topoIF-coupled-blocks}
\end{equation}
Unlike the isolated $K_r$, $h_Q$ includes the coupling between the two
eliminated sectors. With
$D_{\mathrm L}=K_{\mathrm L}-WK_{\mathrm R}^{-1}W^\dagger$, block inversion yields
\begin{equation}
 \begin{aligned}
 (h_Q^{-1})_{\mathrm{RL}}&=-K_{\mathrm R}^{-1}W^\dagger D_{\mathrm L}^{-1},\\
 \widetilde{\mathcal F}_{\mathrm L}:=Q_{c,\mathrm L}D_{\mathrm L}^{-1}Q_{c,\mathrm L}^\dagger
 &=\mathcal F_{\mathrm L}+\mathcal F_{\mathrm L}T\mathcal F_{\mathrm R}T
 \widetilde{\mathcal F}_{\mathrm L}
 =\frac{\mathcal F_{\mathrm L}}{1-J^2f_{\mathrm L}f_{\mathrm R}}.
 \end{aligned}
 \label{eq:topoIF-contact-resummation}
\end{equation}
The minus sign of $(h_Q^{-1})_{\mathrm{RL}}$ cancels the subtraction in
the Schur complement, giving
\begin{equation}
 \begin{aligned}
 \mathcal A_{\mathrm{LR}}(0)
 &=t_0+\eta_{\mathrm L}^\dagger T\mathcal F_{\mathrm R}T
 \widetilde{\mathcal F}_{\mathrm L}T\eta_{\mathrm R}\\
 &=\frac{t_0}{1-J^2f_{\mathrm L}f_{\mathrm R}}
 =\frac{J\varphi_{\mathrm L}^*\varphi_{\mathrm R}
 \chi_{s_{\mathrm L}}^\dagger\tau_x\chi_{s_{\mathrm R}}}
 {1-J^2f_{\mathrm L}f_{\mathrm R}}.
 \end{aligned}
 \label{eq:topoIF-dressed-constant}
\end{equation}
The numerator is the direct boundary-to-boundary matrix element; the
denominator includes repeated excursions through gapped states.
This static identity requires an invertible eliminated block, but not
weak $J$. Since $\chi_s^\dagger\tau_x\chi_{s'}=i(s-s')/2$, the coupling
is nonzero for same chirality when
$J\varphi_{\mathrm L}\varphi_{\mathrm R}\ne0$, and vanishes for opposite
chirality. In the former case $[\mathcal S_P,\mathcal N]=0$ makes
$\mathcal N$ diagonal in $(L,R)$, hence
$m_0=\mathcal A_{\mathrm{LR}}(0)/
\sqrt{\mathcal N_{\mathrm{LL}}(0)\mathcal N_{\mathrm{RR}}(0)}$.

\subsection*{4. Hybridized bands versus gapless interfacial channels}

For same chirality, the effective matrix in $(\psi_{\mathrm L},\psi_{\mathrm R})$
and the poles of its linearized low-frequency kernel are
\begin{equation}
 \begin{gathered}
 h_{\mathrm s}(q)=\begin{pmatrix}u_{\mathrm L}q&m_0+m_1q\\
 (m_0+m_1q)^*&u_{\mathrm R}q\end{pmatrix}+O(q^2),\quad m_0\ne0,\\
 E_\pm(q)=\bar u q\pm\sqrt{(\delta u\,q)^2+|m_0+m_1q|^2},\qquad
 \bar u=(u_{\mathrm L}+u_{\mathrm R})/2,\quad
 \delta u=(u_{\mathrm L}-u_{\mathrm R})/2.
 \end{gathered}
 \label{eq:topoIF-same-dispersion}
\end{equation}
The constant mixing produces an avoided crossing, with
levels $\pm|m_0|$ at $q=0$ in this low-frequency description.
If $u_{\mathrm L}u_{\mathrm R}<0$, the zero-energy determinant
$u_{\mathrm L}u_{\mathrm R}q^2-|m_0+m_1q|^2<0$ excludes a crossing
within this local model. The exact zero-energy test uses
$G_P^{-1}(0,q)=-\mathcal A(q)$; quantitative gap estimates require the
full dynamic kernel when the predicted pole energies are not small
compared with $\Delta_Q$. Under strong renormalization, the counterpropagation
of the isolated boundary modes does not by itself determine all slope
coefficients of the coupled, normalized low-energy matrix.

For opposite chirality, $\mathcal A(0)=0$ and instead
\begin{equation}
 \begin{gathered}
 h_{\mathrm o}(q)=q\mathcal V+O(q^2),\qquad
 \mathcal V=\mathcal U_0^\dagger h_f'(0)\mathcal U_0
 =\begin{pmatrix}u_{\mathrm L}&g_1\\g_1^*&u_{\mathrm R}\end{pmatrix},\\
 \mathcal U_0=(P-Qh_Q^{-1}C^\dagger)\mathcal N^{-1/2}\big|_{q=0}.
 \end{gathered}
 \label{eq:topoIF-velocity-projection}
\end{equation}
$\mathcal U_0$ contains orthonormal full-space zero modes, including their
eliminated-sector components. Finite interface hopping can therefore
change velocities and residues, and mix modes through $g_1q$, while
constant mixing remains forbidden. The physical velocities are the
eigenvalues of $\mathcal V$, not merely its diagonal entries.
When both eigenvalues are nonzero, two dispersive branches
pass through zero energy; with finite physical-electron residues, they
provide low-energy conducting channels rather than a hybridization gap.

\subsection*{5. Physical-electron weights and numerical matrices}

The contact DOS is measured on
$\mathcal I=\{(-1,a),(-1,b),(+1,a),(+1,b)\}$,
whereas $G_P$ uses a boundary-mode basis. A normalized
eigenstate of the full-ribbon spinon Hamiltonian satisfies
$h_{f,\sigma}(q)\psi_{n\sigma}(q)=E_{n\sigma}(q)\psi_{n\sigma}(q)$.
For $N_x=24$ unit cells per side, this Hamiltonian is a $96\times96$
matrix in each spin sector and is diagonalized at fixed slave-spin
fields. The coherent physical-electron weight on the contact is
\begin{equation}
 W_{n\sigma}(q)=\sum_{(x,\alpha)\in\mathcal I}
 Z_{x\alpha}|\psi_{n\sigma}(x,\alpha;q)|^2,
 \qquad Z_{x\alpha}=4\langle S^x_{x\alpha}\rangle^2.
 \label{eq:topoIF-electron}
\end{equation}
This combines local electron coherence and spatial localization.
Including both spins, the contact DOS is
\begin{equation}
 \rho_{\mathcal I}^{\mathrm{coh}}(\omega)
 =\sum_{n,\sigma}\int_{-\pi}^{\pi}\frac{dq}{2\pi}
 W_{n\sigma}(q)\delta(\omega-E_{n\sigma}(q)).
 \label{eq:topoIF-DOS}
\end{equation}
The four contact-orbital contributions are summed, not averaged.
At simple roots $q_i$ of $E_{n\uparrow}(q_i)=\omega$, the delta-function
identity gives
\begin{equation}
 \begin{gathered}
 \rho_{\mathcal I}^{\mathrm{coh}}(\omega)
 =\frac1\pi\sum_n\sum_{q_i:\,E_{n\uparrow}(q_i)=\omega}
 \frac{W_{n\uparrow}(q_i)}{|v_{n\uparrow}(q_i)|},\\
 v_{n\uparrow}(q_i)=\left.\partial_q E_{n\uparrow}(q)\right|_{q_i}
 =\psi_{n\uparrow}^{\dagger}(q_i)
 \left[\partial_qh_{f,\uparrow}(q_i)\right]\psi_{n\uparrow}(q_i).
 \end{gathered}
 \label{eq:topoIF-DOS-roots}
\end{equation}
Time reversal makes the Brillouin-zone-integrated contributions of the
two spins equal, producing the prefactor $1/\pi$. A momentum mesh
brackets the roots, which are then refined using the full Hamiltonian;
the weights and velocities are evaluated at these refined roots.

Numerical results use $t=V=1$, $U_{\mathrm R}=1$, $\lambda_{\mathrm L}=0.2$,
and $N_x=24$ two-sublattice unit cells per side. The four matrices below
refer to spin up in a $\Gamma\mathsf K$-invariant retained basis with
consistently chosen relative phases; superscripts indicate $U_{\mathrm L}$.

For same chirality, $\lambda_{\mathrm R}=0.1$,
\begin{equation}
 h_{\mathrm s}^{(6.5)}(q)=\begin{pmatrix}0&0.1142543i\\-0.1142543i&0\end{pmatrix}
 +q\begin{pmatrix}0.0893600&-0.0167091\\-0.0167091&-0.1907619\end{pmatrix}
 +O(q^2).
 \label{eq:topoIF-same-coefficients}
\end{equation}
\begin{equation}
 h_{\mathrm s}^{(7.5)}(q)=\begin{pmatrix}0&0.0044539i\\-0.0044539i&0\end{pmatrix}
 +q\begin{pmatrix}-0.0194979&-0.0001821\\-0.0001821&-0.0041641\end{pmatrix}
 +O(q^2).
 \label{eq:topoIF-same-coefficients-75}
\end{equation}

For opposite chirality, $\lambda_{\mathrm R}=-0.2$,
\begin{equation}
 h_{\mathrm o}^{(6.5)}(q)=q\begin{pmatrix}0.0631932&0.0057222\\0.0057222&0.0932988\end{pmatrix}+O(q^2).
 \label{eq:topoIF-opposite-coefficients}
\end{equation}
\begin{equation}
 h_{\mathrm o}^{(7.5)}(q)=q\begin{pmatrix}0.0135351&0.0035267\\0.0035267&0.0121490\end{pmatrix}+O(q^2).
 \label{eq:topoIF-opposite-coefficients-75}
\end{equation}
The constant mixing remains nonzero for same chirality at both
interactions. For opposite chirality it vanishes, and both eigenvalues
of the linear coefficient matrix are positive: two copropagating
spin-up branches cross zero energy, with time-reversed spin-down
partners propagating in the opposite direction.

For the same full-strip spectrum, the integrated contact weight is
\begin{equation}
 F_{\mathcal I}(\Omega)
 =\int_{-\Omega}^{\Omega}\rho_{\mathcal I}^{\mathrm{coh}}(\omega)\,d\omega
 =\sum_{n,\sigma}\int_{-\pi}^{\pi}\frac{dq}{2\pi}
 W_{n\sigma}(q)\Theta\!\left(\Omega-|E_{n\sigma}(q)|\right),
 \label{eq:topoIF-window}
\end{equation}
We locate the momentum boundaries $E_{n\sigma}(q)=\pm\Omega$ and
integrate $W_{n\sigma}(q)$ over the intervals satisfying
$|E_{n\sigma}(q)|<\Omega$. Thus $F$ is evaluated directly, not by
integrating a few sampled DOS values. Neither Lorentzian broadening
nor an intensity cutoff is applied, and all ribbon eigenstates are
included. 
Table~\ref{tab:sm-contact-dos} summarizes the
results, where
$\rho\equiv\rho_{\mathcal I}^{\mathrm{coh}}$
and $F\equiv F_{\mathcal I}$.
The DOS entries are evaluated at the stated
nonzero energies, not at $\omega=0$.
\begin{table}[H]
\centering
\caption{
Coherent physical-electron contact DOS $\rho(\omega)$
and integrated spectral weight $F(\Omega)$ for the
same- and opposite-chirality topological junctions.
Both quantities include the four interfacial orbitals
and both spin sectors. Energies are in units of $t$,
and the DOS is in units of $t^{-1}$.
}
\label{tab:sm-contact-dos}
\renewcommand{\arraystretch}{1.15}
\begin{tabular*}{0.94\linewidth}{@{\extracolsep{\fill}}cccccc@{}}
\hline\hline
$\lambda_{\mathrm R}$ & $U_{\mathrm L}$ & $\rho(10^{-5})$ & $F(10^{-5})$
 & $\rho(10^{-3})$ & $F(10^{-3})$\\
\hline
$0.1$ & $6.5$ & $5.6691\times10^{-7}$ & $1.1338\times10^{-11}$
 & $5.6701\times10^{-7}$ & $1.1339\times10^{-9}$\\
$0.1$ & $7.5$ & $5.6570\times10^{-7}$ & $1.1314\times10^{-11}$
 & $0.0068322$ & $5.6889\times10^{-6}$\\
$-0.2$ & $6.5$ & $1.48842$ & $2.97665\times10^{-5}$
 & $1.48842$ & $2.97677\times10^{-3}$\\
$-0.2$ & $7.5$ & $1.48564$ & $2.97127\times10^{-5}$
 & $1.60998$ & $2.98283\times10^{-3}$\\
\hline\hline
\end{tabular*}
\end{table}
Opposite chirality retains a finite near-zero DOS, with
$F(\Omega)\simeq2\rho\Omega$ in the small-window regime.
For same chirality, the tiny weight in the $10^{-5}$ window includes
outer-edge tails at the contact and does not establish a conducting
interface; at $U_{\mathrm L}=7.5$, appreciable spectral weight appears
in the larger $10^{-3}$ window.

\section*{H. Layer-resolved coherent electron spectra}
\label{sec:supp-layer-spectra}

\begin{figure}[htbp]
  \centering
  \includegraphics[width=\textwidth]{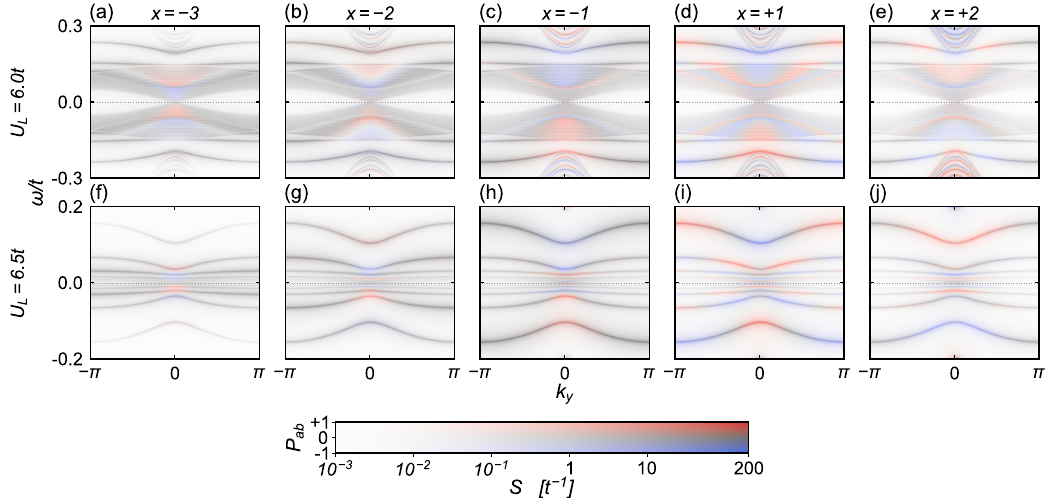}
  \caption{
  Layer-resolved coherent physical-electron spectra of the trivial-BI
  heterostructure for (a)--(e) $U_L=6.0t$ and (f)--(j) $U_L=6.5t$.
  Columns correspond to $x=-3,-2,-1,+1,+2$, from left to right.
  The shared color key shows
  $S=A_{a\sigma}^{\mathrm{coh}}+A_{b\sigma}^{\mathrm{coh}}$ and
  $P_{ab}=(A_{a\sigma}^{\mathrm{coh}}-A_{b\sigma}^{\mathrm{coh}})/S$;
  red and blue indicate $a$- and $b$-dominant spectral weight, respectively.
  Parameters are $\lambda_L=\lambda_R=0$,
  $\mu_L=0$, $\mu_R=0.5t$, $U_R=t$, and $V=t$.
  The spectra are shown per spin.
  }
  \label{fig:sm-trivial-layer-spectra}
\end{figure}

\begin{figure}[htbp]
  \centering
  \includegraphics[width=\textwidth]{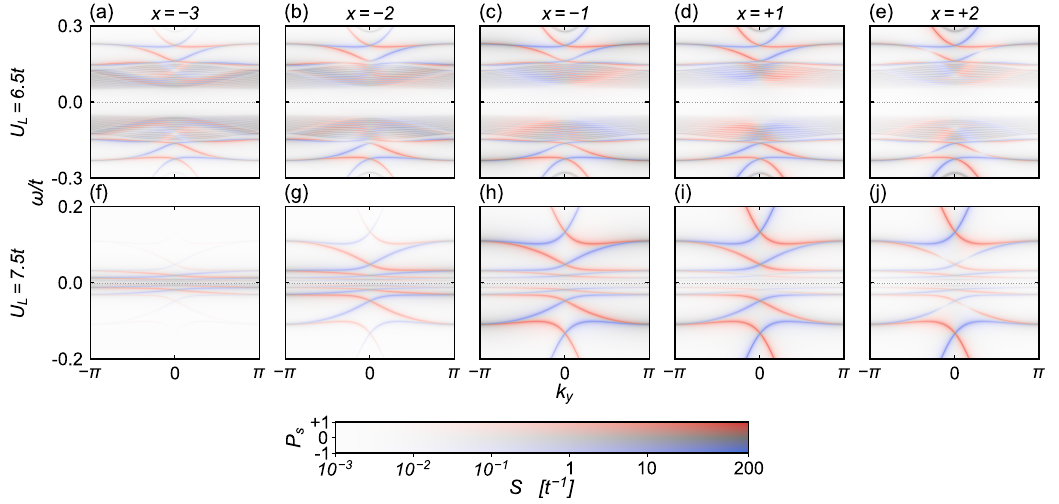}
  \caption{
  Layer-resolved coherent physical-electron spectra at sublattice $\alpha=b$ in the same-chirality topological heterostructure for (a)--(e) $U_L=6.5t$ and (f)--(j) $U_L=7.5t$.
  Columns correspond to $x=-3,-2,-1,+1,+2$, from left to right.
  The shared color key shows
  $S=A_{b\uparrow}^{\mathrm{coh}}+A_{b\downarrow}^{\mathrm{coh}}$ and
  $P_s=(A_{b\uparrow}^{\mathrm{coh}}-A_{b\downarrow}^{\mathrm{coh}})/S$;
  red and blue indicate spin-up- and spin-down-dominant spectral weight,
  respectively.
  Parameters are $\lambda_L=0.2t$, $\lambda_R=0.1t$, $\mu_L=\mu_R=0$, $U_R=t$, and $V=t$.
  }
  \label{fig:sm-same-layer-spectra}
\end{figure}

\begin{figure}[htbp]
  \centering
  \includegraphics[width=\textwidth]{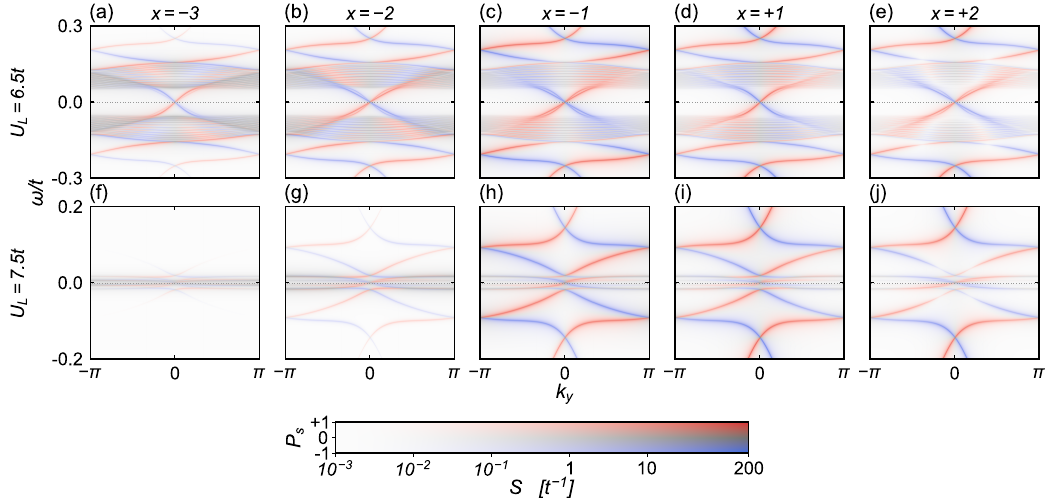}
  \caption{
  Layer-resolved coherent physical-electron spectra at sublattice $\alpha=b$ in the opposite-chirality topological heterostructure for (a)--(e) $U_L=6.5t$ and (f)--(j) $U_L=7.5t$.
  Columns correspond to $x=-3,-2,-1,+1,+2$, from left to right.
  The intensity $S$ and spin contrast $P_s$ use the same definitions and
  color scale as in Fig.~\ref{fig:sm-same-layer-spectra}.
  Parameters are $\lambda_L=0.2t$, $\lambda_R=-0.2t$, $\mu_L=\mu_R=0$, $U_R=t$, and $V=t$.
  }
  \label{fig:sm-opposite-layer-spectra}
\end{figure}

Figs.~\ref{fig:sm-trivial-layer-spectra}--\ref{fig:sm-opposite-layer-spectra}
compare the coherent physical-electron spectra at
$x=-3,-2,-1,+1,+2$ near the interface.
Each figure uses a common two-dimensional color key for all positions:
the total spectral intensity $S$ is shown on a logarithmic scale, while
the red--blue contrast resolves the two sublattices in the trivial
junction and the two spin sectors in the topological junctions.
Gray denotes equal contributions from the two channels.
The upper and lower rows use the energy windows
$|\omega|\leq0.3t$ and $|\omega|\leq0.2t$, respectively.

\begin{figure}[htbp]
  \centering
  \includegraphics[width=\textwidth]{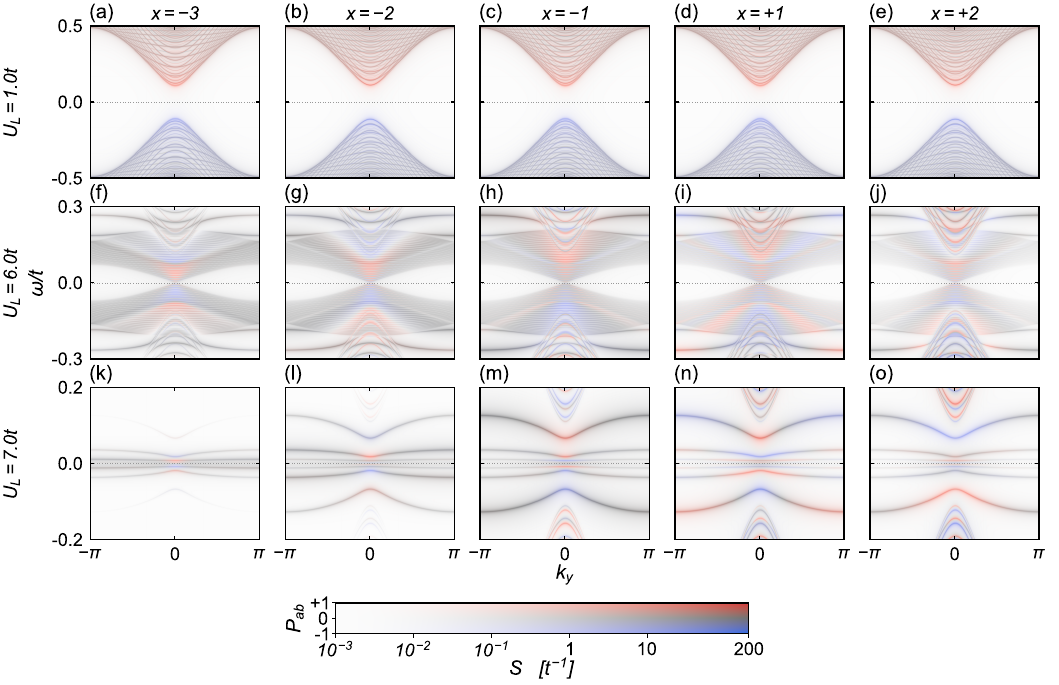}
  \caption{
  Layer-resolved coherent physical-electron spectra of the trivial
  heterostructure with $\mu_L=\mu_R=+0.5t$.
  The rows show (a)--(e) $U_L=1.0t$, (f)--(j) $U_L=6.0t$,
  and (k)--(o) $U_L=7.0t$, with energy windows
  $|\omega|\leq0.5t$, $0.3t$, and $0.2t$, respectively.
  Columns correspond to $x=-3,-2,-1,+1,+2$, from left to right.
  The per-spin intensity $S$ and sublattice contrast $P_{ab}$ follow
  the definitions in Fig.~\ref{fig:sm-trivial-layer-spectra}:
  red and blue indicate $a$- and $b$-dominant weight, respectively,
  and gray indicates equal contributions.
  All panels share the same logarithmic intensity scale.
  Parameters are $\lambda_L=\lambda_R=0$, $U_R=t$, and $V=t$.
  }
  \label{fig:sm-positive-muL-layer-spectra}
\end{figure}

\begin{figure}[htbp]
  \centering
  \includegraphics[width=\textwidth]{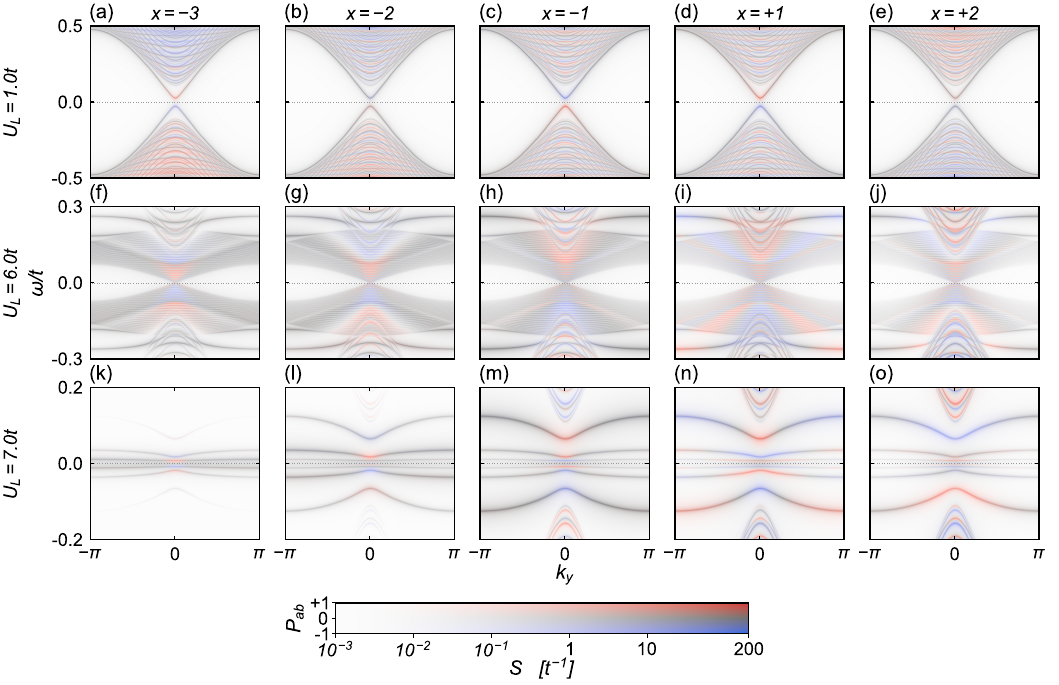}
  \caption{
  Layer-resolved coherent physical-electron spectra of the trivial
  heterostructure with $\mu_L=-0.5t$ and $\mu_R=+0.5t$.
  The rows show (a)--(e) $U_L=1.0t$, (f)--(j) $U_L=6.0t$,
  and (k)--(o) $U_L=7.0t$.
  The columns, energy windows, color scale, and remaining parameters
  are the same as in Fig.~\ref{fig:sm-positive-muL-layer-spectra}.
  }
  \label{fig:sm-negative-muL-layer-spectra}
\end{figure}

Fig.~\ref{fig:sm-trivial-layer-spectra} gives the
$\mu_L=0$ semimetallic-parent comparison discussed in Sec.~E.
Figs.~\ref{fig:sm-positive-muL-layer-spectra} and
\ref{fig:sm-negative-muL-layer-spectra} show the finite-potential
junctions with $\mu_L=+0.5t$ and $-0.5t$, respectively, at fixed
$\mu_R=+0.5t$.
The on-site potentials are $+\mu_r$ on sublattice $a$ and $-\mu_r$
on sublattice $b$ in region $r=L,R$, so the two figures compare
staggered potentials of the same and opposite signs across the interface.

\FloatBarrier

\makeatletter
\patchcmd{\NAT@bibsetnum}{LastBibItem}{SMLastBibItem}{}{}
\patchcmd{\endthebibliography}{LastBibItem}{SMLastBibItem}{}{}
\makeatother


\begin{thebibliography}{85}%
\makeatletter
\providecommand \@ifxundefined [1]{%
 \@ifx{#1\undefined}
}%
\providecommand \@ifnum [1]{%
 \ifnum #1\expandafter \@firstoftwo
 \else \expandafter \@secondoftwo
 \fi
}%
\providecommand \@ifx [1]{%
 \ifx #1\expandafter \@firstoftwo
 \else \expandafter \@secondoftwo
 \fi
}%
\providecommand \natexlab [1]{#1}%
\providecommand \enquote  [1]{``#1''}%
\providecommand \bibnamefont  [1]{#1}%
\providecommand \bibfnamefont [1]{#1}%
\providecommand \citenamefont [1]{#1}%
\providecommand \href@noop [0]{\@secondoftwo}%
\providecommand \href [0]{\begingroup \@sanitize@url \@href}%
\providecommand \@href[1]{\@@startlink{#1}\@@href}%
\providecommand \@@href[1]{\endgroup#1\@@endlink}%
\providecommand \@sanitize@url [0]{\catcode `\\12\catcode `\$12\catcode
  `\&12\catcode `\#12\catcode `\^12\catcode `\_12\catcode `\%12\relax}%
\providecommand \@@startlink[1]{}%
\providecommand \@@endlink[0]{}%
\providecommand \url  [0]{\begingroup\@sanitize@url \@url }%
\providecommand \@url [1]{\endgroup\@href {#1}{\urlprefix }}%
\providecommand \urlprefix  [0]{URL }%
\providecommand \Eprint [0]{\href }%
\providecommand \doibase [0]{https://doi.org/}%
\providecommand \selectlanguage [0]{\@gobble}%
\providecommand \bibinfo  [0]{\@secondoftwo}%
\providecommand \bibfield  [0]{\@secondoftwo}%
\providecommand \translation [1]{[#1]}%
\providecommand \BibitemOpen [0]{}%
\providecommand \bibitemStop [0]{}%
\providecommand \bibitemNoStop [0]{.\EOS\space}%
\providecommand \EOS [0]{\spacefactor3000\relax}%
\providecommand \BibitemShut  [1]{\csname bibitem#1\endcsname}%
\let\auto@bib@innerbib\@empty
\bibitem [{\citenamefont {Hasan}\ and\ \citenamefont {Kane}(2010)}]{Hasan2010}%
  \BibitemOpen
  \bibfield  {author} {\bibinfo {author} {\bibfnamefont {M.~Z.}\ \bibnamefont
  {Hasan}}\ and\ \bibinfo {author} {\bibfnamefont {C.~L.}\ \bibnamefont
  {Kane}},\ }\bibfield  {title} {\bibinfo {title} {Colloquium: Topological
  insulators},\ }\href {https://doi.org/10.1103/RevModPhys.82.3045} {\bibfield
  {journal} {\bibinfo  {journal} {Reviews of Modern Physics}\ }\textbf
  {\bibinfo {volume} {82}},\ \bibinfo {pages} {3045} (\bibinfo {year}
  {2010})}\BibitemShut {NoStop}%
\bibitem [{\citenamefont {Qi}\ and\ \citenamefont {Zhang}(2011)}]{Qi2011}%
  \BibitemOpen
  \bibfield  {author} {\bibinfo {author} {\bibfnamefont {X.-L.}\ \bibnamefont
  {Qi}}\ and\ \bibinfo {author} {\bibfnamefont {S.-C.}\ \bibnamefont {Zhang}},\
  }\bibfield  {title} {\bibinfo {title} {Topological insulators and
  superconductors},\ }\href {https://doi.org/10.1103/RevModPhys.83.1057}
  {\bibfield  {journal} {\bibinfo  {journal} {Reviews of Modern Physics}\
  }\textbf {\bibinfo {volume} {83}},\ \bibinfo {pages} {1057} (\bibinfo {year}
  {2011})}\BibitemShut {NoStop}%
\bibitem [{\citenamefont {Essin}\ and\ \citenamefont
  {Gurarie}(2011)}]{Essin2011}%
  \BibitemOpen
  \bibfield  {author} {\bibinfo {author} {\bibfnamefont {A.~M.}\ \bibnamefont
  {Essin}}\ and\ \bibinfo {author} {\bibfnamefont {V.}~\bibnamefont
  {Gurarie}},\ }\bibfield  {title} {\bibinfo {title} {Bulk-boundary
  correspondence of topological insulators from their respective {Green's}
  functions},\ }\href {https://doi.org/10.1103/PhysRevB.84.125132} {\bibfield
  {journal} {\bibinfo  {journal} {Phys. Rev. B}\ }\textbf {\bibinfo {volume}
  {84}},\ \bibinfo {pages} {125132} (\bibinfo {year} {2011})}\BibitemShut
  {NoStop}%
\bibitem [{\citenamefont {Raghu}\ \emph {et~al.}(2008)\citenamefont {Raghu},
  \citenamefont {Qi}, \citenamefont {Honerkamp},\ and\ \citenamefont
  {Zhang}}]{Raghu2008TopologicalMott}%
  \BibitemOpen
  \bibfield  {author} {\bibinfo {author} {\bibfnamefont {S.}~\bibnamefont
  {Raghu}}, \bibinfo {author} {\bibfnamefont {X.-L.}\ \bibnamefont {Qi}},
  \bibinfo {author} {\bibfnamefont {C.}~\bibnamefont {Honerkamp}},\ and\
  \bibinfo {author} {\bibfnamefont {S.-C.}\ \bibnamefont {Zhang}},\ }\bibfield
  {title} {\bibinfo {title} {Topological {Mott} insulators},\ }\href
  {https://doi.org/10.1103/PhysRevLett.100.156401} {\bibfield  {journal}
  {\bibinfo  {journal} {Phys. Rev. Lett.}\ }\textbf {\bibinfo {volume} {100}},\
  \bibinfo {pages} {156401} (\bibinfo {year} {2008})}\BibitemShut {NoStop}%
\bibitem [{\citenamefont {Pesin}\ and\ \citenamefont
  {Balents}(2010)}]{Pesin2010}%
  \BibitemOpen
  \bibfield  {author} {\bibinfo {author} {\bibfnamefont {D.}~\bibnamefont
  {Pesin}}\ and\ \bibinfo {author} {\bibfnamefont {L.}~\bibnamefont
  {Balents}},\ }\bibfield  {title} {\bibinfo {title} {{Mott} physics and band
  topology in materials with strong spin--orbit interaction},\ }\href
  {https://doi.org/10.1038/nphys1606} {\bibfield  {journal} {\bibinfo
  {journal} {Nature Physics}\ }\textbf {\bibinfo {volume} {6}},\ \bibinfo
  {pages} {376} (\bibinfo {year} {2010})}\BibitemShut {NoStop}%
\bibitem [{\citenamefont {Herbut}\ and\ \citenamefont
  {Janssen}(2014)}]{Herbut2014TopologicalMott}%
  \BibitemOpen
  \bibfield  {author} {\bibinfo {author} {\bibfnamefont {I.~F.}\ \bibnamefont
  {Herbut}}\ and\ \bibinfo {author} {\bibfnamefont {L.}~\bibnamefont
  {Janssen}},\ }\bibfield  {title} {\bibinfo {title} {Topological {Mott}
  insulator in three-dimensional systems with quadratic band touching},\ }\href
  {https://doi.org/10.1103/PhysRevLett.113.106401} {\bibfield  {journal}
  {\bibinfo  {journal} {Phys. Rev. Lett.}\ }\textbf {\bibinfo {volume} {113}},\
  \bibinfo {pages} {106401} (\bibinfo {year} {2014})}\BibitemShut {NoStop}%
\bibitem [{\citenamefont {Rachel}\ and\ \citenamefont
  {Le~Hur}(2010)}]{Rachel2010}%
  \BibitemOpen
  \bibfield  {author} {\bibinfo {author} {\bibfnamefont {S.}~\bibnamefont
  {Rachel}}\ and\ \bibinfo {author} {\bibfnamefont {K.}~\bibnamefont
  {Le~Hur}},\ }\bibfield  {title} {\bibinfo {title} {Topological insulators and
  {Mott} physics from the {Hubbard} interaction},\ }\href
  {https://doi.org/10.1103/PhysRevB.82.075106} {\bibfield  {journal} {\bibinfo
  {journal} {Phys. Rev. B}\ }\textbf {\bibinfo {volume} {82}},\ \bibinfo
  {pages} {075106} (\bibinfo {year} {2010})}\BibitemShut {NoStop}%
\bibitem [{\citenamefont {Kudo}\ \emph {et~al.}(2019)\citenamefont {Kudo},
  \citenamefont {Yoshida},\ and\ \citenamefont
  {Hatsugai}}]{Kudo2019HigherOrderMott}%
  \BibitemOpen
  \bibfield  {author} {\bibinfo {author} {\bibfnamefont {K.}~\bibnamefont
  {Kudo}}, \bibinfo {author} {\bibfnamefont {T.}~\bibnamefont {Yoshida}},\ and\
  \bibinfo {author} {\bibfnamefont {Y.}~\bibnamefont {Hatsugai}},\ }\bibfield
  {title} {\bibinfo {title} {Higher-order topological {Mott} insulators},\
  }\href {https://doi.org/10.1103/PhysRevLett.123.196402} {\bibfield  {journal}
  {\bibinfo  {journal} {Phys. Rev. Lett.}\ }\textbf {\bibinfo {volume} {123}},\
  \bibinfo {pages} {196402} (\bibinfo {year} {2019})}\BibitemShut {NoStop}%
\bibitem [{\citenamefont {Mai}\ \emph {et~al.}(2023)\citenamefont {Mai},
  \citenamefont {Feldman},\ and\ \citenamefont
  {Phillips}}]{Mai2023QuarterMott}%
  \BibitemOpen
  \bibfield  {author} {\bibinfo {author} {\bibfnamefont {P.}~\bibnamefont
  {Mai}}, \bibinfo {author} {\bibfnamefont {B.~E.}\ \bibnamefont {Feldman}},\
  and\ \bibinfo {author} {\bibfnamefont {P.~W.}\ \bibnamefont {Phillips}},\
  }\bibfield  {title} {\bibinfo {title} {Topological {Mott} insulator at
  quarter filling in the interacting {Haldane} model},\ }\href
  {https://doi.org/10.1103/PhysRevResearch.5.013162} {\bibfield  {journal}
  {\bibinfo  {journal} {Phys. Rev. Research}\ }\textbf {\bibinfo {volume}
  {5}},\ \bibinfo {pages} {013162} (\bibinfo {year} {2023})}\BibitemShut
  {NoStop}%
\bibitem [{\citenamefont {Sen}\ \emph {et~al.}(2020)\citenamefont {Sen},
  \citenamefont {Wong},\ and\ \citenamefont {Mitchell}}]{Sen2020Mott}%
  \BibitemOpen
  \bibfield  {author} {\bibinfo {author} {\bibfnamefont {S.}~\bibnamefont
  {Sen}}, \bibinfo {author} {\bibfnamefont {P.~J.}\ \bibnamefont {Wong}},\ and\
  \bibinfo {author} {\bibfnamefont {A.~K.}\ \bibnamefont {Mitchell}},\
  }\bibfield  {title} {\bibinfo {title} {The {Mott} transition as a topological
  phase transition},\ }\href {https://doi.org/10.1103/PhysRevB.102.081110}
  {\bibfield  {journal} {\bibinfo  {journal} {Phys. Rev. B}\ }\textbf {\bibinfo
  {volume} {102}},\ \bibinfo {pages} {081110} (\bibinfo {year}
  {2020})}\BibitemShut {NoStop}%
\bibitem [{\citenamefont {Wagner}\ \emph {et~al.}(2024)\citenamefont {Wagner},
  \citenamefont {Guerci}, \citenamefont {Millis},\ and\ \citenamefont
  {Sangiovanni}}]{PhysRevLett.133.126504}%
  \BibitemOpen
  \bibfield  {author} {\bibinfo {author} {\bibfnamefont {N.}~\bibnamefont
  {Wagner}}, \bibinfo {author} {\bibfnamefont {D.}~\bibnamefont {Guerci}},
  \bibinfo {author} {\bibfnamefont {A.~J.}\ \bibnamefont {Millis}},\ and\
  \bibinfo {author} {\bibfnamefont {G.}~\bibnamefont {Sangiovanni}},\
  }\bibfield  {title} {\bibinfo {title} {Edge zeros and boundary spinons in
  topological {Mott} insulators},\ }\href
  {https://doi.org/10.1103/PhysRevLett.133.126504} {\bibfield  {journal}
  {\bibinfo  {journal} {Phys. Rev. Lett.}\ }\textbf {\bibinfo {volume} {133}},\
  \bibinfo {pages} {126504} (\bibinfo {year} {2024})}\BibitemShut {NoStop}%
\bibitem [{\citenamefont {Wagner}\ \emph {et~al.}(2023)\citenamefont {Wagner},
  \citenamefont {Crippa}, \citenamefont {Amaricci}, \citenamefont {Hansmann},
  \citenamefont {Klett}, \citenamefont {K{\"o}nig}, \citenamefont
  {Sch{\"a}fer}, \citenamefont {Di~Sante}, \citenamefont {Cano}, \citenamefont
  {Millis}, \citenamefont {Georges},\ and\ \citenamefont
  {Sangiovanni}}]{Wagner2023BoundaryZeros}%
  \BibitemOpen
  \bibfield  {author} {\bibinfo {author} {\bibfnamefont {N.}~\bibnamefont
  {Wagner}}, \bibinfo {author} {\bibfnamefont {L.}~\bibnamefont {Crippa}},
  \bibinfo {author} {\bibfnamefont {A.}~\bibnamefont {Amaricci}}, \bibinfo
  {author} {\bibfnamefont {P.}~\bibnamefont {Hansmann}}, \bibinfo {author}
  {\bibfnamefont {M.}~\bibnamefont {Klett}}, \bibinfo {author} {\bibfnamefont
  {E.~J.}\ \bibnamefont {K{\"o}nig}}, \bibinfo {author} {\bibfnamefont
  {T.}~\bibnamefont {Sch{\"a}fer}}, \bibinfo {author} {\bibfnamefont
  {D.}~\bibnamefont {Di~Sante}}, \bibinfo {author} {\bibfnamefont
  {J.}~\bibnamefont {Cano}}, \bibinfo {author} {\bibfnamefont {A.~J.}\
  \bibnamefont {Millis}}, \bibinfo {author} {\bibfnamefont {A.}~\bibnamefont
  {Georges}},\ and\ \bibinfo {author} {\bibfnamefont {G.}~\bibnamefont
  {Sangiovanni}},\ }\bibfield  {title} {\bibinfo {title} {{Mott} insulators
  with boundary zeros},\ }\href {https://doi.org/10.1038/s41467-023-42773-7}
  {\bibfield  {journal} {\bibinfo  {journal} {Nature Communications}\ }\textbf
  {\bibinfo {volume} {14}},\ \bibinfo {pages} {7531} (\bibinfo {year}
  {2023})}\BibitemShut {NoStop}%
\bibitem [{\citenamefont {Ghosh}\ \emph {et~al.}(2025)\citenamefont {Ghosh},
  \citenamefont {Pal}, \citenamefont {Saha},\ and\ \citenamefont
  {Mukherjee}}]{Ghosh2025BuriedCurrents}%
  \BibitemOpen
  \bibfield  {author} {\bibinfo {author} {\bibfnamefont {R.}~\bibnamefont
  {Ghosh}}, \bibinfo {author} {\bibfnamefont {S.}~\bibnamefont {Pal}}, \bibinfo
  {author} {\bibfnamefont {K.}~\bibnamefont {Saha}},\ and\ \bibinfo {author}
  {\bibfnamefont {A.}~\bibnamefont {Mukherjee}},\ }\bibfield  {title} {\bibinfo
  {title} {Spin-imbalance induced buried topological edge currents in {Mott}
  and topological insulator heterostructures},\ }\href
  {https://doi.org/10.1088/1367-2630/ae16c9} {\bibfield  {journal} {\bibinfo
  {journal} {New Journal of Physics}\ }\textbf {\bibinfo {volume} {27}},\
  \bibinfo {pages} {113502} (\bibinfo {year} {2025})},\ \Eprint
  {https://arxiv.org/abs/2501.15474} {arXiv:2501.15474} \BibitemShut {NoStop}%
\bibitem [{\citenamefont {Pangburn}\ \emph {et~al.}(2025)\citenamefont
  {Pangburn}, \citenamefont {Banerjee}, \citenamefont {P{\'e}pin},\ and\
  \citenamefont {Bena}}]{Pangburn2025RingStates}%
  \BibitemOpen
  \bibfield  {author} {\bibinfo {author} {\bibfnamefont {E.}~\bibnamefont
  {Pangburn}}, \bibinfo {author} {\bibfnamefont {A.}~\bibnamefont {Banerjee}},
  \bibinfo {author} {\bibfnamefont {C.}~\bibnamefont {P{\'e}pin}},\ and\
  \bibinfo {author} {\bibfnamefont {C.}~\bibnamefont {Bena}},\ }\bibfield
  {title} {\bibinfo {title} {Impurity-induced {Mott} ring states and {Mott}
  zeros ring states in the {Hubbard} operator formalism},\ }\href
  {https://doi.org/10.1103/lysb-n9zp} {\bibfield  {journal} {\bibinfo
  {journal} {Phys. Rev. B}\ }\textbf {\bibinfo {volume} {112}},\ \bibinfo
  {pages} {125157} (\bibinfo {year} {2025})}\BibitemShut {NoStop}%
\bibitem [{\citenamefont {Yoshida}\ \emph {et~al.}(2014)\citenamefont
  {Yoshida}, \citenamefont {Peters}, \citenamefont {Fujimoto},\ and\
  \citenamefont {Kawakami}}]{Yoshida2014TopologicalMott}%
  \BibitemOpen
  \bibfield  {author} {\bibinfo {author} {\bibfnamefont {T.}~\bibnamefont
  {Yoshida}}, \bibinfo {author} {\bibfnamefont {R.}~\bibnamefont {Peters}},
  \bibinfo {author} {\bibfnamefont {S.}~\bibnamefont {Fujimoto}},\ and\
  \bibinfo {author} {\bibfnamefont {N.}~\bibnamefont {Kawakami}},\ }\bibfield
  {title} {\bibinfo {title} {Characterization of a topological {Mott} insulator
  in one dimension},\ }\href {https://doi.org/10.1103/PhysRevLett.112.196404}
  {\bibfield  {journal} {\bibinfo  {journal} {Phys. Rev. Lett.}\ }\textbf
  {\bibinfo {volume} {112}},\ \bibinfo {pages} {196404} (\bibinfo {year}
  {2014})}\BibitemShut {NoStop}%
\bibitem [{\citenamefont {Ding}\ and\ \citenamefont
  {Si}(2024)}]{Ding2024Impurity}%
  \BibitemOpen
  \bibfield  {author} {\bibinfo {author} {\bibfnamefont {W.}~\bibnamefont
  {Ding}}\ and\ \bibinfo {author} {\bibfnamefont {Q.}~\bibnamefont {Si}},\
  }\bibfield  {title} {\bibinfo {title} {Local density of states induced near
  impurities in {Mott} insulators},\ }\href
  {https://doi.org/10.1103/PhysRevB.110.L081104} {\bibfield  {journal}
  {\bibinfo  {journal} {Phys. Rev. B}\ }\textbf {\bibinfo {volume} {110}},\
  \bibinfo {pages} {L081104} (\bibinfo {year} {2024})}\BibitemShut {NoStop}%
\bibitem [{\citenamefont {Mitra}\ \emph {et~al.}(2026)\citenamefont {Mitra},
  \citenamefont {Xie}, \citenamefont {Kolmer}, \citenamefont {Si},\ and\
  \citenamefont {Setty}}]{Mitra2026ImpurityZeros}%
  \BibitemOpen
  \bibfield  {author} {\bibinfo {author} {\bibfnamefont {S.}~\bibnamefont
  {Mitra}}, \bibinfo {author} {\bibfnamefont {F.}~\bibnamefont {Xie}}, \bibinfo
  {author} {\bibfnamefont {M.}~\bibnamefont {Kolmer}}, \bibinfo {author}
  {\bibfnamefont {Q.}~\bibnamefont {Si}},\ and\ \bibinfo {author}
  {\bibfnamefont {C.}~\bibnamefont {Setty}},\ }\href
  {https://doi.org/10.48550/arXiv.2602.23477} {\bibinfo {title} {Signatures of
  {Green}'s function zeros and their topology using impurity spectroscopy}}
  (\bibinfo {year} {2026}),\ \Eprint {https://arxiv.org/abs/2602.23477}
  {arXiv:2602.23477 [cond-mat.str-el]} \BibitemShut {NoStop}%
\bibitem [{\citenamefont {Dzyaloshinskii}(2003)}]{Dzyaloshinskii2003Luttinger}%
  \BibitemOpen
  \bibfield  {author} {\bibinfo {author} {\bibfnamefont {I.}~\bibnamefont
  {Dzyaloshinskii}},\ }\bibfield  {title} {\bibinfo {title} {Some consequences
  of the {Luttinger} theorem: The {Luttinger} surfaces in non-{Fermi} liquids
  and {Mott} insulators},\ }\href {https://doi.org/10.1103/PhysRevB.68.085113}
  {\bibfield  {journal} {\bibinfo  {journal} {Phys. Rev. B}\ }\textbf {\bibinfo
  {volume} {68}},\ \bibinfo {pages} {085113} (\bibinfo {year}
  {2003})}\BibitemShut {NoStop}%
\bibitem [{\citenamefont {Sakai}\ \emph {et~al.}(2009)\citenamefont {Sakai},
  \citenamefont {Motome},\ and\ \citenamefont {Imada}}]{Sakai2009PolesZeros}%
  \BibitemOpen
  \bibfield  {author} {\bibinfo {author} {\bibfnamefont {S.}~\bibnamefont
  {Sakai}}, \bibinfo {author} {\bibfnamefont {Y.}~\bibnamefont {Motome}},\ and\
  \bibinfo {author} {\bibfnamefont {M.}~\bibnamefont {Imada}},\ }\bibfield
  {title} {\bibinfo {title} {Evolution of electronic structure of doped {Mott}
  insulators: Reconstruction of poles and zeros of {Green}'s function},\ }\href
  {https://doi.org/10.1103/PhysRevLett.102.056404} {\bibfield  {journal}
  {\bibinfo  {journal} {Phys. Rev. Lett.}\ }\textbf {\bibinfo {volume} {102}},\
  \bibinfo {pages} {056404} (\bibinfo {year} {2009})}\BibitemShut {NoStop}%
\bibitem [{\citenamefont {Blason}\ and\ \citenamefont
  {Fabrizio}(2023)}]{Blason2023PolesZeros}%
  \BibitemOpen
  \bibfield  {author} {\bibinfo {author} {\bibfnamefont {A.}~\bibnamefont
  {Blason}}\ and\ \bibinfo {author} {\bibfnamefont {M.}~\bibnamefont
  {Fabrizio}},\ }\bibfield  {title} {\bibinfo {title} {Unified role of
  {Green}'s function poles and zeros in correlated topological insulators},\
  }\href {https://doi.org/10.1103/PhysRevB.108.125115} {\bibfield  {journal}
  {\bibinfo  {journal} {Phys. Rev. B}\ }\textbf {\bibinfo {volume} {108}},\
  \bibinfo {pages} {125115} (\bibinfo {year} {2023})}\BibitemShut {NoStop}%
\bibitem [{\citenamefont {Setty}\ \emph
  {et~al.}(2024{\natexlab{a}})\citenamefont {Setty}, \citenamefont {Sur},
  \citenamefont {Chen}, \citenamefont {Xie}, \citenamefont {Hu}, \citenamefont
  {Paschen}, \citenamefont {Cano},\ and\ \citenamefont
  {Si}}]{Setty2024SymmetryZeros}%
  \BibitemOpen
  \bibfield  {author} {\bibinfo {author} {\bibfnamefont {C.}~\bibnamefont
  {Setty}}, \bibinfo {author} {\bibfnamefont {S.}~\bibnamefont {Sur}}, \bibinfo
  {author} {\bibfnamefont {L.}~\bibnamefont {Chen}}, \bibinfo {author}
  {\bibfnamefont {F.}~\bibnamefont {Xie}}, \bibinfo {author} {\bibfnamefont
  {H.}~\bibnamefont {Hu}}, \bibinfo {author} {\bibfnamefont {S.}~\bibnamefont
  {Paschen}}, \bibinfo {author} {\bibfnamefont {J.}~\bibnamefont {Cano}},\ and\
  \bibinfo {author} {\bibfnamefont {Q.}~\bibnamefont {Si}},\ }\bibfield
  {title} {\bibinfo {title} {Symmetry constraints and spectral crossing in a
  {Mott} insulator with {Green}'s function zeros},\ }\href
  {https://doi.org/10.1103/PhysRevResearch.6.L032018} {\bibfield  {journal}
  {\bibinfo  {journal} {Phys. Rev. Research}\ }\textbf {\bibinfo {volume}
  {6}},\ \bibinfo {pages} {L032018} (\bibinfo {year}
  {2024}{\natexlab{a}})}\BibitemShut {NoStop}%
\bibitem [{\citenamefont {Setty}\ \emph
  {et~al.}(2024{\natexlab{b}})\citenamefont {Setty}, \citenamefont {Xie},
  \citenamefont {Sur}, \citenamefont {Chen}, \citenamefont {Vergniory},\ and\
  \citenamefont {Si}}]{Setty2024Zeros}%
  \BibitemOpen
  \bibfield  {author} {\bibinfo {author} {\bibfnamefont {C.}~\bibnamefont
  {Setty}}, \bibinfo {author} {\bibfnamefont {F.}~\bibnamefont {Xie}}, \bibinfo
  {author} {\bibfnamefont {S.}~\bibnamefont {Sur}}, \bibinfo {author}
  {\bibfnamefont {L.}~\bibnamefont {Chen}}, \bibinfo {author} {\bibfnamefont
  {M.~G.}\ \bibnamefont {Vergniory}},\ and\ \bibinfo {author} {\bibfnamefont
  {Q.}~\bibnamefont {Si}},\ }\bibfield  {title} {\bibinfo {title} {Electronic
  properties, correlated topology, and {Green}'s function zeros},\ }\href
  {https://doi.org/10.1103/PhysRevResearch.6.033235} {\bibfield  {journal}
  {\bibinfo  {journal} {Phys. Rev. Research}\ }\textbf {\bibinfo {volume}
  {6}},\ \bibinfo {pages} {033235} (\bibinfo {year}
  {2024}{\natexlab{b}})}\BibitemShut {NoStop}%
\bibitem [{\citenamefont {Gurarie}(2011)}]{Gurarie2011}%
  \BibitemOpen
  \bibfield  {author} {\bibinfo {author} {\bibfnamefont {V.}~\bibnamefont
  {Gurarie}},\ }\bibfield  {title} {\bibinfo {title} {Single-particle {Green}'s
  functions and interacting topological insulators},\ }\href
  {https://doi.org/10.1103/PhysRevB.83.085426} {\bibfield  {journal} {\bibinfo
  {journal} {Phys. Rev. B}\ }\textbf {\bibinfo {volume} {83}},\ \bibinfo
  {pages} {085426} (\bibinfo {year} {2011})}\BibitemShut {NoStop}%
\bibitem [{\citenamefont {Bollmann}\ \emph {et~al.}(2024)\citenamefont
  {Bollmann}, \citenamefont {Setty}, \citenamefont {Seifert},\ and\
  \citenamefont {K{\"o}nig}}]{Bollmann2024Zeros}%
  \BibitemOpen
  \bibfield  {author} {\bibinfo {author} {\bibfnamefont {S.}~\bibnamefont
  {Bollmann}}, \bibinfo {author} {\bibfnamefont {C.}~\bibnamefont {Setty}},
  \bibinfo {author} {\bibfnamefont {U.~F.~P.}\ \bibnamefont {Seifert}},\ and\
  \bibinfo {author} {\bibfnamefont {E.~J.}\ \bibnamefont {K{\"o}nig}},\
  }\bibfield  {title} {\bibinfo {title} {Topological {Green}'s function zeros
  in an exactly solved model and beyond},\ }\href
  {https://doi.org/10.1103/PhysRevLett.133.136504} {\bibfield  {journal}
  {\bibinfo  {journal} {Phys. Rev. Lett.}\ }\textbf {\bibinfo {volume} {133}},\
  \bibinfo {pages} {136504} (\bibinfo {year} {2024})}\BibitemShut {NoStop}%
\bibitem [{\citenamefont {Borgnia}\ \emph {et~al.}(2020)\citenamefont
  {Borgnia}, \citenamefont {Kruchkov},\ and\ \citenamefont
  {Slager}}]{Borgnia2020NonHermitian}%
  \BibitemOpen
  \bibfield  {author} {\bibinfo {author} {\bibfnamefont {D.~S.}\ \bibnamefont
  {Borgnia}}, \bibinfo {author} {\bibfnamefont {A.~J.}\ \bibnamefont
  {Kruchkov}},\ and\ \bibinfo {author} {\bibfnamefont {R.-J.}\ \bibnamefont
  {Slager}},\ }\bibfield  {title} {\bibinfo {title} {Non-{Hermitian} boundary
  modes and topology},\ }\href {https://doi.org/10.1103/PhysRevLett.124.056802}
  {\bibfield  {journal} {\bibinfo  {journal} {Phys. Rev. Lett.}\ }\textbf
  {\bibinfo {volume} {124}},\ \bibinfo {pages} {056802} (\bibinfo {year}
  {2020})}\BibitemShut {NoStop}%
\bibitem [{\citenamefont {Ohtomo}\ and\ \citenamefont
  {Hwang}(2004)}]{ohtomo2004high}%
  \BibitemOpen
  \bibfield  {author} {\bibinfo {author} {\bibfnamefont {A.}~\bibnamefont
  {Ohtomo}}\ and\ \bibinfo {author} {\bibfnamefont {H.~Y.}\ \bibnamefont
  {Hwang}},\ }\bibfield  {title} {\bibinfo {title} {A high-mobility electron
  gas at the {LaAlO$_3$/SrTiO$_3$} heterointerface},\ }\href
  {https://doi.org/10.1038/nature02308} {\bibfield  {journal} {\bibinfo
  {journal} {Nature}\ }\textbf {\bibinfo {volume} {427}},\ \bibinfo {pages}
  {423} (\bibinfo {year} {2004})}\BibitemShut {NoStop}%
\bibitem [{\citenamefont {Okamoto}\ and\ \citenamefont
  {Millis}(2004{\natexlab{a}})}]{okamoto2004electronic}%
  \BibitemOpen
  \bibfield  {author} {\bibinfo {author} {\bibfnamefont {S.}~\bibnamefont
  {Okamoto}}\ and\ \bibinfo {author} {\bibfnamefont {A.~J.}\ \bibnamefont
  {Millis}},\ }\bibfield  {title} {\bibinfo {title} {Electronic reconstruction
  at an interface between a {Mott} insulator and a band insulator},\ }\href
  {https://doi.org/10.1038/nature02450} {\bibfield  {journal} {\bibinfo
  {journal} {Nature}\ }\textbf {\bibinfo {volume} {428}},\ \bibinfo {pages}
  {630} (\bibinfo {year} {2004}{\natexlab{a}})}\BibitemShut {NoStop}%
\bibitem [{\citenamefont {Hwang}\ \emph {et~al.}(2012)\citenamefont {Hwang},
  \citenamefont {Iwasa}, \citenamefont {Kawasaki}, \citenamefont {Keimer},
  \citenamefont {Nagaosa},\ and\ \citenamefont {Tokura}}]{Hwang2012}%
  \BibitemOpen
  \bibfield  {author} {\bibinfo {author} {\bibfnamefont {H.~Y.}\ \bibnamefont
  {Hwang}}, \bibinfo {author} {\bibfnamefont {Y.}~\bibnamefont {Iwasa}},
  \bibinfo {author} {\bibfnamefont {M.}~\bibnamefont {Kawasaki}}, \bibinfo
  {author} {\bibfnamefont {B.}~\bibnamefont {Keimer}}, \bibinfo {author}
  {\bibfnamefont {N.}~\bibnamefont {Nagaosa}},\ and\ \bibinfo {author}
  {\bibfnamefont {Y.}~\bibnamefont {Tokura}},\ }\bibfield  {title} {\bibinfo
  {title} {Emergent phenomena at oxide interfaces},\ }\href
  {https://doi.org/10.1038/nmat3223} {\bibfield  {journal} {\bibinfo  {journal}
  {Nature Materials}\ }\textbf {\bibinfo {volume} {11}},\ \bibinfo {pages}
  {103} (\bibinfo {year} {2012})}\BibitemShut {NoStop}%
\bibitem [{\citenamefont {Zheng}\ \emph {et~al.}(2024)\citenamefont {Zheng},
  \citenamefont {Liu}, \citenamefont {Zhang}, \citenamefont {Zhou},
  \citenamefont {Yang}, \citenamefont {Shi}, \citenamefont {Tanigaki},\ and\
  \citenamefont {Du}}]{Zheng2024}%
  \BibitemOpen
  \bibfield  {author} {\bibinfo {author} {\bibfnamefont {X.}~\bibnamefont
  {Zheng}}, \bibinfo {author} {\bibfnamefont {Z.-X.}\ \bibnamefont {Liu}},
  \bibinfo {author} {\bibfnamefont {C.}~\bibnamefont {Zhang}}, \bibinfo
  {author} {\bibfnamefont {H.}~\bibnamefont {Zhou}}, \bibinfo {author}
  {\bibfnamefont {C.}~\bibnamefont {Yang}}, \bibinfo {author} {\bibfnamefont
  {Y.}~\bibnamefont {Shi}}, \bibinfo {author} {\bibfnamefont {K.}~\bibnamefont
  {Tanigaki}},\ and\ \bibinfo {author} {\bibfnamefont {R.-R.}\ \bibnamefont
  {Du}},\ }\bibfield  {title} {\bibinfo {title} {Incommensurate charge
  super-modulation and hidden dipole order in layered {Kitaev} material
  {$\alpha$-RuCl$_3$}},\ }\href {https://doi.org/10.1038/s41467-024-52019-9}
  {\bibfield  {journal} {\bibinfo  {journal} {Nat. Commun.}\ }\textbf {\bibinfo
  {volume} {15}},\ \bibinfo {pages} {7658} (\bibinfo {year}
  {2024})}\BibitemShut {NoStop}%
\bibitem [{\citenamefont {Helmes}\ \emph {et~al.}(2008)\citenamefont {Helmes},
  \citenamefont {Costi},\ and\ \citenamefont {Rosch}}]{PhysRevLett.101.066802}%
  \BibitemOpen
  \bibfield  {author} {\bibinfo {author} {\bibfnamefont {R.~W.}\ \bibnamefont
  {Helmes}}, \bibinfo {author} {\bibfnamefont {T.~A.}\ \bibnamefont {Costi}},\
  and\ \bibinfo {author} {\bibfnamefont {A.}~\bibnamefont {Rosch}},\ }\bibfield
   {title} {\bibinfo {title} {{Kondo} proximity effect: How does a metal
  penetrate into a {Mott} insulator?},\ }\href
  {https://doi.org/10.1103/PhysRevLett.101.066802} {\bibfield  {journal}
  {\bibinfo  {journal} {Phys. Rev. Lett.}\ }\textbf {\bibinfo {volume} {101}},\
  \bibinfo {pages} {066802} (\bibinfo {year} {2008})}\BibitemShut {NoStop}%
\bibitem [{\citenamefont {Okamoto}\ and\ \citenamefont
  {Millis}(2004{\natexlab{b}})}]{PhysRevB.70.075101}%
  \BibitemOpen
  \bibfield  {author} {\bibinfo {author} {\bibfnamefont {S.}~\bibnamefont
  {Okamoto}}\ and\ \bibinfo {author} {\bibfnamefont {A.~J.}\ \bibnamefont
  {Millis}},\ }\bibfield  {title} {\bibinfo {title} {Theory of {Mott}
  insulator--band insulator heterostructures},\ }\href
  {https://doi.org/10.1103/PhysRevB.70.075101} {\bibfield  {journal} {\bibinfo
  {journal} {Phys. Rev. B}\ }\textbf {\bibinfo {volume} {70}},\ \bibinfo
  {pages} {075101} (\bibinfo {year} {2004}{\natexlab{b}})}\BibitemShut
  {NoStop}%
\bibitem [{\citenamefont {Ueda}\ \emph {et~al.}(2012)\citenamefont {Ueda},
  \citenamefont {Kawakami},\ and\ \citenamefont
  {Sigrist}}]{PhysRevB.85.235112}%
  \BibitemOpen
  \bibfield  {author} {\bibinfo {author} {\bibfnamefont {S.}~\bibnamefont
  {Ueda}}, \bibinfo {author} {\bibfnamefont {N.}~\bibnamefont {Kawakami}},\
  and\ \bibinfo {author} {\bibfnamefont {M.}~\bibnamefont {Sigrist}},\
  }\bibfield  {title} {\bibinfo {title} {Electronic and magnetic properties in
  strongly correlated heterostructures},\ }\href
  {https://doi.org/10.1103/PhysRevB.85.235112} {\bibfield  {journal} {\bibinfo
  {journal} {Phys. Rev. B}\ }\textbf {\bibinfo {volume} {85}},\ \bibinfo
  {pages} {235112} (\bibinfo {year} {2012})}\BibitemShut {NoStop}%
\bibitem [{\citenamefont {Euverte}\ \emph {et~al.}(2012)\citenamefont
  {Euverte}, \citenamefont {H\'ebert}, \citenamefont {Chiesa}, \citenamefont
  {Scalettar},\ and\ \citenamefont {Batrouni}}]{PhysRevLett.108.246401}%
  \BibitemOpen
  \bibfield  {author} {\bibinfo {author} {\bibfnamefont {A.}~\bibnamefont
  {Euverte}}, \bibinfo {author} {\bibfnamefont {F.}~\bibnamefont {H\'ebert}},
  \bibinfo {author} {\bibfnamefont {S.}~\bibnamefont {Chiesa}}, \bibinfo
  {author} {\bibfnamefont {R.~T.}\ \bibnamefont {Scalettar}},\ and\ \bibinfo
  {author} {\bibfnamefont {G.~G.}\ \bibnamefont {Batrouni}},\ }\bibfield
  {title} {\bibinfo {title} {{Kondo} screening and magnetism at interfaces},\
  }\href {https://doi.org/10.1103/PhysRevLett.108.246401} {\bibfield  {journal}
  {\bibinfo  {journal} {Phys. Rev. Lett.}\ }\textbf {\bibinfo {volume} {108}},\
  \bibinfo {pages} {246401} (\bibinfo {year} {2012})}\BibitemShut {NoStop}%
\bibitem [{\citenamefont {Ohtomo}\ \emph {et~al.}(2002)\citenamefont {Ohtomo},
  \citenamefont {Muller}, \citenamefont {Grazul},\ and\ \citenamefont
  {Hwang}}]{Ohtomo2002Titanate}%
  \BibitemOpen
  \bibfield  {author} {\bibinfo {author} {\bibfnamefont {A.}~\bibnamefont
  {Ohtomo}}, \bibinfo {author} {\bibfnamefont {D.~A.}\ \bibnamefont {Muller}},
  \bibinfo {author} {\bibfnamefont {J.~L.}\ \bibnamefont {Grazul}},\ and\
  \bibinfo {author} {\bibfnamefont {H.~Y.}\ \bibnamefont {Hwang}},\ }\bibfield
  {title} {\bibinfo {title} {Artificial charge-modulation in atomic-scale
  perovskite titanate superlattices},\ }\href
  {https://doi.org/10.1038/nature00977} {\bibfield  {journal} {\bibinfo
  {journal} {Nature}\ }\textbf {\bibinfo {volume} {419}},\ \bibinfo {pages}
  {378} (\bibinfo {year} {2002})}\BibitemShut {NoStop}%
\bibitem [{\citenamefont {Biscaras}\ \emph {et~al.}(2010)\citenamefont
  {Biscaras}, \citenamefont {Bergeal}, \citenamefont {Kushwaha}, \citenamefont
  {Wolf}, \citenamefont {Rastogi}, \citenamefont {Budhani},\ and\ \citenamefont
  {Lesueur}}]{Biscaras2010LTOSTO}%
  \BibitemOpen
  \bibfield  {author} {\bibinfo {author} {\bibfnamefont {J.}~\bibnamefont
  {Biscaras}}, \bibinfo {author} {\bibfnamefont {N.}~\bibnamefont {Bergeal}},
  \bibinfo {author} {\bibfnamefont {A.}~\bibnamefont {Kushwaha}}, \bibinfo
  {author} {\bibfnamefont {T.}~\bibnamefont {Wolf}}, \bibinfo {author}
  {\bibfnamefont {A.}~\bibnamefont {Rastogi}}, \bibinfo {author} {\bibfnamefont
  {R.~C.}\ \bibnamefont {Budhani}},\ and\ \bibinfo {author} {\bibfnamefont
  {J.}~\bibnamefont {Lesueur}},\ }\bibfield  {title} {\bibinfo {title}
  {Two-dimensional superconductivity at a {Mott} insulator/band insulator
  interface {LaTiO$_3$/SrTiO$_3$}},\ }\href
  {https://doi.org/10.1038/ncomms1084} {\bibfield  {journal} {\bibinfo
  {journal} {Nature Communications}\ }\textbf {\bibinfo {volume} {1}},\
  \bibinfo {pages} {89} (\bibinfo {year} {2010})}\BibitemShut {NoStop}%
\bibitem [{\citenamefont {Tsymbal}\ \emph {et~al.}(2012)\citenamefont
  {Tsymbal}, \citenamefont {Dagotto}, \citenamefont {Eom},\ and\ \citenamefont
  {Ramesh}}]{Tsymbal_book_2012}%
  \BibitemOpen
  \bibinfo {editor} {\bibfnamefont {E.~Y.}\ \bibnamefont {Tsymbal}}, \bibinfo
  {editor} {\bibfnamefont {E.~R.~A.}\ \bibnamefont {Dagotto}}, \bibinfo
  {editor} {\bibfnamefont {C.-B.}\ \bibnamefont {Eom}},\ and\ \bibinfo {editor}
  {\bibfnamefont {R.}~\bibnamefont {Ramesh}},\ eds.,\ \href
  {https://doi.org/10.1093/acprof:oso/9780199584123.001.0001} {\emph {\bibinfo
  {title} {Multifunctional Oxide Heterostructures}}}\ (\bibinfo  {publisher}
  {Oxford University Press},\ \bibinfo {year} {2012})\BibitemShut {NoStop}%
\bibitem [{\citenamefont {Choi}\ \emph {et~al.}(2026)\citenamefont {Choi},
  \citenamefont {Moreschini}, \citenamefont {Bostwick}, \citenamefont
  {Williams}, \citenamefont {Chang},\ and\ \citenamefont
  {Rotenberg}}]{Choi2026Correlation}%
  \BibitemOpen
  \bibfield  {author} {\bibinfo {author} {\bibfnamefont {B.~K.}\ \bibnamefont
  {Choi}}, \bibinfo {author} {\bibfnamefont {L.}~\bibnamefont {Moreschini}},
  \bibinfo {author} {\bibfnamefont {A.}~\bibnamefont {Bostwick}}, \bibinfo
  {author} {\bibfnamefont {R.~S.}\ \bibnamefont {Williams}}, \bibinfo {author}
  {\bibfnamefont {Y.~J.}\ \bibnamefont {Chang}},\ and\ \bibinfo {author}
  {\bibfnamefont {E.}~\bibnamefont {Rotenberg}},\ }\bibfield  {title} {\bibinfo
  {title} {Correlation control of the {Mott} transition in
  {LaTiO$_3$/SrTiO$_3$} heterostructures},\ }\href
  {https://doi.org/10.1038/s43246-025-01032-6} {\bibfield  {journal} {\bibinfo
  {journal} {Communications Materials}\ }\textbf {\bibinfo {volume} {7}},\
  \bibinfo {pages} {18} (\bibinfo {year} {2026})}\BibitemShut {NoStop}%
\bibitem [{\citenamefont {Caviglia}\ \emph {et~al.}(2008)\citenamefont
  {Caviglia}, \citenamefont {Gariglio}, \citenamefont {Reyren}, \citenamefont
  {Jaccard}, \citenamefont {Schneider}, \citenamefont {Gabay}, \citenamefont
  {Thiel}, \citenamefont {Hammerl}, \citenamefont {Mannhart},\ and\
  \citenamefont {Triscone}}]{Caviglia2008FieldEffect}%
  \BibitemOpen
  \bibfield  {author} {\bibinfo {author} {\bibfnamefont {A.~D.}\ \bibnamefont
  {Caviglia}}, \bibinfo {author} {\bibfnamefont {S.}~\bibnamefont {Gariglio}},
  \bibinfo {author} {\bibfnamefont {N.}~\bibnamefont {Reyren}}, \bibinfo
  {author} {\bibfnamefont {D.}~\bibnamefont {Jaccard}}, \bibinfo {author}
  {\bibfnamefont {T.}~\bibnamefont {Schneider}}, \bibinfo {author}
  {\bibfnamefont {M.}~\bibnamefont {Gabay}}, \bibinfo {author} {\bibfnamefont
  {S.}~\bibnamefont {Thiel}}, \bibinfo {author} {\bibfnamefont
  {G.}~\bibnamefont {Hammerl}}, \bibinfo {author} {\bibfnamefont
  {J.}~\bibnamefont {Mannhart}},\ and\ \bibinfo {author} {\bibfnamefont
  {J.-M.}\ \bibnamefont {Triscone}},\ }\bibfield  {title} {\bibinfo {title}
  {Electric field control of the {LaAlO$_3$/SrTiO$_3$} interface ground
  state},\ }\href {https://doi.org/10.1038/nature07576} {\bibfield  {journal}
  {\bibinfo  {journal} {Nature}\ }\textbf {\bibinfo {volume} {456}},\ \bibinfo
  {pages} {624} (\bibinfo {year} {2008})}\BibitemShut {NoStop}%
\bibitem [{\citenamefont {Ueda}\ \emph {et~al.}(2013)\citenamefont {Ueda},
  \citenamefont {Kawakami},\ and\ \citenamefont
  {Sigrist}}]{PhysRevB.87.161108}%
  \BibitemOpen
  \bibfield  {author} {\bibinfo {author} {\bibfnamefont {S.}~\bibnamefont
  {Ueda}}, \bibinfo {author} {\bibfnamefont {N.}~\bibnamefont {Kawakami}},\
  and\ \bibinfo {author} {\bibfnamefont {M.}~\bibnamefont {Sigrist}},\
  }\bibfield  {title} {\bibinfo {title} {Proximity effects in a
  topological-insulator/{Mott}-insulator heterostructure},\ }\href
  {https://doi.org/10.1103/PhysRevB.87.161108} {\bibfield  {journal} {\bibinfo
  {journal} {Phys. Rev. B}\ }\textbf {\bibinfo {volume} {87}},\ \bibinfo
  {pages} {161108} (\bibinfo {year} {2013})}\BibitemShut {NoStop}%
\bibitem [{\citenamefont {Ishida}\ and\ \citenamefont
  {Liebsch}(2014)}]{PhysRevB.90.205134}%
  \BibitemOpen
  \bibfield  {author} {\bibinfo {author} {\bibfnamefont {H.}~\bibnamefont
  {Ishida}}\ and\ \bibinfo {author} {\bibfnamefont {A.}~\bibnamefont
  {Liebsch}},\ }\bibfield  {title} {\bibinfo {title} {Buried topological edge
  state associated with interface between topological band insulator and {Mott}
  insulator},\ }\href {https://doi.org/10.1103/PhysRevB.90.205134} {\bibfield
  {journal} {\bibinfo  {journal} {Phys. Rev. B}\ }\textbf {\bibinfo {volume}
  {90}},\ \bibinfo {pages} {205134} (\bibinfo {year} {2014})}\BibitemShut
  {NoStop}%
\bibitem [{\citenamefont {Cao}\ \emph {et~al.}(2018{\natexlab{a}})\citenamefont
  {Cao}, \citenamefont {Fatemi}, \citenamefont {Demir}, \citenamefont {Fang},
  \citenamefont {Tomarken}, \citenamefont {Luo}, \citenamefont
  {Sanchez-Yamagishi}, \citenamefont {Watanabe}, \citenamefont {Taniguchi},
  \citenamefont {Kaxiras}, \citenamefont {Ashoori},\ and\ \citenamefont
  {Jarillo-Herrero}}]{Cao2018a}%
  \BibitemOpen
  \bibfield  {author} {\bibinfo {author} {\bibfnamefont {Y.}~\bibnamefont
  {Cao}}, \bibinfo {author} {\bibfnamefont {V.}~\bibnamefont {Fatemi}},
  \bibinfo {author} {\bibfnamefont {A.}~\bibnamefont {Demir}}, \bibinfo
  {author} {\bibfnamefont {S.}~\bibnamefont {Fang}}, \bibinfo {author}
  {\bibfnamefont {S.~L.}\ \bibnamefont {Tomarken}}, \bibinfo {author}
  {\bibfnamefont {J.~Y.}\ \bibnamefont {Luo}}, \bibinfo {author} {\bibfnamefont
  {J.~D.}\ \bibnamefont {Sanchez-Yamagishi}}, \bibinfo {author} {\bibfnamefont
  {K.}~\bibnamefont {Watanabe}}, \bibinfo {author} {\bibfnamefont
  {T.}~\bibnamefont {Taniguchi}}, \bibinfo {author} {\bibfnamefont
  {E.}~\bibnamefont {Kaxiras}}, \bibinfo {author} {\bibfnamefont {R.~C.}\
  \bibnamefont {Ashoori}},\ and\ \bibinfo {author} {\bibfnamefont
  {P.}~\bibnamefont {Jarillo-Herrero}},\ }\bibfield  {title} {\bibinfo {title}
  {Correlated insulator behaviour at half-filling in magic-angle graphene
  superlattices},\ }\href {https://doi.org/10.1038/nature26154} {\bibfield
  {journal} {\bibinfo  {journal} {Nature}\ }\textbf {\bibinfo {volume} {556}},\
  \bibinfo {pages} {80} (\bibinfo {year} {2018}{\natexlab{a}})}\BibitemShut
  {NoStop}%
\bibitem [{\citenamefont {Cao}\ \emph {et~al.}(2018{\natexlab{b}})\citenamefont
  {Cao}, \citenamefont {Fatemi}, \citenamefont {Fang}, \citenamefont
  {Watanabe}, \citenamefont {Taniguchi}, \citenamefont {Kaxiras},\ and\
  \citenamefont {Jarillo-Herrero}}]{Cao2018b}%
  \BibitemOpen
  \bibfield  {author} {\bibinfo {author} {\bibfnamefont {Y.}~\bibnamefont
  {Cao}}, \bibinfo {author} {\bibfnamefont {V.}~\bibnamefont {Fatemi}},
  \bibinfo {author} {\bibfnamefont {S.}~\bibnamefont {Fang}}, \bibinfo {author}
  {\bibfnamefont {K.}~\bibnamefont {Watanabe}}, \bibinfo {author}
  {\bibfnamefont {T.}~\bibnamefont {Taniguchi}}, \bibinfo {author}
  {\bibfnamefont {E.}~\bibnamefont {Kaxiras}},\ and\ \bibinfo {author}
  {\bibfnamefont {P.}~\bibnamefont {Jarillo-Herrero}},\ }\bibfield  {title}
  {\bibinfo {title} {Unconventional superconductivity in magic-angle graphene
  superlattices},\ }\href {https://doi.org/10.1038/nature26160} {\bibfield
  {journal} {\bibinfo  {journal} {Nature}\ }\textbf {\bibinfo {volume} {556}},\
  \bibinfo {pages} {43} (\bibinfo {year} {2018}{\natexlab{b}})}\BibitemShut
  {NoStop}%
\bibitem [{\citenamefont {Wu}\ \emph {et~al.}(2018)\citenamefont {Wu},
  \citenamefont {Lovorn}, \citenamefont {Tutuc},\ and\ \citenamefont
  {MacDonald}}]{Wu2018}%
  \BibitemOpen
  \bibfield  {author} {\bibinfo {author} {\bibfnamefont {F.}~\bibnamefont
  {Wu}}, \bibinfo {author} {\bibfnamefont {T.}~\bibnamefont {Lovorn}}, \bibinfo
  {author} {\bibfnamefont {E.}~\bibnamefont {Tutuc}},\ and\ \bibinfo {author}
  {\bibfnamefont {A.~H.}\ \bibnamefont {MacDonald}},\ }\bibfield  {title}
  {\bibinfo {title} {{Hubbard} model physics in transition metal dichalcogenide
  moir{\'e} bands},\ }\href {https://doi.org/10.1103/PhysRevLett.121.026402}
  {\bibfield  {journal} {\bibinfo  {journal} {Phys. Rev. Lett.}\ }\textbf
  {\bibinfo {volume} {121}},\ \bibinfo {pages} {026402} (\bibinfo {year}
  {2018})}\BibitemShut {NoStop}%
\bibitem [{\citenamefont {Chen}\ \emph {et~al.}(2026)\citenamefont {Chen},
  \citenamefont {Zhang}, \citenamefont {Huang}, \citenamefont {Xiang},
  \citenamefont {Zhou}, \citenamefont {Ma}, \citenamefont {Lou}, \citenamefont
  {Ji}, \citenamefont {Zhang}, \citenamefont {Jin}, \citenamefont {An},
  \citenamefont {Wu}, \citenamefont {Cheng},\ and\ \citenamefont
  {Wang}}]{Chen2026Hysteresis}%
  \BibitemOpen
  \bibfield  {author} {\bibinfo {author} {\bibfnamefont {Y.}~\bibnamefont
  {Chen}}, \bibinfo {author} {\bibfnamefont {W.}~\bibnamefont {Zhang}},
  \bibinfo {author} {\bibfnamefont {M.}~\bibnamefont {Huang}}, \bibinfo
  {author} {\bibfnamefont {S.}~\bibnamefont {Xiang}}, \bibinfo {author}
  {\bibfnamefont {Z.}~\bibnamefont {Zhou}}, \bibinfo {author} {\bibfnamefont
  {Y.}~\bibnamefont {Ma}}, \bibinfo {author} {\bibfnamefont {C.}~\bibnamefont
  {Lou}}, \bibinfo {author} {\bibfnamefont {H.}~\bibnamefont {Ji}}, \bibinfo
  {author} {\bibfnamefont {A.}~\bibnamefont {Zhang}}, \bibinfo {author}
  {\bibfnamefont {Y.}~\bibnamefont {Jin}}, \bibinfo {author} {\bibfnamefont
  {L.}~\bibnamefont {An}}, \bibinfo {author} {\bibfnamefont {Z.}~\bibnamefont
  {Wu}}, \bibinfo {author} {\bibfnamefont {C.}~\bibnamefont {Cheng}},\ and\
  \bibinfo {author} {\bibfnamefont {N.}~\bibnamefont {Wang}},\ }\bibfield
  {title} {\bibinfo {title} {Correlation enhanced resistance hysteresis near
  half filling in {MoS$_2$/WSe$_2$} heterobilayer},\ }\href
  {https://doi.org/10.1088/0256-307X/43/7/070801} {\bibfield  {journal}
  {\bibinfo  {journal} {Chinese Physics Letters}\ }\textbf {\bibinfo {volume}
  {43}},\ \bibinfo {pages} {070801} (\bibinfo {year} {2026})}\BibitemShut
  {NoStop}%
\bibitem [{\citenamefont {Sharpe}\ \emph {et~al.}(2019)\citenamefont {Sharpe},
  \citenamefont {Fox}, \citenamefont {Barnard}, \citenamefont {Finney},
  \citenamefont {Watanabe}, \citenamefont {Taniguchi}, \citenamefont
  {Kastner},\ and\ \citenamefont {Goldhaber-Gordon}}]{Sharpe2019}%
  \BibitemOpen
  \bibfield  {author} {\bibinfo {author} {\bibfnamefont {A.~L.}\ \bibnamefont
  {Sharpe}}, \bibinfo {author} {\bibfnamefont {E.~J.}\ \bibnamefont {Fox}},
  \bibinfo {author} {\bibfnamefont {A.~W.}\ \bibnamefont {Barnard}}, \bibinfo
  {author} {\bibfnamefont {J.}~\bibnamefont {Finney}}, \bibinfo {author}
  {\bibfnamefont {K.}~\bibnamefont {Watanabe}}, \bibinfo {author}
  {\bibfnamefont {T.}~\bibnamefont {Taniguchi}}, \bibinfo {author}
  {\bibfnamefont {M.~A.}\ \bibnamefont {Kastner}},\ and\ \bibinfo {author}
  {\bibfnamefont {D.}~\bibnamefont {Goldhaber-Gordon}},\ }\bibfield  {title}
  {\bibinfo {title} {Emergent ferromagnetism near three-quarters filling in
  twisted bilayer graphene},\ }\href {https://doi.org/10.1126/science.aaw3780}
  {\bibfield  {journal} {\bibinfo  {journal} {Science}\ }\textbf {\bibinfo
  {volume} {365}},\ \bibinfo {pages} {605} (\bibinfo {year}
  {2019})}\BibitemShut {NoStop}%
\bibitem [{\citenamefont {Serlin}\ \emph {et~al.}(2020)\citenamefont {Serlin},
  \citenamefont {Tschirhart}, \citenamefont {Polshyn}, \citenamefont {Zhang},
  \citenamefont {Zhu}, \citenamefont {Watanabe}, \citenamefont {Taniguchi},
  \citenamefont {Balents},\ and\ \citenamefont {Young}}]{Serlin2020}%
  \BibitemOpen
  \bibfield  {author} {\bibinfo {author} {\bibfnamefont {M.}~\bibnamefont
  {Serlin}}, \bibinfo {author} {\bibfnamefont {C.~L.}\ \bibnamefont
  {Tschirhart}}, \bibinfo {author} {\bibfnamefont {H.}~\bibnamefont {Polshyn}},
  \bibinfo {author} {\bibfnamefont {Y.}~\bibnamefont {Zhang}}, \bibinfo
  {author} {\bibfnamefont {J.}~\bibnamefont {Zhu}}, \bibinfo {author}
  {\bibfnamefont {K.}~\bibnamefont {Watanabe}}, \bibinfo {author}
  {\bibfnamefont {T.}~\bibnamefont {Taniguchi}}, \bibinfo {author}
  {\bibfnamefont {L.}~\bibnamefont {Balents}},\ and\ \bibinfo {author}
  {\bibfnamefont {A.~F.}\ \bibnamefont {Young}},\ }\bibfield  {title} {\bibinfo
  {title} {Intrinsic quantized anomalous {Hall} effect in a moir{\'e}
  heterostructure},\ }\href {https://doi.org/10.1126/science.aay5533}
  {\bibfield  {journal} {\bibinfo  {journal} {Science}\ }\textbf {\bibinfo
  {volume} {367}},\ \bibinfo {pages} {900} (\bibinfo {year}
  {2020})}\BibitemShut {NoStop}%
\bibitem [{\citenamefont {Tang}\ \emph {et~al.}(2020)\citenamefont {Tang},
  \citenamefont {Li}, \citenamefont {Li}, \citenamefont {Xu}, \citenamefont
  {Liu}, \citenamefont {Barmak}, \citenamefont {Watanabe}, \citenamefont
  {Taniguchi}, \citenamefont {MacDonald}, \citenamefont {Shan},\ and\
  \citenamefont {Mak}}]{Tang2020}%
  \BibitemOpen
  \bibfield  {author} {\bibinfo {author} {\bibfnamefont {Y.}~\bibnamefont
  {Tang}}, \bibinfo {author} {\bibfnamefont {L.}~\bibnamefont {Li}}, \bibinfo
  {author} {\bibfnamefont {T.}~\bibnamefont {Li}}, \bibinfo {author}
  {\bibfnamefont {Y.}~\bibnamefont {Xu}}, \bibinfo {author} {\bibfnamefont
  {S.}~\bibnamefont {Liu}}, \bibinfo {author} {\bibfnamefont {K.}~\bibnamefont
  {Barmak}}, \bibinfo {author} {\bibfnamefont {K.}~\bibnamefont {Watanabe}},
  \bibinfo {author} {\bibfnamefont {T.}~\bibnamefont {Taniguchi}}, \bibinfo
  {author} {\bibfnamefont {A.~H.}\ \bibnamefont {MacDonald}}, \bibinfo {author}
  {\bibfnamefont {J.}~\bibnamefont {Shan}},\ and\ \bibinfo {author}
  {\bibfnamefont {K.~F.}\ \bibnamefont {Mak}},\ }\bibfield  {title} {\bibinfo
  {title} {Simulation of {Hubbard} model physics in {WSe$_2$/WS$_2$} moir{\'e}
  superlattices},\ }\href {https://doi.org/10.1038/s41586-020-2085-3}
  {\bibfield  {journal} {\bibinfo  {journal} {Nature}\ }\textbf {\bibinfo
  {volume} {579}},\ \bibinfo {pages} {353} (\bibinfo {year}
  {2020})}\BibitemShut {NoStop}%
\bibitem [{\citenamefont {Balents}\ \emph {et~al.}(2020)\citenamefont
  {Balents}, \citenamefont {Dean}, \citenamefont {Efetov},\ and\ \citenamefont
  {Young}}]{Balents2020}%
  \BibitemOpen
  \bibfield  {author} {\bibinfo {author} {\bibfnamefont {L.}~\bibnamefont
  {Balents}}, \bibinfo {author} {\bibfnamefont {C.~R.}\ \bibnamefont {Dean}},
  \bibinfo {author} {\bibfnamefont {D.~K.}\ \bibnamefont {Efetov}},\ and\
  \bibinfo {author} {\bibfnamefont {A.~F.}\ \bibnamefont {Young}},\ }\bibfield
  {title} {\bibinfo {title} {Superconductivity and strong correlations in
  moir{\'e} flat bands},\ }\href {https://doi.org/10.1038/s41567-020-0906-9}
  {\bibfield  {journal} {\bibinfo  {journal} {Nature Physics}\ }\textbf
  {\bibinfo {volume} {16}},\ \bibinfo {pages} {725} (\bibinfo {year}
  {2020})}\BibitemShut {NoStop}%
\bibitem [{\citenamefont {Andrei}\ and\ \citenamefont
  {MacDonald}(2020)}]{Andrei2020}%
  \BibitemOpen
  \bibfield  {author} {\bibinfo {author} {\bibfnamefont {E.~Y.}\ \bibnamefont
  {Andrei}}\ and\ \bibinfo {author} {\bibfnamefont {A.~H.}\ \bibnamefont
  {MacDonald}},\ }\bibfield  {title} {\bibinfo {title} {Graphene bilayers with
  a twist},\ }\href {https://doi.org/10.1038/s41563-020-00840-0} {\bibfield
  {journal} {\bibinfo  {journal} {Nature Materials}\ }\textbf {\bibinfo
  {volume} {19}},\ \bibinfo {pages} {1265} (\bibinfo {year}
  {2020})}\BibitemShut {NoStop}%
\bibitem [{\citenamefont {Ju}\ \emph {et~al.}(2015)\citenamefont {Ju},
  \citenamefont {Shi}, \citenamefont {Nair}, \citenamefont {Lv}, \citenamefont
  {Jin}, \citenamefont {Velasco}, \citenamefont {Ojeda-Aristizabal},
  \citenamefont {Bechtel}, \citenamefont {Martin}, \citenamefont {Zettl},
  \citenamefont {Analytis},\ and\ \citenamefont {Wang}}]{Ju2015}%
  \BibitemOpen
  \bibfield  {author} {\bibinfo {author} {\bibfnamefont {L.}~\bibnamefont
  {Ju}}, \bibinfo {author} {\bibfnamefont {Z.}~\bibnamefont {Shi}}, \bibinfo
  {author} {\bibfnamefont {N.}~\bibnamefont {Nair}}, \bibinfo {author}
  {\bibfnamefont {Y.}~\bibnamefont {Lv}}, \bibinfo {author} {\bibfnamefont
  {C.}~\bibnamefont {Jin}}, \bibinfo {author} {\bibfnamefont {J.}~\bibnamefont
  {Velasco}, \bibfnamefont {Jr.}}, \bibinfo {author} {\bibfnamefont
  {C.}~\bibnamefont {Ojeda-Aristizabal}}, \bibinfo {author} {\bibfnamefont
  {H.~A.}\ \bibnamefont {Bechtel}}, \bibinfo {author} {\bibfnamefont {M.~C.}\
  \bibnamefont {Martin}}, \bibinfo {author} {\bibfnamefont {A.}~\bibnamefont
  {Zettl}}, \bibinfo {author} {\bibfnamefont {J.}~\bibnamefont {Analytis}},\
  and\ \bibinfo {author} {\bibfnamefont {F.}~\bibnamefont {Wang}},\ }\bibfield
  {title} {\bibinfo {title} {Topological valley transport at bilayer graphene
  domain walls},\ }\href {https://doi.org/10.1038/nature14364} {\bibfield
  {journal} {\bibinfo  {journal} {Nature}\ }\textbf {\bibinfo {volume} {520}},\
  \bibinfo {pages} {650} (\bibinfo {year} {2015})}\BibitemShut {NoStop}%
\bibitem [{\citenamefont {Yankowitz}\ \emph {et~al.}(2019)\citenamefont
  {Yankowitz}, \citenamefont {Chen}, \citenamefont {Polshyn}, \citenamefont
  {Zhang}, \citenamefont {Watanabe}, \citenamefont {Taniguchi}, \citenamefont
  {Graf}, \citenamefont {Young},\ and\ \citenamefont {Dean}}]{Yankowitz2019}%
  \BibitemOpen
  \bibfield  {author} {\bibinfo {author} {\bibfnamefont {M.}~\bibnamefont
  {Yankowitz}}, \bibinfo {author} {\bibfnamefont {S.}~\bibnamefont {Chen}},
  \bibinfo {author} {\bibfnamefont {H.}~\bibnamefont {Polshyn}}, \bibinfo
  {author} {\bibfnamefont {Y.}~\bibnamefont {Zhang}}, \bibinfo {author}
  {\bibfnamefont {K.}~\bibnamefont {Watanabe}}, \bibinfo {author}
  {\bibfnamefont {T.}~\bibnamefont {Taniguchi}}, \bibinfo {author}
  {\bibfnamefont {D.}~\bibnamefont {Graf}}, \bibinfo {author} {\bibfnamefont
  {A.~F.}\ \bibnamefont {Young}},\ and\ \bibinfo {author} {\bibfnamefont
  {C.~R.}\ \bibnamefont {Dean}},\ }\bibfield  {title} {\bibinfo {title} {Tuning
  superconductivity in twisted bilayer graphene},\ }\href
  {https://doi.org/10.1126/science.aav1910} {\bibfield  {journal} {\bibinfo
  {journal} {Science}\ }\textbf {\bibinfo {volume} {363}},\ \bibinfo {pages}
  {1059} (\bibinfo {year} {2019})}\BibitemShut {NoStop}%
\bibitem [{\citenamefont {de~Vries}\ \emph {et~al.}(2021)\citenamefont
  {de~Vries}, \citenamefont {Portol{\'e}s}, \citenamefont {Zheng},
  \citenamefont {Taniguchi}, \citenamefont {Watanabe}, \citenamefont {Ihn},
  \citenamefont {Ensslin},\ and\ \citenamefont {Rickhaus}}]{deVries2021Gate}%
  \BibitemOpen
  \bibfield  {author} {\bibinfo {author} {\bibfnamefont {F.~K.}\ \bibnamefont
  {de~Vries}}, \bibinfo {author} {\bibfnamefont {E.}~\bibnamefont
  {Portol{\'e}s}}, \bibinfo {author} {\bibfnamefont {G.}~\bibnamefont {Zheng}},
  \bibinfo {author} {\bibfnamefont {T.}~\bibnamefont {Taniguchi}}, \bibinfo
  {author} {\bibfnamefont {K.}~\bibnamefont {Watanabe}}, \bibinfo {author}
  {\bibfnamefont {T.}~\bibnamefont {Ihn}}, \bibinfo {author} {\bibfnamefont
  {K.}~\bibnamefont {Ensslin}},\ and\ \bibinfo {author} {\bibfnamefont
  {P.}~\bibnamefont {Rickhaus}},\ }\bibfield  {title} {\bibinfo {title}
  {Gate-defined {Josephson} junctions in magic-angle twisted bilayer
  graphene},\ }\href {https://doi.org/10.1038/s41565-021-00896-2} {\bibfield
  {journal} {\bibinfo  {journal} {Nature Nanotechnology}\ }\textbf {\bibinfo
  {volume} {16}},\ \bibinfo {pages} {760} (\bibinfo {year} {2021})}\BibitemShut
  {NoStop}%
\bibitem [{\citenamefont {Wu}\ \emph {et~al.}(2019)\citenamefont {Wu},
  \citenamefont {Lovorn}, \citenamefont {Tutuc}, \citenamefont {Martin},\ and\
  \citenamefont {MacDonald}}]{Wu2019TMDTI}%
  \BibitemOpen
  \bibfield  {author} {\bibinfo {author} {\bibfnamefont {F.}~\bibnamefont
  {Wu}}, \bibinfo {author} {\bibfnamefont {T.}~\bibnamefont {Lovorn}}, \bibinfo
  {author} {\bibfnamefont {E.}~\bibnamefont {Tutuc}}, \bibinfo {author}
  {\bibfnamefont {I.}~\bibnamefont {Martin}},\ and\ \bibinfo {author}
  {\bibfnamefont {A.~H.}\ \bibnamefont {MacDonald}},\ }\bibfield  {title}
  {\bibinfo {title} {Topological insulators in twisted transition metal
  dichalcogenide homobilayers},\ }\href
  {https://doi.org/10.1103/PhysRevLett.122.086402} {\bibfield  {journal}
  {\bibinfo  {journal} {Phys. Rev. Lett.}\ }\textbf {\bibinfo {volume} {122}},\
  \bibinfo {pages} {086402} (\bibinfo {year} {2019})}\BibitemShut {NoStop}%
\bibitem [{\citenamefont {Qiu}\ \emph {et~al.}(2023)\citenamefont {Qiu},
  \citenamefont {Li}, \citenamefont {Luo},\ and\ \citenamefont
  {Wu}}]{Qiu2023PRX}%
  \BibitemOpen
  \bibfield  {author} {\bibinfo {author} {\bibfnamefont {W.-X.}\ \bibnamefont
  {Qiu}}, \bibinfo {author} {\bibfnamefont {B.}~\bibnamefont {Li}}, \bibinfo
  {author} {\bibfnamefont {X.-J.}\ \bibnamefont {Luo}},\ and\ \bibinfo {author}
  {\bibfnamefont {F.}~\bibnamefont {Wu}},\ }\bibfield  {title} {\bibinfo
  {title} {Interaction-driven topological phase diagram of twisted bilayer
  {MoTe$_2$}},\ }\href {https://doi.org/10.1103/PhysRevX.13.041026} {\bibfield
  {journal} {\bibinfo  {journal} {Phys. Rev. X}\ }\textbf {\bibinfo {volume}
  {13}},\ \bibinfo {pages} {041026} (\bibinfo {year} {2023})}\BibitemShut
  {NoStop}%
\bibitem [{\citenamefont {Kang}\ \emph {et~al.}(2024)\citenamefont {Kang},
  \citenamefont {Shen}, \citenamefont {Qiu}, \citenamefont {Zeng},
  \citenamefont {Xia}, \citenamefont {Watanabe}, \citenamefont {Taniguchi},
  \citenamefont {Shan},\ and\ \citenamefont {Mak}}]{Kang2024FQSH}%
  \BibitemOpen
  \bibfield  {author} {\bibinfo {author} {\bibfnamefont {K.}~\bibnamefont
  {Kang}}, \bibinfo {author} {\bibfnamefont {B.}~\bibnamefont {Shen}}, \bibinfo
  {author} {\bibfnamefont {Y.}~\bibnamefont {Qiu}}, \bibinfo {author}
  {\bibfnamefont {Y.}~\bibnamefont {Zeng}}, \bibinfo {author} {\bibfnamefont
  {Z.}~\bibnamefont {Xia}}, \bibinfo {author} {\bibfnamefont {K.}~\bibnamefont
  {Watanabe}}, \bibinfo {author} {\bibfnamefont {T.}~\bibnamefont {Taniguchi}},
  \bibinfo {author} {\bibfnamefont {J.}~\bibnamefont {Shan}},\ and\ \bibinfo
  {author} {\bibfnamefont {K.~F.}\ \bibnamefont {Mak}},\ }\bibfield  {title}
  {\bibinfo {title} {Evidence of the fractional quantum spin {Hall} effect in
  moir{\'e} {MoTe$_2$}},\ }\href {https://doi.org/10.1038/s41586-024-07214-5}
  {\bibfield  {journal} {\bibinfo  {journal} {Nature}\ }\textbf {\bibinfo
  {volume} {628}},\ \bibinfo {pages} {522} (\bibinfo {year}
  {2024})}\BibitemShut {NoStop}%
\bibitem [{\citenamefont {Hohenadler}\ \emph {et~al.}(2012)\citenamefont
  {Hohenadler}, \citenamefont {Meng}, \citenamefont {Lang}, \citenamefont
  {Wessel}, \citenamefont {Muramatsu},\ and\ \citenamefont
  {Assaad}}]{Hohenadler2012}%
  \BibitemOpen
  \bibfield  {author} {\bibinfo {author} {\bibfnamefont {M.}~\bibnamefont
  {Hohenadler}}, \bibinfo {author} {\bibfnamefont {Z.~Y.}\ \bibnamefont
  {Meng}}, \bibinfo {author} {\bibfnamefont {T.~C.}\ \bibnamefont {Lang}},
  \bibinfo {author} {\bibfnamefont {S.}~\bibnamefont {Wessel}}, \bibinfo
  {author} {\bibfnamefont {A.}~\bibnamefont {Muramatsu}},\ and\ \bibinfo
  {author} {\bibfnamefont {F.~F.}\ \bibnamefont {Assaad}},\ }\bibfield  {title}
  {\bibinfo {title} {Quantum phase transitions in the {Kane--Mele--Hubbard}
  model},\ }\href {https://doi.org/10.1103/PhysRevB.85.115132} {\bibfield
  {journal} {\bibinfo  {journal} {Phys. Rev. B}\ }\textbf {\bibinfo {volume}
  {85}},\ \bibinfo {pages} {115132} (\bibinfo {year} {2012})}\BibitemShut
  {NoStop}%
\bibitem [{\citenamefont {Jin}\ \emph {et~al.}(2026)\citenamefont {Jin},
  \citenamefont {Ma}, \citenamefont {Zhang}, \citenamefont {Zhang},
  \citenamefont {Lampe}, \citenamefont {Wong}, \citenamefont {Watanabe},
  \citenamefont {Taniguchi}, \citenamefont {Cheung}, \citenamefont {Liu},
  \citenamefont {Wang},\ and\ \citenamefont {Kang}}]{KangKMH}%
  \BibitemOpen
  \bibfield  {author} {\bibinfo {author} {\bibfnamefont {Y.}~\bibnamefont
  {Jin}}, \bibinfo {author} {\bibfnamefont {Y.}~\bibnamefont {Ma}}, \bibinfo
  {author} {\bibfnamefont {A.}~\bibnamefont {Zhang}}, \bibinfo {author}
  {\bibfnamefont {N.}~\bibnamefont {Zhang}}, \bibinfo {author} {\bibfnamefont
  {U.}~\bibnamefont {Lampe}}, \bibinfo {author} {\bibfnamefont
  {I.}~\bibnamefont {Wong}}, \bibinfo {author} {\bibfnamefont {K.}~\bibnamefont
  {Watanabe}}, \bibinfo {author} {\bibfnamefont {T.}~\bibnamefont {Taniguchi}},
  \bibinfo {author} {\bibfnamefont {T.~K.}\ \bibnamefont {Cheung}}, \bibinfo
  {author} {\bibfnamefont {J.}~\bibnamefont {Liu}}, \bibinfo {author}
  {\bibfnamefont {N.}~\bibnamefont {Wang}},\ and\ \bibinfo {author}
  {\bibfnamefont {K.}~\bibnamefont {Kang}},\ }\href
  {https://doi.org/10.48550/arXiv.2605.17335} {\bibinfo {title} {Observation of
  a {Mott} quantum spin {Hall} insulator in twisted {WSe$_2$}}} (\bibinfo
  {year} {2026}),\ \Eprint {https://arxiv.org/abs/2605.17335} {arXiv:2605.17335
  [cond-mat.mes-hall]} \BibitemShut {NoStop}%
\bibitem [{\citenamefont {Yu}\ and\ \citenamefont {Si}(2012)}]{Yu2012}%
  \BibitemOpen
  \bibfield  {author} {\bibinfo {author} {\bibfnamefont {R.}~\bibnamefont
  {Yu}}\ and\ \bibinfo {author} {\bibfnamefont {Q.}~\bibnamefont {Si}},\
  }\bibfield  {title} {\bibinfo {title} {{$U(1)$} slave-spin theory and its
  application to {Mott} transition in a multiorbital model for iron
  pnictides},\ }\href {https://doi.org/10.1103/PhysRevB.86.085104} {\bibfield
  {journal} {\bibinfo  {journal} {Phys. Rev. B}\ }\textbf {\bibinfo {volume}
  {86}},\ \bibinfo {pages} {085104} (\bibinfo {year} {2012})}\BibitemShut
  {NoStop}%
\bibitem [{\citenamefont {Yu}\ and\ \citenamefont {Si}(2013)}]{Yu2013}%
  \BibitemOpen
  \bibfield  {author} {\bibinfo {author} {\bibfnamefont {R.}~\bibnamefont
  {Yu}}\ and\ \bibinfo {author} {\bibfnamefont {Q.}~\bibnamefont {Si}},\
  }\bibfield  {title} {\bibinfo {title} {Orbital-selective {Mott} phase in
  multiorbital models for alkaline iron selenides
  {K$_{1-x}$Fe$_{2-y}$Se$_2$}},\ }\href
  {https://doi.org/10.1103/PhysRevLett.110.146402} {\bibfield  {journal}
  {\bibinfo  {journal} {Phys. Rev. Lett.}\ }\textbf {\bibinfo {volume} {110}},\
  \bibinfo {pages} {146402} (\bibinfo {year} {2013})}\BibitemShut {NoStop}%
\bibitem [{\citenamefont {Lin}\ \emph {et~al.}(2024)\citenamefont {Lin},
  \citenamefont {Yu}, \citenamefont {Zhu},\ and\ \citenamefont {Si}}]{Lin2024}%
  \BibitemOpen
  \bibfield  {author} {\bibinfo {author} {\bibfnamefont {H.}~\bibnamefont
  {Lin}}, \bibinfo {author} {\bibfnamefont {R.}~\bibnamefont {Yu}}, \bibinfo
  {author} {\bibfnamefont {J.-X.}\ \bibnamefont {Zhu}},\ and\ \bibinfo {author}
  {\bibfnamefont {Q.}~\bibnamefont {Si}},\ }\bibfield  {title} {\bibinfo
  {title} {Orbital-selective correlations and renormalized electronic structure
  in {LiFeAs}},\ }\href {https://doi.org/10.1103/PhysRevB.109.075170}
  {\bibfield  {journal} {\bibinfo  {journal} {Phys. Rev. B}\ }\textbf {\bibinfo
  {volume} {109}},\ \bibinfo {pages} {075170} (\bibinfo {year}
  {2024})}\BibitemShut {NoStop}%
\bibitem [{\citenamefont {Yu}\ and\ \citenamefont {Si}(2017)}]{Yu2017}%
  \BibitemOpen
  \bibfield  {author} {\bibinfo {author} {\bibfnamefont {R.}~\bibnamefont
  {Yu}}\ and\ \bibinfo {author} {\bibfnamefont {Q.}~\bibnamefont {Si}},\
  }\bibfield  {title} {\bibinfo {title} {Orbital-selective {Mott} phase in
  multiorbital models for iron pnictides and chalcogenides},\ }\href
  {https://doi.org/10.1103/PhysRevB.96.125110} {\bibfield  {journal} {\bibinfo
  {journal} {Phys. Rev. B}\ }\textbf {\bibinfo {volume} {96}},\ \bibinfo
  {pages} {125110} (\bibinfo {year} {2017})}\BibitemShut {NoStop}%
\bibitem [{\citenamefont {Kane}\ and\ \citenamefont
  {Mele}(2005{\natexlab{a}})}]{Kane2005a}%
  \BibitemOpen
  \bibfield  {author} {\bibinfo {author} {\bibfnamefont {C.~L.}\ \bibnamefont
  {Kane}}\ and\ \bibinfo {author} {\bibfnamefont {E.~J.}\ \bibnamefont
  {Mele}},\ }\bibfield  {title} {\bibinfo {title} {Quantum spin {Hall} effect
  in graphene},\ }\href {https://doi.org/10.1103/PhysRevLett.95.226801}
  {\bibfield  {journal} {\bibinfo  {journal} {Phys. Rev. Lett.}\ }\textbf
  {\bibinfo {volume} {95}},\ \bibinfo {pages} {226801} (\bibinfo {year}
  {2005}{\natexlab{a}})}\BibitemShut {NoStop}%
\bibitem [{\citenamefont {Kane}\ and\ \citenamefont
  {Mele}(2005{\natexlab{b}})}]{Kane2005b}%
  \BibitemOpen
  \bibfield  {author} {\bibinfo {author} {\bibfnamefont {C.~L.}\ \bibnamefont
  {Kane}}\ and\ \bibinfo {author} {\bibfnamefont {E.~J.}\ \bibnamefont
  {Mele}},\ }\bibfield  {title} {\bibinfo {title} {{$Z_2$} topological order
  and the quantum spin {Hall} effect},\ }\href
  {https://doi.org/10.1103/PhysRevLett.95.146802} {\bibfield  {journal}
  {\bibinfo  {journal} {Phys. Rev. Lett.}\ }\textbf {\bibinfo {volume} {95}},\
  \bibinfo {pages} {146802} (\bibinfo {year} {2005}{\natexlab{b}})}\BibitemShut
  {NoStop}%
\bibitem [{\citenamefont {Hohenadler}\ \emph {et~al.}(2011)\citenamefont
  {Hohenadler}, \citenamefont {Lang},\ and\ \citenamefont
  {Assaad}}]{Hohenadler2011}%
  \BibitemOpen
  \bibfield  {author} {\bibinfo {author} {\bibfnamefont {M.}~\bibnamefont
  {Hohenadler}}, \bibinfo {author} {\bibfnamefont {T.~C.}\ \bibnamefont
  {Lang}},\ and\ \bibinfo {author} {\bibfnamefont {F.~F.}\ \bibnamefont
  {Assaad}},\ }\bibfield  {title} {\bibinfo {title} {Correlation effects in
  quantum spin-{Hall} insulators: A quantum {Monte Carlo} study},\ }\href
  {https://doi.org/10.1103/PhysRevLett.106.100403} {\bibfield  {journal}
  {\bibinfo  {journal} {Phys. Rev. Lett.}\ }\textbf {\bibinfo {volume} {106}},\
  \bibinfo {pages} {100403} (\bibinfo {year} {2011})},\ \bibinfo {note}
  {erratum: Phys. Rev. Lett. 109, 229902 (2012)}\BibitemShut {NoStop}%
\bibitem [{Sup()}]{SupplementalMaterial}%
  \BibitemOpen
  \href@noop {} {}\bibinfo {note} {See the Supplemental Material appended to
  this article for details of the slave-spin formulation, numerical
  calculations, interfacial charge redistribution, BI-mediated hopping,
  boundary-mode analysis, and additional electronic spectra.}\BibitemShut
  {Stop}%
\bibitem [{\citenamefont {Ding}\ and\ \citenamefont
  {Yu}(2024)}]{ding2024dynamical}%
  \BibitemOpen
  \bibfield  {author} {\bibinfo {author} {\bibfnamefont {W.}~\bibnamefont
  {Ding}}\ and\ \bibinfo {author} {\bibfnamefont {R.}~\bibnamefont {Yu}},\
  }\bibfield  {title} {\bibinfo {title} {Dynamical $t$/$u$ expansion of the
  doped {Hubbard} model},\ }\href
  {https://doi.org/10.1088/0256-307X/41/3/037101} {\bibfield  {journal}
  {\bibinfo  {journal} {Chin. Phys. Lett.}\ }\textbf {\bibinfo {volume} {41}},\
  \bibinfo {pages} {037101} (\bibinfo {year} {2024})}\BibitemShut {NoStop}%
\bibitem [{\citenamefont {Ding}\ \emph {et~al.}(2019)\citenamefont {Ding},
  \citenamefont {Yu}, \citenamefont {Si},\ and\ \citenamefont
  {Abrahams}}]{PhysRevB.100.235113}%
  \BibitemOpen
  \bibfield  {author} {\bibinfo {author} {\bibfnamefont {W.}~\bibnamefont
  {Ding}}, \bibinfo {author} {\bibfnamefont {R.}~\bibnamefont {Yu}}, \bibinfo
  {author} {\bibfnamefont {Q.}~\bibnamefont {Si}},\ and\ \bibinfo {author}
  {\bibfnamefont {E.}~\bibnamefont {Abrahams}},\ }\bibfield  {title} {\bibinfo
  {title} {Effective exchange interactions for bad metals and implications for
  iron-based superconductors},\ }\href
  {https://doi.org/10.1103/PhysRevB.100.235113} {\bibfield  {journal} {\bibinfo
   {journal} {Phys. Rev. B}\ }\textbf {\bibinfo {volume} {100}},\ \bibinfo
  {pages} {235113} (\bibinfo {year} {2019})}\BibitemShut {NoStop}%
\bibitem [{\citenamefont {Yu}\ and\ \citenamefont
  {Si}(2011)}]{PhysRevB.84.235115}%
  \BibitemOpen
  \bibfield  {author} {\bibinfo {author} {\bibfnamefont {R.}~\bibnamefont
  {Yu}}\ and\ \bibinfo {author} {\bibfnamefont {Q.}~\bibnamefont {Si}},\
  }\bibfield  {title} {\bibinfo {title} {{Mott} transition in multiorbital
  models for iron pnictides},\ }\href
  {https://doi.org/10.1103/PhysRevB.84.235115} {\bibfield  {journal} {\bibinfo
  {journal} {Phys. Rev. B}\ }\textbf {\bibinfo {volume} {84}},\ \bibinfo
  {pages} {235115} (\bibinfo {year} {2011})}\BibitemShut {NoStop}%
\bibitem [{\citenamefont {Kitaev}(2006)}]{Kitaev2006}%
  \BibitemOpen
  \bibfield  {author} {\bibinfo {author} {\bibfnamefont {A.}~\bibnamefont
  {Kitaev}},\ }\bibfield  {title} {\bibinfo {title} {Anyons in an exactly
  solved model and beyond},\ }\href {https://doi.org/10.1016/j.aop.2005.10.005}
  {\bibfield  {journal} {\bibinfo  {journal} {Ann. Phys.}\ }\textbf {\bibinfo
  {volume} {321}},\ \bibinfo {pages} {2} (\bibinfo {year} {2006})}\BibitemShut
  {NoStop}%
\bibitem [{\citenamefont {Winter}\ \emph {et~al.}(2017)\citenamefont {Winter},
  \citenamefont {Tsirlin}, \citenamefont {Daghofer}, \citenamefont {van~den
  Brink}, \citenamefont {Singh}, \citenamefont {Gegenwart},\ and\ \citenamefont
  {Valent{\'i}}}]{Winter2017}%
  \BibitemOpen
  \bibfield  {author} {\bibinfo {author} {\bibfnamefont {S.~M.}\ \bibnamefont
  {Winter}}, \bibinfo {author} {\bibfnamefont {A.~A.}\ \bibnamefont {Tsirlin}},
  \bibinfo {author} {\bibfnamefont {M.}~\bibnamefont {Daghofer}}, \bibinfo
  {author} {\bibfnamefont {J.}~\bibnamefont {van~den Brink}}, \bibinfo {author}
  {\bibfnamefont {Y.}~\bibnamefont {Singh}}, \bibinfo {author} {\bibfnamefont
  {P.}~\bibnamefont {Gegenwart}},\ and\ \bibinfo {author} {\bibfnamefont
  {R.}~\bibnamefont {Valent{\'i}}},\ }\bibfield  {title} {\bibinfo {title}
  {Models and materials for generalized {Kitaev} magnetism},\ }\href
  {https://doi.org/10.1088/1361-648X/aa8cf5} {\bibfield  {journal} {\bibinfo
  {journal} {J. Phys.: Condens. Matter}\ }\textbf {\bibinfo {volume} {29}},\
  \bibinfo {pages} {493002} (\bibinfo {year} {2017})}\BibitemShut {NoStop}%
\bibitem [{\citenamefont {Oka}\ and\ \citenamefont {Nagaosa}(2005)}]{Oka2005}%
  \BibitemOpen
  \bibfield  {author} {\bibinfo {author} {\bibfnamefont {T.}~\bibnamefont
  {Oka}}\ and\ \bibinfo {author} {\bibfnamefont {N.}~\bibnamefont {Nagaosa}},\
  }\bibfield  {title} {\bibinfo {title} {Interfaces of correlated electron
  systems: Proposed mechanism for colossal electroresistance},\ }\href
  {https://doi.org/10.1103/PhysRevLett.95.266403} {\bibfield  {journal}
  {\bibinfo  {journal} {Phys. Rev. Lett.}\ }\textbf {\bibinfo {volume} {95}},\
  \bibinfo {pages} {266403} (\bibinfo {year} {2005})}\BibitemShut {NoStop}%
\bibitem [{\citenamefont {Milano}\ \emph {et~al.}(2022)\citenamefont {Milano},
  \citenamefont {Miranda}, \citenamefont {Fretto}, \citenamefont {Valov},\ and\
  \citenamefont {Ricciardi}}]{Milano2022}%
  \BibitemOpen
  \bibfield  {author} {\bibinfo {author} {\bibfnamefont {G.}~\bibnamefont
  {Milano}}, \bibinfo {author} {\bibfnamefont {E.}~\bibnamefont {Miranda}},
  \bibinfo {author} {\bibfnamefont {M.}~\bibnamefont {Fretto}}, \bibinfo
  {author} {\bibfnamefont {I.}~\bibnamefont {Valov}},\ and\ \bibinfo {author}
  {\bibfnamefont {C.}~\bibnamefont {Ricciardi}},\ }\bibfield  {title} {\bibinfo
  {title} {Experimental and modeling study of metal--insulator interfaces to
  control the electronic transport in single nanowire memristive devices},\
  }\href {https://doi.org/10.1021/acsami.2c11022} {\bibfield  {journal}
  {\bibinfo  {journal} {ACS Appl. Mater. Interfaces}\ }\textbf {\bibinfo
  {volume} {14}},\ \bibinfo {pages} {53027} (\bibinfo {year}
  {2022})}\BibitemShut {NoStop}%
\bibitem [{\citenamefont {Mashhadi}\ \emph {et~al.}(2018)\citenamefont
  {Mashhadi}, \citenamefont {Weber}, \citenamefont {Schoop}, \citenamefont
  {Schulz}, \citenamefont {Lotsch}, \citenamefont {Burghard},\ and\
  \citenamefont {Kern}}]{Mashhadi2018RuCl3}%
  \BibitemOpen
  \bibfield  {author} {\bibinfo {author} {\bibfnamefont {S.}~\bibnamefont
  {Mashhadi}}, \bibinfo {author} {\bibfnamefont {D.}~\bibnamefont {Weber}},
  \bibinfo {author} {\bibfnamefont {L.~M.}\ \bibnamefont {Schoop}}, \bibinfo
  {author} {\bibfnamefont {A.}~\bibnamefont {Schulz}}, \bibinfo {author}
  {\bibfnamefont {B.~V.}\ \bibnamefont {Lotsch}}, \bibinfo {author}
  {\bibfnamefont {M.}~\bibnamefont {Burghard}},\ and\ \bibinfo {author}
  {\bibfnamefont {K.}~\bibnamefont {Kern}},\ }\bibfield  {title} {\bibinfo
  {title} {Electrical transport signature of the magnetic fluctuation-structure
  relation in {$\alpha$-RuCl$_3$} nanoflakes},\ }\href
  {https://doi.org/10.1021/acs.nanolett.8b00926} {\bibfield  {journal}
  {\bibinfo  {journal} {Nano Lett.}\ }\textbf {\bibinfo {volume} {18}},\
  \bibinfo {pages} {3203} (\bibinfo {year} {2018})}\BibitemShut {NoStop}%
\bibitem [{\citenamefont {Biswas}\ \emph {et~al.}(2019)\citenamefont {Biswas},
  \citenamefont {Li}, \citenamefont {Winter}, \citenamefont {Knolle},\ and\
  \citenamefont {Valent{\'i}}}]{Biswas2019Graphene}%
  \BibitemOpen
  \bibfield  {author} {\bibinfo {author} {\bibfnamefont {S.}~\bibnamefont
  {Biswas}}, \bibinfo {author} {\bibfnamefont {Y.}~\bibnamefont {Li}}, \bibinfo
  {author} {\bibfnamefont {S.~M.}\ \bibnamefont {Winter}}, \bibinfo {author}
  {\bibfnamefont {J.}~\bibnamefont {Knolle}},\ and\ \bibinfo {author}
  {\bibfnamefont {R.}~\bibnamefont {Valent{\'i}}},\ }\bibfield  {title}
  {\bibinfo {title} {Electronic properties of {$\alpha$-RuCl$_3$} in proximity
  to graphene},\ }\href {https://doi.org/10.1103/PhysRevLett.123.237201}
  {\bibfield  {journal} {\bibinfo  {journal} {Phys. Rev. Lett.}\ }\textbf
  {\bibinfo {volume} {123}},\ \bibinfo {pages} {237201} (\bibinfo {year}
  {2019})}\BibitemShut {NoStop}%
\bibitem [{\citenamefont {Zhou}\ \emph {et~al.}(2019)\citenamefont {Zhou},
  \citenamefont {Balgley}, \citenamefont {Lampen-Kelley}, \citenamefont {Yan},
  \citenamefont {Mandrus},\ and\ \citenamefont {Henriksen}}]{Zhou2019RuCl3}%
  \BibitemOpen
  \bibfield  {author} {\bibinfo {author} {\bibfnamefont {B.}~\bibnamefont
  {Zhou}}, \bibinfo {author} {\bibfnamefont {J.}~\bibnamefont {Balgley}},
  \bibinfo {author} {\bibfnamefont {P.}~\bibnamefont {Lampen-Kelley}}, \bibinfo
  {author} {\bibfnamefont {J.-Q.}\ \bibnamefont {Yan}}, \bibinfo {author}
  {\bibfnamefont {D.~G.}\ \bibnamefont {Mandrus}},\ and\ \bibinfo {author}
  {\bibfnamefont {E.~A.}\ \bibnamefont {Henriksen}},\ }\bibfield  {title}
  {\bibinfo {title} {Evidence for charge transfer and proximate magnetism in
  graphene--{$\alpha$-RuCl$_3$} heterostructures},\ }\href
  {https://doi.org/10.1103/PhysRevB.100.165426} {\bibfield  {journal} {\bibinfo
   {journal} {Phys. Rev. B}\ }\textbf {\bibinfo {volume} {100}},\ \bibinfo
  {pages} {165426} (\bibinfo {year} {2019})}\BibitemShut {NoStop}%
\bibitem [{\citenamefont {Rizzo}\ \emph {et~al.}(2020)\citenamefont {Rizzo},
  \citenamefont {Jessen}, \citenamefont {Sun}, \citenamefont {Ruta},
  \citenamefont {Zhang}, \citenamefont {Yan}, \citenamefont {Xian},
  \citenamefont {McLeod}, \citenamefont {Berkowitz}, \citenamefont {Watanabe},
  \citenamefont {Taniguchi}, \citenamefont {Nagler}, \citenamefont {Mandrus},
  \citenamefont {Rubio}, \citenamefont {Fogler}, \citenamefont {Millis},
  \citenamefont {Hone}, \citenamefont {Dean},\ and\ \citenamefont
  {Basov}}]{Rizzo2020Plasmons}%
  \BibitemOpen
  \bibfield  {author} {\bibinfo {author} {\bibfnamefont {D.~J.}\ \bibnamefont
  {Rizzo}}, \bibinfo {author} {\bibfnamefont {B.~S.}\ \bibnamefont {Jessen}},
  \bibinfo {author} {\bibfnamefont {Z.}~\bibnamefont {Sun}}, \bibinfo {author}
  {\bibfnamefont {F.~L.}\ \bibnamefont {Ruta}}, \bibinfo {author}
  {\bibfnamefont {J.}~\bibnamefont {Zhang}}, \bibinfo {author} {\bibfnamefont
  {J.-Q.}\ \bibnamefont {Yan}}, \bibinfo {author} {\bibfnamefont
  {L.}~\bibnamefont {Xian}}, \bibinfo {author} {\bibfnamefont {A.~S.}\
  \bibnamefont {McLeod}}, \bibinfo {author} {\bibfnamefont {M.~E.}\
  \bibnamefont {Berkowitz}}, \bibinfo {author} {\bibfnamefont {K.}~\bibnamefont
  {Watanabe}}, \bibinfo {author} {\bibfnamefont {T.}~\bibnamefont {Taniguchi}},
  \bibinfo {author} {\bibfnamefont {S.~E.}\ \bibnamefont {Nagler}}, \bibinfo
  {author} {\bibfnamefont {D.~G.}\ \bibnamefont {Mandrus}}, \bibinfo {author}
  {\bibfnamefont {A.}~\bibnamefont {Rubio}}, \bibinfo {author} {\bibfnamefont
  {M.~M.}\ \bibnamefont {Fogler}}, \bibinfo {author} {\bibfnamefont {A.~J.}\
  \bibnamefont {Millis}}, \bibinfo {author} {\bibfnamefont {J.~C.}\
  \bibnamefont {Hone}}, \bibinfo {author} {\bibfnamefont {C.~R.}\ \bibnamefont
  {Dean}},\ and\ \bibinfo {author} {\bibfnamefont {D.~N.}\ \bibnamefont
  {Basov}},\ }\bibfield  {title} {\bibinfo {title} {Charge-transfer plasmon
  polaritons at graphene/{$\alpha$-RuCl$_3$} interfaces},\ }\href
  {https://doi.org/10.1021/acs.nanolett.0c03466} {\bibfield  {journal}
  {\bibinfo  {journal} {Nano Lett.}\ }\textbf {\bibinfo {volume} {20}},\
  \bibinfo {pages} {8438} (\bibinfo {year} {2020})}\BibitemShut {NoStop}%
\bibitem [{\citenamefont {Rizzo}\ \emph {et~al.}(2022)\citenamefont {Rizzo},
  \citenamefont {Shabani}, \citenamefont {Jessen}, \citenamefont {Zhang},
  \citenamefont {McLeod}, \citenamefont {Rubio-Verd{\'u}}, \citenamefont
  {Ruta}, \citenamefont {Cothrine}, \citenamefont {Yan}, \citenamefont
  {Mandrus}, \citenamefont {Nagler}, \citenamefont {Rubio}, \citenamefont
  {Hone}, \citenamefont {Dean}, \citenamefont {Pasupathy},\ and\ \citenamefont
  {Basov}}]{Rizzo2022PN}%
  \BibitemOpen
  \bibfield  {author} {\bibinfo {author} {\bibfnamefont {D.~J.}\ \bibnamefont
  {Rizzo}}, \bibinfo {author} {\bibfnamefont {S.}~\bibnamefont {Shabani}},
  \bibinfo {author} {\bibfnamefont {B.~S.}\ \bibnamefont {Jessen}}, \bibinfo
  {author} {\bibfnamefont {J.}~\bibnamefont {Zhang}}, \bibinfo {author}
  {\bibfnamefont {A.~S.}\ \bibnamefont {McLeod}}, \bibinfo {author}
  {\bibfnamefont {C.}~\bibnamefont {Rubio-Verd{\'u}}}, \bibinfo {author}
  {\bibfnamefont {F.~L.}\ \bibnamefont {Ruta}}, \bibinfo {author}
  {\bibfnamefont {M.}~\bibnamefont {Cothrine}}, \bibinfo {author}
  {\bibfnamefont {J.}~\bibnamefont {Yan}}, \bibinfo {author} {\bibfnamefont
  {D.~G.}\ \bibnamefont {Mandrus}}, \bibinfo {author} {\bibfnamefont {S.~E.}\
  \bibnamefont {Nagler}}, \bibinfo {author} {\bibfnamefont {A.}~\bibnamefont
  {Rubio}}, \bibinfo {author} {\bibfnamefont {J.~C.}\ \bibnamefont {Hone}},
  \bibinfo {author} {\bibfnamefont {C.~R.}\ \bibnamefont {Dean}}, \bibinfo
  {author} {\bibfnamefont {A.~N.}\ \bibnamefont {Pasupathy}},\ and\ \bibinfo
  {author} {\bibfnamefont {D.~N.}\ \bibnamefont {Basov}},\ }\bibfield  {title}
  {\bibinfo {title} {Nanometer-scale lateral {$p$--$n$} junctions in
  graphene/{$\alpha$-RuCl$_3$} heterostructures},\ }\href
  {https://doi.org/10.1021/acs.nanolett.1c04579} {\bibfield  {journal}
  {\bibinfo  {journal} {Nano Lett.}\ }\textbf {\bibinfo {volume} {22}},\
  \bibinfo {pages} {1946} (\bibinfo {year} {2022})}\BibitemShut {NoStop}%
\bibitem [{\citenamefont {Rossi}\ \emph {et~al.}(2023)\citenamefont {Rossi},
  \citenamefont {Johnson}, \citenamefont {Balgley}, \citenamefont {Thomas},
  \citenamefont {Francaviglia}, \citenamefont {Dettori}, \citenamefont
  {Schmid}, \citenamefont {Watanabe}, \citenamefont {Taniguchi}, \citenamefont
  {Cothrine}, \citenamefont {Mandrus}, \citenamefont {Jozwiak}, \citenamefont
  {Bostwick}, \citenamefont {Henriksen}, \citenamefont {Weber-Bargioni},\ and\
  \citenamefont {Rotenberg}}]{Rossi2023ChargeTransfer}%
  \BibitemOpen
  \bibfield  {author} {\bibinfo {author} {\bibfnamefont {A.}~\bibnamefont
  {Rossi}}, \bibinfo {author} {\bibfnamefont {C.}~\bibnamefont {Johnson}},
  \bibinfo {author} {\bibfnamefont {J.}~\bibnamefont {Balgley}}, \bibinfo
  {author} {\bibfnamefont {J.~C.}\ \bibnamefont {Thomas}}, \bibinfo {author}
  {\bibfnamefont {L.}~\bibnamefont {Francaviglia}}, \bibinfo {author}
  {\bibfnamefont {R.}~\bibnamefont {Dettori}}, \bibinfo {author} {\bibfnamefont
  {A.~K.}\ \bibnamefont {Schmid}}, \bibinfo {author} {\bibfnamefont
  {K.}~\bibnamefont {Watanabe}}, \bibinfo {author} {\bibfnamefont
  {T.}~\bibnamefont {Taniguchi}}, \bibinfo {author} {\bibfnamefont
  {M.}~\bibnamefont {Cothrine}}, \bibinfo {author} {\bibfnamefont {D.~G.}\
  \bibnamefont {Mandrus}}, \bibinfo {author} {\bibfnamefont {C.}~\bibnamefont
  {Jozwiak}}, \bibinfo {author} {\bibfnamefont {A.}~\bibnamefont {Bostwick}},
  \bibinfo {author} {\bibfnamefont {E.~A.}\ \bibnamefont {Henriksen}}, \bibinfo
  {author} {\bibfnamefont {A.}~\bibnamefont {Weber-Bargioni}},\ and\ \bibinfo
  {author} {\bibfnamefont {E.}~\bibnamefont {Rotenberg}},\ }\bibfield  {title}
  {\bibinfo {title} {Direct visualization of the charge transfer in a
  graphene/{$\alpha$-RuCl$_3$} heterostructure via angle-resolved photoemission
  spectroscopy},\ }\href {https://doi.org/10.1021/acs.nanolett.3c01974}
  {\bibfield  {journal} {\bibinfo  {journal} {Nano Lett.}\ }\textbf {\bibinfo
  {volume} {23}},\ \bibinfo {pages} {8000} (\bibinfo {year}
  {2023})}\BibitemShut {NoStop}%
\bibitem [{\citenamefont {Klaproth}\ \emph {et~al.}(2022)\citenamefont
  {Klaproth}, \citenamefont {Knupfer}, \citenamefont {Isaeva}, \citenamefont
  {Roslova}, \citenamefont {B{\"u}chner},\ and\ \citenamefont
  {Koitzsch}}]{Klaproth2022MnPc}%
  \BibitemOpen
  \bibfield  {author} {\bibinfo {author} {\bibfnamefont {T.}~\bibnamefont
  {Klaproth}}, \bibinfo {author} {\bibfnamefont {M.}~\bibnamefont {Knupfer}},
  \bibinfo {author} {\bibfnamefont {A.}~\bibnamefont {Isaeva}}, \bibinfo
  {author} {\bibfnamefont {M.}~\bibnamefont {Roslova}}, \bibinfo {author}
  {\bibfnamefont {B.}~\bibnamefont {B{\"u}chner}},\ and\ \bibinfo {author}
  {\bibfnamefont {A.}~\bibnamefont {Koitzsch}},\ }\bibfield  {title} {\bibinfo
  {title} {Charge transfer at the {$\alpha$-RuCl$_3$}/{MnPc} interface},\
  }\href {https://doi.org/10.1103/PhysRevB.106.165418} {\bibfield  {journal}
  {\bibinfo  {journal} {Phys. Rev. B}\ }\textbf {\bibinfo {volume} {106}},\
  \bibinfo {pages} {165418} (\bibinfo {year} {2022})}\BibitemShut {NoStop}%
\bibitem [{\citenamefont {Aasen}\ \emph {et~al.}(2020)\citenamefont {Aasen},
  \citenamefont {Mong}, \citenamefont {Hunt}, \citenamefont {Mandrus},\ and\
  \citenamefont {Alicea}}]{Aasen2020Electrical}%
  \BibitemOpen
  \bibfield  {author} {\bibinfo {author} {\bibfnamefont {D.}~\bibnamefont
  {Aasen}}, \bibinfo {author} {\bibfnamefont {R.~S.~K.}\ \bibnamefont {Mong}},
  \bibinfo {author} {\bibfnamefont {B.~M.}\ \bibnamefont {Hunt}}, \bibinfo
  {author} {\bibfnamefont {D.}~\bibnamefont {Mandrus}},\ and\ \bibinfo {author}
  {\bibfnamefont {J.}~\bibnamefont {Alicea}},\ }\bibfield  {title} {\bibinfo
  {title} {Electrical probes of the non-{Abelian} spin liquid in {Kitaev}
  materials},\ }\href {https://doi.org/10.1103/PhysRevX.10.031014} {\bibfield
  {journal} {\bibinfo  {journal} {Phys. Rev. X}\ }\textbf {\bibinfo {volume}
  {10}},\ \bibinfo {pages} {031014} (\bibinfo {year} {2020})}\BibitemShut
  {NoStop}%
\bibitem [{\citenamefont {Klocke}\ \emph {et~al.}(2021)\citenamefont {Klocke},
  \citenamefont {Aasen}, \citenamefont {Mong}, \citenamefont {Demler},\ and\
  \citenamefont {Alicea}}]{Klocke2021Anyon}%
  \BibitemOpen
  \bibfield  {author} {\bibinfo {author} {\bibfnamefont {K.}~\bibnamefont
  {Klocke}}, \bibinfo {author} {\bibfnamefont {D.}~\bibnamefont {Aasen}},
  \bibinfo {author} {\bibfnamefont {R.~S.~K.}\ \bibnamefont {Mong}}, \bibinfo
  {author} {\bibfnamefont {E.~A.}\ \bibnamefont {Demler}},\ and\ \bibinfo
  {author} {\bibfnamefont {J.}~\bibnamefont {Alicea}},\ }\bibfield  {title}
  {\bibinfo {title} {Time-domain anyon interferometry in {Kitaev} honeycomb
  spin liquids and beyond},\ }\href
  {https://doi.org/10.1103/PhysRevLett.126.177204} {\bibfield  {journal}
  {\bibinfo  {journal} {Phys. Rev. Lett.}\ }\textbf {\bibinfo {volume} {126}},\
  \bibinfo {pages} {177204} (\bibinfo {year} {2021})}\BibitemShut {NoStop}%
\bibitem [{\citenamefont {Dhochak}\ \emph {et~al.}(2010)\citenamefont
  {Dhochak}, \citenamefont {Shankar},\ and\ \citenamefont
  {Tripathi}}]{Dhochak2010Impurities}%
  \BibitemOpen
  \bibfield  {author} {\bibinfo {author} {\bibfnamefont {K.}~\bibnamefont
  {Dhochak}}, \bibinfo {author} {\bibfnamefont {R.}~\bibnamefont {Shankar}},\
  and\ \bibinfo {author} {\bibfnamefont {V.}~\bibnamefont {Tripathi}},\
  }\bibfield  {title} {\bibinfo {title} {Magnetic impurities in the honeycomb
  {Kitaev} model},\ }\href {https://doi.org/10.1103/PhysRevLett.105.117201}
  {\bibfield  {journal} {\bibinfo  {journal} {Phys. Rev. Lett.}\ }\textbf
  {\bibinfo {volume} {105}},\ \bibinfo {pages} {117201} (\bibinfo {year}
  {2010})}\BibitemShut {NoStop}%
\bibitem [{\citenamefont {Vojta}\ \emph {et~al.}(2016)\citenamefont {Vojta},
  \citenamefont {Mitchell},\ and\ \citenamefont {Zschocke}}]{Vojta2016Kondo}%
  \BibitemOpen
  \bibfield  {author} {\bibinfo {author} {\bibfnamefont {M.}~\bibnamefont
  {Vojta}}, \bibinfo {author} {\bibfnamefont {A.~K.}\ \bibnamefont
  {Mitchell}},\ and\ \bibinfo {author} {\bibfnamefont {F.}~\bibnamefont
  {Zschocke}},\ }\bibfield  {title} {\bibinfo {title} {{Kondo} impurities in
  the {Kitaev} spin liquid: Numerical renormalization group solution and
  gauge-flux-driven screening},\ }\href
  {https://doi.org/10.1103/PhysRevLett.117.037202} {\bibfield  {journal}
  {\bibinfo  {journal} {Phys. Rev. Lett.}\ }\textbf {\bibinfo {volume} {117}},\
  \bibinfo {pages} {037202} (\bibinfo {year} {2016})}\BibitemShut {NoStop}%
\bibitem [{\citenamefont {Wang}\ \emph {et~al.}(2021)\citenamefont {Wang},
  \citenamefont {Wang}, \citenamefont {Zhao},\ and\ \citenamefont
  {Wang}}]{Wang2021Kondo}%
  \BibitemOpen
  \bibfield  {author} {\bibinfo {author} {\bibfnamefont {R.}~\bibnamefont
  {Wang}}, \bibinfo {author} {\bibfnamefont {Y.}~\bibnamefont {Wang}}, \bibinfo
  {author} {\bibfnamefont {Y.~X.}\ \bibnamefont {Zhao}},\ and\ \bibinfo
  {author} {\bibfnamefont {B.}~\bibnamefont {Wang}},\ }\bibfield  {title}
  {\bibinfo {title} {Emergent {Kondo} behavior from gauge fluctuations in spin
  liquids},\ }\href {https://doi.org/10.1103/PhysRevLett.127.237202} {\bibfield
   {journal} {\bibinfo  {journal} {Phys. Rev. Lett.}\ }\textbf {\bibinfo
  {volume} {127}},\ \bibinfo {pages} {237202} (\bibinfo {year}
  {2021})}\BibitemShut {NoStop}%
\bibitem [{\citenamefont {Shi}\ and\ \citenamefont
  {MacDonald}(2023)}]{Shi2023GrapheneKitaev}%
  \BibitemOpen
  \bibfield  {author} {\bibinfo {author} {\bibfnamefont {J.}~\bibnamefont
  {Shi}}\ and\ \bibinfo {author} {\bibfnamefont {A.~H.}\ \bibnamefont
  {MacDonald}},\ }\bibfield  {title} {\bibinfo {title} {Magnetic states of
  graphene proximitized {Kitaev} materials},\ }\href
  {https://doi.org/10.1103/PhysRevB.108.064401} {\bibfield  {journal} {\bibinfo
   {journal} {Phys. Rev. B}\ }\textbf {\bibinfo {volume} {108}},\ \bibinfo
  {pages} {064401} (\bibinfo {year} {2023})}\BibitemShut {NoStop}%
\end{thebibliography}

\begin{thebibliography}{7}%
\makeatletter
\providecommand \@ifxundefined [1]{%
 \@ifx{#1\undefined}
}%
\providecommand \@ifnum [1]{%
 \ifnum #1\expandafter \@firstoftwo
 \else \expandafter \@secondoftwo
 \fi
}%
\providecommand \@ifx [1]{%
 \ifx #1\expandafter \@firstoftwo
 \else \expandafter \@secondoftwo
 \fi
}%
\providecommand \natexlab [1]{#1}%
\providecommand \enquote  [1]{``#1''}%
\providecommand \bibnamefont  [1]{#1}%
\providecommand \bibfnamefont [1]{#1}%
\providecommand \citenamefont [1]{#1}%
\providecommand \href@noop [0]{\@secondoftwo}%
\providecommand \href [0]{\begingroup \@sanitize@url \@href}%
\providecommand \@href[1]{\@@startlink{#1}\@@href}%
\providecommand \@@href[1]{\endgroup#1\@@endlink}%
\providecommand \@sanitize@url [0]{\catcode `\\12\catcode `\$12\catcode
  `\&12\catcode `\#12\catcode `\^12\catcode `\_12\catcode `\%12\relax}%
\providecommand \@@startlink[1]{}%
\providecommand \@@endlink[0]{}%
\providecommand \url  [0]{\begingroup\@sanitize@url \@url }%
\providecommand \@url [1]{\endgroup\@href {#1}{\urlprefix }}%
\providecommand \urlprefix  [0]{URL }%
\providecommand \Eprint [0]{\href }%
\providecommand \doibase [0]{https://doi.org/}%
\providecommand \selectlanguage [0]{\@gobble}%
\providecommand \bibinfo  [0]{\@secondoftwo}%
\providecommand \bibfield  [0]{\@secondoftwo}%
\providecommand \translation [1]{[#1]}%
\providecommand \BibitemOpen [0]{}%
\providecommand \bibitemStop [0]{}%
\providecommand \bibitemNoStop [0]{.\EOS\space}%
\providecommand \EOS [0]{\spacefactor3000\relax}%
\providecommand \BibitemShut  [1]{\csname bibitem#1\endcsname}%
\let\auto@bib@innerbib\@empty
\bibitem [{\citenamefont {Ding}\ and\ \citenamefont
  {Yu}(2024)}]{sm-ding2024dynamical}%
  \BibitemOpen
  \bibfield  {author} {\bibinfo {author} {\bibfnamefont {W.}~\bibnamefont
  {Ding}}\ and\ \bibinfo {author} {\bibfnamefont {R.}~\bibnamefont {Yu}},\
  }\bibfield  {title} {\bibinfo {title} {Dynamical $t$/$u$ expansion of the
  doped {Hubbard} model},\ }\href
  {https://doi.org/10.1088/0256-307X/41/3/037101} {\bibfield  {journal}
  {\bibinfo  {journal} {Chin. Phys. Lett.}\ }\textbf {\bibinfo {volume} {41}},\
  \bibinfo {pages} {037101} (\bibinfo {year} {2024})}\BibitemShut {NoStop}%
\bibitem [{\citenamefont {Yu}\ and\ \citenamefont {Si}(2012)}]{sm-Yu2012}%
  \BibitemOpen
  \bibfield  {author} {\bibinfo {author} {\bibfnamefont {R.}~\bibnamefont
  {Yu}}\ and\ \bibinfo {author} {\bibfnamefont {Q.}~\bibnamefont {Si}},\
  }\bibfield  {title} {\bibinfo {title} {{$U(1)$} slave-spin theory and its
  application to {Mott} transition in a multiorbital model for iron
  pnictides},\ }\href {https://doi.org/10.1103/PhysRevB.86.085104} {\bibfield
  {journal} {\bibinfo  {journal} {Phys. Rev. B}\ }\textbf {\bibinfo {volume}
  {86}},\ \bibinfo {pages} {085104} (\bibinfo {year} {2012})}\BibitemShut
  {NoStop}%
\bibitem [{\citenamefont {Yu}\ and\ \citenamefont {Si}(2013)}]{sm-Yu2013}%
  \BibitemOpen
  \bibfield  {author} {\bibinfo {author} {\bibfnamefont {R.}~\bibnamefont
  {Yu}}\ and\ \bibinfo {author} {\bibfnamefont {Q.}~\bibnamefont {Si}},\
  }\bibfield  {title} {\bibinfo {title} {Orbital-selective {Mott} phase in
  multiorbital models for alkaline iron selenides
  {K$_{1-x}$Fe$_{2-y}$Se$_2$}},\ }\href
  {https://doi.org/10.1103/PhysRevLett.110.146402} {\bibfield  {journal}
  {\bibinfo  {journal} {Phys. Rev. Lett.}\ }\textbf {\bibinfo {volume} {110}},\
  \bibinfo {pages} {146402} (\bibinfo {year} {2013})}\BibitemShut {NoStop}%
\bibitem [{\citenamefont {Lin}\ \emph {et~al.}(2024)\citenamefont {Lin},
  \citenamefont {Yu}, \citenamefont {Zhu},\ and\ \citenamefont {Si}}]{sm-Lin2024}%
  \BibitemOpen
  \bibfield  {author} {\bibinfo {author} {\bibfnamefont {H.}~\bibnamefont
  {Lin}}, \bibinfo {author} {\bibfnamefont {R.}~\bibnamefont {Yu}}, \bibinfo
  {author} {\bibfnamefont {J.-X.}\ \bibnamefont {Zhu}},\ and\ \bibinfo {author}
  {\bibfnamefont {Q.}~\bibnamefont {Si}},\ }\bibfield  {title} {\bibinfo
  {title} {Orbital-selective correlations and renormalized electronic structure
  in {LiFeAs}},\ }\href {https://doi.org/10.1103/PhysRevB.109.075170}
  {\bibfield  {journal} {\bibinfo  {journal} {Phys. Rev. B}\ }\textbf {\bibinfo
  {volume} {109}},\ \bibinfo {pages} {075170} (\bibinfo {year}
  {2024})}\BibitemShut {NoStop}%
\bibitem [{\citenamefont {Yu}\ and\ \citenamefont {Si}(2017)}]{sm-Yu2017}%
  \BibitemOpen
  \bibfield  {author} {\bibinfo {author} {\bibfnamefont {R.}~\bibnamefont
  {Yu}}\ and\ \bibinfo {author} {\bibfnamefont {Q.}~\bibnamefont {Si}},\
  }\bibfield  {title} {\bibinfo {title} {Orbital-selective {Mott} phase in
  multiorbital models for iron pnictides and chalcogenides},\ }\href
  {https://doi.org/10.1103/PhysRevB.96.125110} {\bibfield  {journal} {\bibinfo
  {journal} {Phys. Rev. B}\ }\textbf {\bibinfo {volume} {96}},\ \bibinfo
  {pages} {125110} (\bibinfo {year} {2017})}\BibitemShut {NoStop}%
\bibitem [{\citenamefont {Ding}\ \emph {et~al.}(2019)\citenamefont {Ding},
  \citenamefont {Yu}, \citenamefont {Si},\ and\ \citenamefont
  {Abrahams}}]{sm-PhysRevB.100.235113}%
  \BibitemOpen
  \bibfield  {author} {\bibinfo {author} {\bibfnamefont {W.}~\bibnamefont
  {Ding}}, \bibinfo {author} {\bibfnamefont {R.}~\bibnamefont {Yu}}, \bibinfo
  {author} {\bibfnamefont {Q.}~\bibnamefont {Si}},\ and\ \bibinfo {author}
  {\bibfnamefont {E.}~\bibnamefont {Abrahams}},\ }\bibfield  {title} {\bibinfo
  {title} {Effective exchange interactions for bad metals and implications for
  iron-based superconductors},\ }\href
  {https://doi.org/10.1103/PhysRevB.100.235113} {\bibfield  {journal} {\bibinfo
   {journal} {Phys. Rev. B}\ }\textbf {\bibinfo {volume} {100}},\ \bibinfo
  {pages} {235113} (\bibinfo {year} {2019})}\BibitemShut {NoStop}%
\bibitem [{\citenamefont {Yu}\ and\ \citenamefont
  {Si}(2011)}]{sm-PhysRevB.84.235115}%
  \BibitemOpen
  \bibfield  {author} {\bibinfo {author} {\bibfnamefont {R.}~\bibnamefont
  {Yu}}\ and\ \bibinfo {author} {\bibfnamefont {Q.}~\bibnamefont {Si}},\
  }\bibfield  {title} {\bibinfo {title} {{Mott} transition in multiorbital
  models for iron pnictides},\ }\href
  {https://doi.org/10.1103/PhysRevB.84.235115} {\bibfield  {journal} {\bibinfo
  {journal} {Phys. Rev. B}\ }\textbf {\bibinfo {volume} {84}},\ \bibinfo
  {pages} {235115} (\bibinfo {year} {2011})}\BibitemShut {NoStop}%
\end{thebibliography}
\end{document}